\documentclass[11pt]{article}

\usepackage[
    a4paper,
    top=2.0cm,
    bottom=2.0cm,
    left=2.7cm,
    right=2.7cm
]{geometry}

\usepackage{amsmath,amssymb,amsthm,mathtools}
\usepackage{setspace}
\usepackage{needspace}
\usepackage{etoolbox}
\usepackage[authoryear,round]{natbib}
\usepackage[hidelinks]{hyperref}
\usepackage[nameinlink,capitalize,noabbrev]{cleveref}
\usepackage{lmodern}
\usepackage[T1]{fontenc}
\crefname{appendix}{appendix}{appendices}
\Crefname{appendix}{Appendix}{Appendices}

\usepackage{silence}
\usepackage{microtype}
\numberwithin{equation}{section}

\theoremstyle{plain}
\newtheorem{theorem}{Theorem}[section]
\newtheorem{proposition}[theorem]{Proposition}
\newtheorem{lemma}[theorem]{Lemma}
\newtheorem{corollary}[theorem]{Corollary}

\theoremstyle{definition}

\newtheorem{definition}[theorem]{Definition}

\theoremstyle{remark}

\theoremstyle{definition}
\newtheorem{example}{Example}[section]

\BeforeBeginEnvironment{lemma}{\Needspace{5\baselineskip}}
\BeforeBeginEnvironment{proposition}{\Needspace{5\baselineskip}}
\BeforeBeginEnvironment{theorem}{\Needspace{5\baselineskip}}
\BeforeBeginEnvironment{corollary}{\Needspace{5\baselineskip}}
\BeforeBeginEnvironment{definition}{\Needspace{5\baselineskip}}
\BeforeBeginEnvironment{example}{\Needspace{5\baselineskip}}
\BeforeBeginEnvironment{proof}{\Needspace{3\baselineskip}}

\title{\textbf{Bounded Enforcement and the Cost of Robust Transparency}}
\author{Kemal Ozbek\thanks{Department of Economics, University of Southampton, University Road, Southampton, SO17 1BJ, United Kingdom. Email: mkemalozbek@gmail.com}}
\date{\today}

\begin{document}

\maketitle

\begin{abstract}
We study the infimal public expenditure required to implement full-information receiver actions when experiment quality is privately chosen, hard evidence is coarse, and penalties are bounded. Certification shapes the graph of feasible reporting deviations, while transfers and auditing deter them. With uncapped transfers, we characterize the feasibility of strict edge deterrence (SED), a belief-independent reporting requirement, through cycle-capacity inequalities. In finite environments, a unified linear programming characterization identifies the additional expenditure associated with procedural compliance, belief-independent deterrence for acquired qualities, and deterrence of deviations by unacquired qualities. Allowing senders with private acquisition costs to select among SED policies generates joint capacity restrictions linking otherwise separate deviation graphs. Differentiated disclosure structures can reduce expenditure even when financial differentiation alone is ineffective and fully coarse common regulation is enforceable.
\end{abstract}



\section{Introduction}
\label{sec:introduction}
A decision in a regulated environment may depend on a public test
result whose reliability is privately determined by the method used
to produce it. Even when the result is observed, evidence about the
method may certify only a range of possible test qualities. Such
evidence can be literally truthful without identifying the decision
appropriate to the actual quality. A sender seeking to influence
the receiver's decision may therefore truthfully submit a report
designated for a different decision class. The regulator can restrict
such deviations by requiring finer documentation, or permit coarser
reports and discourage their misuse through transfers and auditing.
When penalties are bounded, however, auditing provides only limited
deterrence. We study how disclosure requirements, transfers, and
auditing should be jointly designed to implement full-information
receiver actions while minimizing public expenditure.\footnote{Related
practices, which illustrate
method standards, report eligibility, and audit oversight, include the UK Environment Agency's Monitoring Certification
Scheme (MCERTS) \citep{EnvironmentAgencyMCERTS2026}, the US
Environmental Protection Agency's Discharge Monitoring
Report--Quality Assurance programme \citep{EPADMRQA2026}, and the
US Food and Drug Administration's Accreditation Scheme for
Conformity Assessment (ASCA) \citep{FDAASCA2025}.}

This problem arises in a variety of regulated information
environments. In medical diagnostics, a laboratory chooses a testing
procedure, a clinician uses the result to make a treatment decision,
and a health authority regulates testing and certification. In
aircraft maintenance, inspection results inform return-to-service
decisions under regulatory documentation requirements. In food
safety, testing supports product-release decisions, while regulatory
authorities govern analytical methods and may permit abridged rather
than full analytical reports. Similarly, construction fire-performance
evidence informs decisions about the suitability of products for
particular uses.\footnote{See 14 CFR \S\,43.11 (inspection records
and return to service), 21 CFR \S\,1.1153 (abridged analytical reports,
including requests for full documentation), and the UK government's
Approved Document B fire-safety guidance (scope of applicability of
test evidence):
\href{https://www.law.cornell.edu/cfr/text/14/43.11}{aviation regulation};
\href{https://www.law.cornell.edu/cfr/text/21/1.1153}{food-testing regulation};
\href{https://www.gov.uk/guidance/approved-document-b-fire-safety-frequently-asked-questions}{fire-safety guidance}.
These are institutional analogues rather than literal implementations
of the model.} Related problems arise in vocational qualifications
and building energy assessments. Across these settings, the regulatory
problem is not merely to ensure truthful reporting, but to ensure
that the evidence provided warrants the decision it is used to support.

We consider a sender whose privately observed type determines the
cost of information acquisition. If active, the sender privately
chooses an experiment from a finite set of qualities, which differ
in the informativeness of their signals. A receiver acts after
observing the public signal realization and a hard-evidence report
about the chosen quality. For each signal, experiment qualities
are partitioned into action cells according to the receiver action
that would be optimal if quality were observed. Each approved
report is designated for an action cell but may literally certify
qualities belonging to several cells. A report may thus be truthful
but procedurally noncompliant. The regulator chooses the disclosure
structure, offers nonnegative report-contingent transfers, and can
audit testing records and impose capped penalties. Auditing occurs
after the receiver's decision, affecting reporting incentives
without directly informing that decision. The regulator finances
an exogenous share $\lambda\in[0,1]$ of documentation costs,
with the remainder borne by the sender. The mandate concerns appropriate use of acquired information, not prescribing
its acquisition. Acquisition and participation respond endogenously to
regulatory instruments. Subject to a participation floor, the regulator
minimizes worst-equilibrium public expenditure on documentation,
transfers, and auditing; private acquisition costs affect behavior
but are not themselves public payments.

We distinguish four implementation requirements.
\emph{Equilibrium-robust action transparency} (AT) requires the
receiver to choose the full-information action in every maintained
forward-induction, experiment-consistent perfect Bayesian equilibrium
(FI-EC-PBE), including equilibria with mixed sender strategies.
Since correct decisions need not require compliant reporting,
\emph{equilibrium reporting compliance} (ERC) additionally requires
the use of designated reporting routes in every such equilibrium.
\emph{Restricted strict edge deterrence} (RSED) further requires
strict, belief-independent reporting incentives for every quality
acquired in at least one equilibrium. Finally, \emph{strict edge
deterrence} (SED) imposes these incentives on every feasible quality,
including those never acquired in equilibrium. SED guarantees
compliant reporting independently of compatible receiver beliefs
and, by Bayesian consistency, correct on-path actions. Forward
induction additionally identifies the designated action at unused
reports. These four requirements are nested but impose economically
distinct guarantees.

Our first contribution concerns the feasibility of bounded
enforcement. The central analytical object is an \emph{action-cell
deviation graph}, in which an edge $a\to b$ appears whenever a
quality belonging to action cell $a$ can truthfully submit a
report designated for cell $b$. Certification changes the set of reporting constraints,
not merely the cost of satisfying them. With uncapped nonnegative transfers and bounded
penalties, we characterize strict edge-enforceability through
cycle-capacity inequalities: around every directed cycle, transfer
differences cancel, so aggregate penalty capacity must strictly
exceed the sum of normalized deviation gains. These inequalities
are both necessary and sufficient. Transfers alone achieve strict
deterrence precisely when the deviation graph is acyclic, although
auditing may still economize on expenditure. Finer certification
can restore feasibility by removing edges whose incentive
requirements cannot otherwise be satisfied. Documentation-cost
differences also cancel around cycles, making strict enforceability
independent of the public financing share.

Our second contribution concerns the expenditure costs of stronger
implementation guarantees. Under SED and the maintained equilibrium
refinement, we reduce the regulator's problem to the choice of
disclosure structures and transfers, with enforcement optimized
conditional on these choices and acquisition and participation
remaining endogenous. More generally, we characterize the four
implementation values through a common finite family of linear
programs. Their differences decompose the \emph{SED implementation
premium} into the additional optimized expenditure associated with procedural compliance, belief-independent deterrence for acquired qualities, and coverage of unacquired qualities. Each component can be positive: correct decisions, compliant reporting and belief-independent guarantees need not cost the same. Increasing the
compulsory public financing share weakly increases each infimal
expenditure, but the implementation premium need not be monotone.
Under action-pure evidence, the four benchmarks coincide and the
premium vanishes whenever their common value is finite.

Our third contribution identifies disclosure as a screening instrument
distinct from financial instruments. Private acquisition costs shape
policy selection, which can close deviation cycles across individually
acyclic structures, generating joint capacity restrictions. We characterize these restrictions, identify conditions
under which financial differentiation is redundant, and reduce
optimal SED menu design to finitely many linear programs.
Differentiated disclosure structures can avoid equilibrium use of
costly certificates and economize on auditing, even when financial
differentiation alone is ineffective and fully coarse common
regulation is enforceable. Screening can therefore reduce
implementation expenditure, but cannot restore global SED
feasibility when no common SED policy is feasible.

The paper relates first to costly verification and bounded
enforcement. Foundational analyses include \citet{Townsend1979},
\citet{BorderSobel1987}, \citet{MookherjeePng1989}, and
\citet{PolinskyShavell1992}; subsequent mechanism-design treatments
include \citet{BenPorathDekelLipman2014CostlyVerification},
\citet{MylovanovZapechelnyuk2017Bounded},
\citet{Li2020LimitedPunishments},
\citet{KattwinkelKnoepfle2023Transparency}, and
\citet{BallKattwinkel2025}. These contributions study how verification
technologies, auditing, and limits on punishment shape incentives
and allocations. In our setting, verification occurs after the
receiver's decision, and the regulator can redesign the evidence
architecture that generates the reporting constraints. Certification
thus changes not only the cost of enforcement but also the set of
incentive constraints that enforcement must satisfy.

Our evidence environment draws on the literature on partially
verifiable information and hard-evidence communication, including
\citet{GreenLaffont1986}, \citet{LipmanSeppi1995},
\citet{BullWatson2007HardEvidence},
\citet{HagenbachKoesslerPerezRichet2014},
\citet{HartKremerPerry2017}, and
\citet{BenPorathDekelLipman2019}. Related work on testing, information
acquisition, and strategic disclosure includes \citet{Henry2009},
\citet{DeMarzoKremerSkrzypacz2019},
\citet{BizzottoRudigerVigier2020},
\citet{Herresthal2022HiddenTesting}, \citet{Lou2023},
\citet{Shishkin2026EvidenceDesign},
\citet{DaiFudenbergPei2026Selective},
\citet{BenPorathDekelLipman2026Published}, and
\citet{CelikStrausz2026CertificationPublished}. While this literature
examines the credibility, acquisition, disclosure, and design of
evidence, our focus is on the public expenditure required to
implement appropriate receiver actions under privately chosen test
quality. The distinction between truthful and procedurally compliant
reporting allows us to study the costs of regulating evidence use
separately from those of implementing correct decisions.

Our cycle analysis connects to \citet{Rochet1987Cycle},
\citet{Rahman2024ProfitableDeviations}, and
\citet{KrahmerStrausz2025Unidirectional}. A distinctive feature of
our analysis is that the regulator selects the graph of reporting
constraints, while policy selection can generate additional capacity
restrictions linking otherwise separate graphs.
Our equilibrium-robust implementation benchmark relates to
\citet{PeiStrulovici2025}. The treatment of unused reports draws on
the forward-induction literature, including \citet{ChoKreps1987},
\citet{BanksSobel1987}, and \citet{ChoSobel1990}. We use forward
induction to discipline receiver responses at unused reports and
thereby characterize acquisition and policy-selection incentives
under SED. The distinction between equilibrium-dependent and
belief-independent reporting incentives allows us to assess the
expenditure consequences of relying less on equilibrium predictions.

Section \ref{sec:general-environment} introduces the environment,
equilibrium concept, and regulatory objective. Section
\ref{sec:conditional-enforcement-disclosure} develops the deviation
graph, strict deterrence, conditional enforcement, and the implementation benchmarks. Section
\ref{sec:endogenous-design} characterizes optimal regulatory design, while Section
\ref{sec:screening} studies screening through SED policy menus.
Section \ref{sec:conclusion} concludes. Appendix \ref{app:proofs}
provides the proofs and supporting derivations, and the
Supplementary Appendix establishes strict expenditure comparisons
and their global verification.

\section{Environment and implementation benchmarks}
\label{sec:general-environment}

\subsection{States, experiments, types, and action cells}

Let \(\Omega\) be a finite state space with common prior
\(\mu_0\in\Delta(\Omega)\), \(Q=\{q_1,\ldots,q_K\}\) a finite set of experiment
qualities, \(S\) a finite public signal space, and \(\mathcal A\) a finite
receiver action set. A quality \(q\in Q\) determines a common-knowledge
experiment
\(
    \pi(s\mid\omega,q)\geq0
    \; \text{for all}\;
    (s,\omega,q)\in S\times\Omega\times Q,
\)
such that \(\sum_{s\in S}\pi(s\mid\omega,q)=1\) for all \((\omega,q)\in \Omega\times Q\). 
The sender does not observe the state. Her privately observed acquisition-cost type
\(\theta\in\Theta:=\{\theta_1,\ldots,\theta_J\}\)
is drawn independently of the state, with probabilities
\(w_j:=\Pr(\theta=\theta_j)>0\) and \(\sum_{j=1}^Jw_j=1\).
Write \(F=\sum_{j=1}^Jw_j\delta_{\theta_j}\) for the type distribution.
Type affects utility only through the acquisition cost
\(c_\theta(q)\geq0\). No ordering, monotonicity, or single-crossing
restriction is imposed on qualities or types. The sender may remain inactive
and obtain zero; ties between participation and inactivity are resolved in
favor of inactivity. Finiteness of the primitive spaces is maintained
throughout; regulatory instruments and mixing probabilities remain continuous.

The ex-ante probability of signal \(s\) at quality \(q\) is
\(
    \bar\pi(s\mid q)
    :=
    \sum_{\omega\in\Omega}
    \mu_0(\omega)\pi(s\mid\omega,q),
\)
and assume that \(\bar\pi(s\mid q)>0\) for all \((s,q)\). If both \(q\) and
\(s\) are observed, the receiver's posterior is
\begin{equation}
    \mu(\omega\mid q,s)
    :=
    \frac{\mu_0(\omega)\pi(s\mid\omega,q)}
    {\sum_{\omega'\in\Omega}\mu_0(\omega')\pi(s\mid\omega',q)}.
    \label{eq:general-posterior}
\end{equation}

Let \(u_R(a,\omega)\) denote receiver utility. Fix a state-independent
priority ordering over actions to resolve ties. The full-information receiver
action (the quality-observable benchmark, not the state-observable action) is \(  a^*(q,s)
    :=
    \arg\max_{a\in\mathcal A}
    \sum_{\omega\in\Omega}
    u_R(a,\omega)\mu(\omega\mid q,s).\)
For every signal \(s\) and receiver action \(a\), define the corresponding
\emph{action cell}
\(
    R_{s,a}
    :=
    \{q\in Q:a^*(q,s)=a\}.
\)
Let
\(
    \mathcal A_s^*
    :=
    \{a\in\mathcal A:R_{s,a}\neq\varnothing\}
\)
denote the set of receiver actions induced by the full-information rule after
signal \(s\). Let the sender's continuation payoff after signal \(s\), quality \(q\), and
receiver action \(a\) be \(v_s(q,a)\). All continuation payoffs are finite.
Sender utility is quasilinear in transfers, privately borne disclosure costs,
acquisition costs, and monetary penalties, with all such terms measured in the
same numeraire, and the sender is risk neutral with respect to the audit
lottery. Consequently, an audit occurring with probability
\(\alpha_{s,a}\) and imposing penalty \(P_{s,a}\) upon noncompliance enters
the sender's expected payoff through the expected monetary sanction
\(-\alpha_{s,a}P_{s,a}\).

\subsection{Hard evidence and receiver responses}

All feasible hard-evidence messages are nonempty subsets of $Q$.
For every signal \(s\), let \(\mathcal M_s\) denote the collection of feasible
hard-evidence messages. A message \(M\in\mathcal M_s\) has literal content
\(M\subseteq Q\). We impose the hard-evidence convention that a quality
\(q\) can truthfully send \(M\) if and only if
\(
    q\in M.
\)
Thus the truthful messages available to quality \(q\) after signal \(s\) are
\begin{equation}
    \mathcal D_s(q)
    :=
    \{M\in\mathcal M_s:q\in M\}.
    \label{eq:strong-hard-evidence}
\end{equation}
Hence every feasible message can be sent by exactly the qualities in its
literal content. Let \(d_s(M)\geq0\) denote the real resource cost of message \(M\).
Fix an exogenous financing share \(\lambda\in[0,1]\), common to all
reports and sender types. The regulator pays \(\lambda d_s(M)\) and the
sender bears \((1-\lambda)d_s(M)\). The sender continues to choose the
truthful designated report subject to the approved message menu. The regulator's documentation contribution is paid whenever
an approved report is produced, including if a subsequent audit finds a
role violation; it is not itself a contingent sanction.

For a post-signal, post-message belief \(\nu\in\Delta(Q)\), define
\(
    \mu_{\nu,s}(\omega)
    :=
    \sum_{q\in Q} \nu(q)\mu(\omega\mid q,s).
\)
Let \(a^R(\nu,s)\) be the receiver action under this posterior, using the
fixed priority rule to resolve ties. For every feasible message \(M\), define
\(
    \mathcal A_s(M)
    :=
    \{a^R(\nu,s):\nu\in\Delta(M)\}.
\)
Because \(\nu\) is already a post-signal belief over qualities, signal
likelihoods are not used to reweight it again.
The action-cell partition is useful only if mixing qualities within a cell
cannot change the receiver's action. The next lemma establishes exactly this
stability property and will later justify supporting off-path beliefs on an
entire action cell. Proofs of all formal
results are collected in Appendix \ref{app:proofs}.

\begin{lemma}
\label{lem:action-cell-stability}
For every signal \(s\), action \(a\), and distribution \(\nu\), if
\(
    \nu(R_{s,a})=1,
\)
then \(a^R(\nu,s)=a\).
\end{lemma}

Thus an action cell is behaviorally meaningful: any belief assigning
probability one to that cell induces the same receiver action.

\subsection{Policies, timing, and bounded enforcement}

Let $\mathcal C:=\{(s,a):s\in S,\ a\in\mathcal A_s^*\}$ denote the common set of designated signal--report indices. A \emph{disclosure structure} for signal $s$ is an indexed family
\(
    \mathbf M_s:=(M_{s,a})_{a\in\mathcal A_s^*}
\)
of pairwise distinct \emph{designated reports} in $\mathcal M_s$ with finite documentation cost such that
\(
    M_{s,a}
    \in
    \bigcap_{q\in R_{s,a}}\mathcal D_s(q)
\)
for every nonempty action cell \(R_{s,a}\).
Under the strong hard-evidence convention, this is equivalent to
\begin{equation}
    R_{s,a}\subseteq M_{s,a}
    \qquad
        \text{for every }a\in\mathcal A_s^*.
    \label{eq:nonrationing-route}
\end{equation}
Thus every quality can truthfully use the report designated for its own
full-information action. Write $\mathbf M=(\mathbf M_s)_{s\in S}$ for a complete disclosure structure and $\mathbb M$ for the collection of all admissible structures. This collection is finite because $Q$ and $S$ are finite. For each designated report \(M_{s,a}\), the regulator may pay a nonnegative
transfer \(t_{s,a}\), audit with probability \(\alpha_{s,a}\in[0,1]\), and
impose a monetary penalty \(P_{s,a}\) if an audit reveals
\(
    q\notin R_{s,a}.
\)
Penalties satisfy the strictly positive finite caps
\begin{equation}
    0\leq P_{s,a}\leq\overline P_{s,a}<\infty,
    \qquad
    \overline P_{s,a}>0.
    \label{eq:penalty-cap}
\end{equation}
Transfers satisfy \(  t_{s,a}\in[0,\infty).\)
Penalties are bounded to capture legal, financial, or institutional limits on monetary sanctions. Transfers, by contrast, have no exogenous upper bound but enter the regulator's objective as expenditure. This asymmetry allows transfers to provide incentives along acyclic deviation paths, while bounded penalties constrain enforcement around directed cycles, where transfer differences cancel. The resulting cycle-capacity characterization relies on uncapped transfers; with bounded transfers, additional constraints can arise even on acyclic graphs.

\begin{definition}
\label{def:policy-sequel}
A \emph{policy} is a collection
\(
    \mathcal P
    :=
    \left(
        \mathbf M,
        (t_{s,a},\alpha_{s,a},P_{s,a})_{(s,a)\in\mathcal C}
    \right),
\)
where $\mathbf M\in\mathbb M$ is a complete disclosure structure satisfying \eqref{eq:nonrationing-route}, and
\(
    t_{s,a}\geq0,
    \;
    \alpha_{s,a}\in[0,1],
    \;
    0\leq P_{s,a}\leq\overline P_{s,a}.
\)
The policy restricts admissible disclosure after signal \(s\) to the
reports $\{M_{s,a}:a\in\mathcal A_s^*\}$ and assigns report \(M_{s,a}\) to action
cell \(R_{s,a}\).
\end{definition}

Designation represents procedural authority over which submissions qualify
for an official decision. The technological menu $\mathcal M_s$ determines truthful messages;
$\mathbf M_s$ determines the approved reports. A quality in $M_{s,b}\setminus R_{s,b}$ can truthfully use the
selected report but violates its announced role. Auditing enforces that role.
Thus the regulator can exclude a report from the official procedure without
preventing the sender from making truthful statements outside it.

In the baseline the authority commits to one common policy before the sender's private type is observed. Section~\ref{sec:screening} permits selection from a menu of policies instead.
The authority to designate reports and the non-rationing requirement
\eqref{eq:nonrationing-route} define the policy class studied below.
Fix the cap vector \(\overline{\mathbf P}\) as part of the primitive policy
technology. Because every policy already satisfies \eqref{eq:penalty-cap}, the
dependence of the policy classes on \(\overline{\mathbf P}\) is suppressed
in their notation below. The value functions retain
\(\overline{\mathbf P}\) as an argument when the dependence of infimal implementation
cost on enforcement capacity is economically relevant.
For a policy \(\mathcal P\), define the policy-admissible truthful set \(  \mathcal D_s^{\mathcal P}(q)
    :=
    \{M_{s,a}:a\in\mathcal A_s^*,\ q\in M_{s,a}\}\). Define the expected enforcement level on report $M_{s,a}$ (the expected monetary penalty conditional on noncompliant use) by
\begin{equation}
    e_{s,a}:=\alpha_{s,a}P_{s,a}.
    \label{eq:expected-enforcement}
\end{equation}

A quality using the report assigned to its own action cell is compliant and is
never penalized. Auditing has no private cost for a compliant sender. Let
\(\kappa_s(M)\geq0\) denote the real resource cost of auditing message \(M\),
and write
\(
    \kappa_{s,a}:=\kappa_s(M_{s,a})
\)
for the audit cost induced by a particular structure. Documentation and auditing costs may depend on the public result and the evidence submitted: different results can require different supporting records or verification procedures. Their dependence on the designated action is through the selected report, not through the action actually chosen by the receiver.

The timing is as follows. Nature draws \((\omega,\theta)\). The sender observes
\(\theta\), chooses whether to participate, and, if active, chooses quality
\(q\). The experiment generates public signal \(s\). The sender chooses a
truthful designated report containing \(q\). The receiver updates and chooses
an action. A committed audit may then reveal \(q\) and trigger the announced
penalty if the report-designation rule is violated. The audit does not revise the
current receiver action. Sender strategies may be mixed at acquisition and reporting. Under the maintained participation convention, a type participates if and only if her maximal active payoff is strictly positive.
In the testing interpretation, the audit verifies the testing method against
its report's procedural eligibility rule. The current receiver decision has
already been made. This timing is a maintained restriction on the enforcement
technology; pre-decision verification would introduce an additional way of
informing the receiver.

\subsection{Experiment consistency, forward induction, and transparency}

An \emph{experiment-consistent perfect Bayesian equilibrium} (EC-PBE) is a PBE, allowing mixed sender strategies, in which the receiver's beliefs after every signal–report pair \((s,M)\), including off-path pairs, take the form
\(
\Pr(q,\omega\mid s,M)
=
\nu_{s,M}(q)\,\mu(\omega\mid q,s)\) for each $q\in Q$, with
\(\nu_{s,M}\in\Delta(M).
\)
Thus, beliefs respect the literal content of hard evidence, and conditional state beliefs are those implied by the known experiment and observed signal. Both properties follow from Bayesian updating on path. Off path, the distribution \(\nu_{s,M}\) over experiment qualities is not determined by Bayes' rule and may be any distribution supported on \(M\).

For a designated report \(M_{s,b}\), define the sender's continuation
payoff after signal \(s\), quality \(q\), and receiver action \(a\) by
\(
    U_s^{\mathcal P}(q,M_{s,b},a)
    :=
    v_s(q,a)
    -(1-\lambda)d_s(M_{s,b})
    +t_{s,b}
    -e_{s,b}\mathbf 1\{q\notin R_{s,b}\},
\)
Thus \(e_{s,b}\), defined in \eqref{eq:expected-enforcement}, is the expected
sanction faced conditional on using report \(M_{s,b}\) in violation of its
designated role; it is not an equilibrium expected penalty payment.

\begin{definition}
\label{def:uniform-dominance}
Under policy \(\mathcal P\), message \(M\) is \emph{uniformly strictly
dominated} for quality \(q\) after signal \(s\) if another truthful
policy-admissible message \(C\in\mathcal D_s^{\mathcal P}(q)\) satisfies
\[
    \min_{b\in\mathcal A_s(C)}U_s^{\mathcal P}(q,C,b)
    >
    \max_{a\in\mathcal A_s(M)}U_s^{\mathcal P}(q,M,a).
\]
\end{definition}

For any approved signal--report pair \((s,M)\), define the \emph{forward-induction (FI) survivor set}
\[
    S_s^{\mathcal P}(M)
    :=
    \{q\in M:M\text{ is not uniformly strictly dominated for }q\}.
\]

\begin{definition}
\label{def:fi-ec-pbe-sequel}
A \emph{forward-induction EC-PBE} (FI-EC-PBE) is an EC-PBE in which, after
every off-path \((s,M)\) with \(S_s^{\mathcal P}(M)\neq\varnothing\), the
receiver's quality belief is supported on \(S_s^{\mathcal P}(M)\). If the
survivor set is empty, only experiment consistency is imposed.
\end{definition}

The refinement is deliberately conservative: when the survivor set is
nonempty, a quality is excluded only if the worst payoff from another
truthful admissible report strictly exceeds the best payoff from the
observed report. Conditional on the acquired quality, no experiment-consistent
receiver responses can then rationalize the report. Acquisition costs are
sunk, so this inference requires no conjecture about earlier acquisition
incentives or private costs.
Strict edge deterrence disciplines report choice independently of receiver
beliefs, while the forward-induction refinement restricts beliefs after unused
reports. Proposition \ref{prop:fixed-architecture-transparency} establishes
their respective implications for receiver actions.
For an on-path signal-message pair \((s,M)\) in equilibrium \(\sigma\),
let \(\nu_{s,M}^\sigma\in\Delta(M)\) denote the receiver's equilibrium
belief over experiment qualities following that pair, and let $a^\sigma(M,s)$ denote the receiver action there.

\begin{definition}
\label{def:action-transparency-sequel}
An equilibrium \(\sigma\) is \emph{action-transparent} if \(
  \;  \nu_{s,M}^\sigma
    \bigl(R_{s,a^\sigma(M,s)}\bigr)=1
\) for every on-path
signal-message pair \((s,M)\).
\end{definition}
We call this property action transparency because the equilibrium need not reveal
quality itself, but must make quality sufficiently transparent for the receiver
to take the same action she would choose under full observation of quality. 
\subsection{Public-expenditure objective and implementation benchmarks}

Throughout, the financing share $\lambda$ is held fixed unless explicitly
varied. We suppress its dependence in sender payoffs, equilibrium
correspondences, and admissible policy classes, but display it in public
expenditure and implementation values.

Let \(\Sigma^{FI}(\mathcal P)\) denote all FI-EC-PBEs under policy
\(\mathcal P\), including equilibria with mixed acquisition or reporting choices. Let
\(\iota_{\sigma j}\in\{0,1\}\) indicate whether type $j$ participates;
\(\beta_{\sigma j}(q)\) her conditional probability of acquiring $q$ if
she participates; and \(\varrho_{\sigma,s}(a\mid j,q)\) her conditional
probability of submitting report $M_{s,a}$ after signal $s$ and quality $q$.
The reporting probabilities are zero for reports that do not contain $q$.
The participation mass is
\(
 n(\sigma)=\sum_{j=1}^J w_j\iota_{\sigma j}.
\)
Public expenditure per use of report $M_{s,a}$ is
\[
 g_{s,a}^\lambda:=
 \underbrace{\lambda d_s(M_{s,a})}_{\text{documentation}}
 +\underbrace{t_{s,a}}_{\text{transfer}}
 +\underbrace{\alpha_{s,a}\kappa_{s,a}}_{\text{auditing}}.
\]
Let \( R_\sigma^\lambda(j,q;\mathcal P)
 :=\sum_{s\in S}\bar\pi(s\mid q)
       \sum_{a\in\mathcal A_s^*}
       \varrho_{\sigma,s}(a\mid j,q)\,g_{s,a}^\lambda.\)
The regulator's expected public expenditure is
\begin{equation}
    RC^\lambda(\mathcal P,\sigma)
    :=\sum_{j=1}^J w_j\iota_{\sigma j}
       \sum_{q\in Q}\beta_{\sigma j}(q)R_\sigma^\lambda(j,q;\mathcal P).
    \label{eq:mixed-public-expenditure}
\end{equation}
For pure strategies, this reduces to expenditure at each type's selected
quality and report. The formula averages over the actual
distribution of on-path reports, not over hypothetical deviations.
The sender directly pays the remaining share \((1-\lambda)d_s(M)\).
All expenditures are measured in a common numeraire. Acquisition disutility
\(c_\theta(q)\) affects private choices but is not a public payment;
penalty receipts are unavailable to finance the regulatory policy and are not
subtracted. Consequently, \(RC^\lambda(\mathcal P,\sigma)\geq0\).

The regulator minimizes the public expenditure subject to satisfying a minimum participation requirement
\(\underline n\in(0,1]\). Since the objective places no direct benefit on
participation beyond this floor, cost minimization may discourage marginal
types from entering.

Define the FI-admissible policy class by
\begin{equation*}
    \mathbb P^{FI}(\underline n)
    :=
    \left\{
        \mathcal P:
        \Sigma^{FI}(\mathcal P)\neq\varnothing,
        \quad
        n(\sigma)\geq\underline n
        \text{ for every }\sigma\in\Sigma^{FI}(\mathcal P)
    \right\}.
\end{equation*}
This class requires at least one FI-EC-PBE, pure or mixed, and participation of at least $\underline n$ in every such equilibrium. Requiring equilibrium existence rules out policies that satisfy the implementation and participation requirements only because they admit no FI-EC-PBE.

Define the equilibrium-robust action-transparent policy
class by
\begin{equation*}
    \mathbb P^{AT}(\underline n)
    :=
    \left\{
        \mathcal P\in\mathbb P^{FI}(\underline n):
        \text{every }\sigma\in\Sigma^{FI}(\mathcal P)
        \text{ is action-transparent}
    \right\}.
\end{equation*}
Action transparency concerns the receiver's decision,
rather than compliance with the designated report.
Consequently, a policy may belong to
$\mathbb P^{AT}(\underline n)$ even if some equilibrium
senders use reports designated for other action cells,
provided the resulting receiver actions remain correct.

The corresponding equilibrium-robust implementation cost is
\begin{equation*}
    C^{AT}_\lambda(\underline n;\overline{\mathbf P})
    :=
    \inf_{\mathcal P\in\mathbb P^{AT}(\underline n)}
    \sup_{\sigma\in\Sigma^{FI}(\mathcal P)}
    RC^\lambda(\mathcal P,\sigma).
\end{equation*}

Throughout, the infimum over an empty feasible policy class is understood to be
\(+\infty\). In particular, this convention applies to
\(C^{AT}_\lambda\) and to the SED value \(C^{SED}_\lambda\) defined below.
Every global comparison is within the designated-report class just specified.
The infimum need not be attained. A feasible policy is $\varepsilon$-optimal
when its worst-equilibrium cost is at most the value plus $\varepsilon$;
computed boundary values below are interpreted through such feasible
sequences.

The broad value $C^{AT}_\lambda$ requires correct receiver actions in
\emph{every pure or mixed FI-EC-PBE}, but does not require uniform
reporting incentives for qualities never acquired in equilibrium. The
constructive problem below imposes uniform procedural compliance at every
technologically feasible quality and evaluates its infimal cost
$C^{SED}_\lambda$. Comparing these values identifies the additional expenditure associated with imposing uniform strict reporting deterrence.

\section{Disclosure, enforcement, and implementation requirements}
\label{sec:conditional-enforcement-disclosure}

This section studies the enforcement requirements of
action transparency and their expenditure implications.
We characterize strict reporting incentives, establish
how disclosure structures and bounded penalties determine
their feasibility, and examine the conditional cost of
enforcement. We then compare alternative implementation
requirements and their associated expenditure premiums.

\subsection{The deviation graph and robust gains}

All graphs below are finite. A directed edge is an ordered pair $a\to b$.
A directed cycle contains distinct nodes $a_1,\ldots,a_{n_C}$, $n_C\geq2$, through
$a_1\to a_2\to\cdots\to a_{n_C}\to a_1$; an acyclic graph contains no such
cycle.

Fix signal \(s\) and structure \(\mathbf M_s\). Its
\emph{action-cell deviation graph} is the directed graph
\(
    G_s(\mathbf M_s)
    :=
    (\mathcal A_s^*,E_s),
\)
whose node set is \(\mathcal A_s^*\) and whose directed-edge set is
\begin{equation*}
    E_s
    :=
    \left\{
        (a,b)\in\mathcal A_s^*\times\mathcal A_s^*:
        a\neq b,\;
        R_{s,a}\cap M_{s,b}\neq\varnothing
    \right\}.
\end{equation*}
We write \(a\to b\) whenever \((a,b)\in E_s\). Under
\eqref{eq:strong-hard-evidence}, an edge \(a\to b\) means that at least one
quality, whose full-information action is \(a\), can truthfully use the report
designated for action \(b\).

For an edge \(a\to b\), define its \emph{robust deviation
gain} under financing share \(\lambda\) by
\begin{equation*}
\begin{split}
    \Gamma^\lambda_{s,a\to b}(\mathbf M_s)
    :=\max_{q\in R_{s,a}\cap M_{s,b}}\Big[
      &\max_{c\in\mathcal A_s(M_{s,b})}v_s(q,c)
       -\min_{c\in\mathcal A_s(M_{s,a})}v_s(q,c)\Big]+(1-\lambda)(d_{s,a}-d_{s,b}),
\end{split}
\end{equation*}
where \(d_{s,a}:=d_s(M_{s,a})\). 

\paragraph{Strict edge deterrence.} Recall from \eqref{eq:expected-enforcement} that \(e_{s,a}\) denotes
the expected-enforcement level associated with report \(M_{s,a}\).
A fixed designated-report structure \(\mathbf M_s\) for signal \(s\) is
\emph{strictly edge-enforceable} under the penalty caps if there exist
transfers \(t_{s,a}\geq 0\) and expected-enforcement levels
\(e_{s,a}\in[0,\overline P_{s,a}]\) such that, for every edge
\(a\to b\),
\(
    t_{s,a}-t_{s,b}+e_{s,b}
    >
    \Gamma^\lambda_{s,a\to b}(\mathbf M_s).
\)

For policy analysis, we use the corresponding instrument-level notion.

\begin{definition}
\label{def:sed-policy}
A policy
\(
    \mathcal P
    =
    \left(
        (\mathbf M_s)_{s\in S},
        (t_{s,a},
         \alpha_{s,a},
         P_{s,a})_{s,a}
    \right)
\)
is \emph{strict edge-deterring} (SED) if
\begin{equation}
    t_{s,a}
    -t_{s,b}
    +e_{s,b}
    >
    \Gamma^\lambda_{s,a\to b}
    (\mathbf M_s)
    \label{eq:sed-policy-ic}
\end{equation}
for every \(s\in S\) and every
\((a,b)\in E_s\), where
\(E_s\) is the directed-edge set induced by
\(\mathbf M_s\) and
\(
    e_{s,a}
    :=
    \alpha_{s,a}P_{s,a}.
\)
\end{definition}

SED is a uniform procedural requirement. Since there are finitely many
qualities, receiver actions, and edges, it is equivalent to a common margin $\eta>0$ such that, for every
feasible wrong-cell quality and every pair of evidence-consistent receiver
responses, the compliant continuation payoff exceeds the noncompliant-report payoff
by at least $\eta$.
The requirement covers qualities that may never be
acquired. It makes the approved report rule checkable independently of an
acquisition equilibrium; the action-transparency guarantee is its consequence.

Define
\(
    \mathbb P^{SED}(\underline n)
    :=
    \left\{
        \mathcal P\in\mathbb P^{FI}(\underline n):
        \mathcal P\text{ is SED}
    \right\}.
\)
Strict edge-enforceability concerns the existence of
feasible enforcement instruments for a fixed disclosure
structure, independently of equilibrium acquisition and
participation. An SED policy specifies such instruments
for every public signal, while membership in
$\mathbb P^{SED}(\underline n)$ additionally requires
equilibrium existence and robust participation.
The next lemma shows that SED
uniformly dominates wrong-cell reports and identifies the survivor set of
each designated report.

\begin{lemma}
\label{lem:edge-deterrence}
Fix an SED policy \(\mathcal P\). For every signal \(s\):
\begin{enumerate}
    \item if \(q\in R_{s,a}\) and a wrong-cell report \(M_{s,b}\), \(b\neq a\),
    is truthfully available to \(q\), then \(M_{s,b}\) is uniformly strictly
    dominated for \(q\) by the designated report \(M_{s,a}\);

    \item for every designated report \(M_{s,a}\),
    \(
      \;\;  S_s^{\mathcal P}(M_{s,a})=R_{s,a}.
    \)
\end{enumerate}
\end{lemma}

The second part of the lemma distinguishes the literal content of a report from its incentive-induced informational content. Although $M_{s,a}$ may strictly contain $R_{s,a}$, SED makes its use informative about the designated action cell: wrong-cell qualities are excluded by sender optimality on path and by forward induction at unused reports. Thus even a coarse report can identify its designated action cell and induce the same receiver action as a literal action-cell certificate. It need not reveal the precise quality, and the two reporting structures may induce different posterior distributions within the cell and hence different state posteriors. Certification changes the literal evidence available to the receiver; enforcement changes the incentives governing its use and thus can change its equilibrium informational content without directly supplying additional evidence before the decision. The following proposition establishes the resulting implementation guarantee.

\begin{proposition}
\label{prop:fixed-architecture-transparency}

Fix a policy \(\mathcal P\). Suppose every action cell has its designated
report as in \eqref{eq:nonrationing-route} and the policy is SED, so that
\eqref{eq:sed-policy-ic} holds for every deviation edge.
\begin{enumerate}
    \item In every EC-PBE that exists, no wrong-cell designated report is used
    on path. Hence every EC-PBE is action-transparent, and every message-role
    violation occurs with probability zero on path.

    \item In every FI-EC-PBE, every designated report \(M_{s,a}\), including an
    unused one, induces receiver action \(a\).
    \item The regulated game admits a pure FI-EC-PBE.
\end{enumerate}
\end{proposition}

The reporting implication is independent of FI, even under mixed acquisition and reporting. Bayesian consistency gives correct on-path actions; FI additionally pins down responses at unused reports, which are relevant for acquisition and policy-selection deviations.

\paragraph{Penalties at their caps.}
Expected enforcement \(e_{s,a}\) can be delivered by many combinations of
audit probability and penalty. Since only auditing consumes resources in the
baseline, the next lemma shows that the penalty dimension can be
eliminated from the cost problem.

\begin{lemma}
\label{lem:penalty-cap}
Fix a disclosure structure, transfers, and desired expected enforcement
levels \(e_{s,a}\). Suppose penalty magnitude has no direct resource cost and
auditing report \(M_{s,a}\) costs \(\kappa_{s,a}\) per audit. If
\(e_{s,a}>0\), the minimum audit expenditure associated with that expected
enforcement is delivered by
\(
    P_{s,a}=\overline P_{s,a}
    \;\text{and}\;
    \alpha_{s,a}=\frac{e_{s,a}}{\overline P_{s,a}},
\)
provided \(e_{s,a}\leq\overline P_{s,a}\). The corresponding audit
expenditure per use of the report is
\(
    \frac{\kappa_{s,a}}{\overline P_{s,a}}e_{s,a}.
\)
\end{lemma}

Thus bounded penalties imply the following unit cost of expected enforcement:
\(
    \chi_{s,a}:=\frac{\kappa_{s,a}}{\overline P_{s,a}}.
\)
This unit cost is strictly positive whenever
\(\kappa_{s,a}>0\).

\subsection{Normalization and cycle inequalities}
\label{subsec:cycle-inequalities}

Define the \emph{normalized response gain}
\(
 H_{s,a\to b}
 :=\Gamma^\lambda_{s,a\to b}
   -(1-\lambda)(d_{s,a}-d_{s,b}).
\)
The normalized gain depends only on receiver responses and is independent
of the financing share.

Every edge has $H_{s,a\to b}\geq0$: a quality in $R_{s,a}\cap M_{s,b}$ belongs to both reports, so the belief concentrated on it makes action $a$ compatible with either report. For that quality, the maximum response payoff at $M_{s,b}$ is thus at least the minimum at $M_{s,a}$. Documentation-cost differences telescope along any directed cycle $C$, yielding
\begin{equation}
 \sum_{(a\to b)\in C}\Gamma^\lambda_{s,a\to b}
 =\sum_{(a\to b)\in C}H_{s,a\to b}\geq0.
 \label{eq:nonnegative-cycle-gains}
\end{equation}

The sender's private disclosure-cost differences cancel around cycles.
Writing
\(
 \widetilde t_{s,a}:=t_{s,a}-(1-\lambda)d_{s,a},
\)
the edge inequalities above are equivalently
\begin{equation}
 \widetilde t_{s,a}-\widetilde t_{s,b}+e_{s,b}>H_{s,a\to b},
 \qquad \widetilde t_{s,a}\geq-(1-\lambda)d_{s,a}.
 \label{eq:normalized-edge-ic}
\end{equation}
A useful alternative is the \emph{effective public payment}
\begin{equation}
 \tau_{s,a}:=t_{s,a}+\lambda d_{s,a}=\widetilde t_{s,a}+d_{s,a},
 \qquad \tau_{s,a}\geq\lambda d_{s,a}.
 \label{eq:effective-public-payment}
\end{equation}

If the sender uses report $M_{s,a}$ and the receiver
chooses action $c\in\mathcal A_s(M_{s,a})$,
the sender's reporting payoff is
\(
v_s(q,c)-d_{s,a}+\tau_{s,a}
-e_{s,a}\mathbf 1\{q\notin R_{s,a}\}.
\)
The regulator's expenditure on documentation
financing and transfers is $\tau_{s,a}$,
excluding auditing costs.
Increasing $\lambda$ weakly raises the lower bound on effective public payments without changing the normalized gains or penalty capacities. Since gross transfers are uncapped, a common upward shift can accommodate the payment bounds without changing transfer differences.

Summing \eqref{eq:normalized-edge-ic} around a directed cycle eliminates
net-transfer differences. The next theorem shows that the resulting capacity
conditions are sufficient as well as necessary under uncapped nonnegative
transfers. This graph-potential argument is related to the cycle-based
implementability methods of Rochet \citeyearpar{Rochet1987Cycle}.

\begin{theorem}
\label{thm:cycle-characterization}
Fix signal \(s\) and a finite designated-report structure under the baseline
transfer domain \(t_{s,a}\in[0,\infty)\) with no upper bound.
\begin{enumerate}
    \item For a given expected-enforcement vector $e_s=(e_{s,a})_{a\in\mathcal A_s^*}$ satisfying $0\leq e_{s,a}\leq\overline P_{s,a}$ for every $a\in\mathcal A_s^*$, there exists a
    nonnegative transfer vector \(t_s\) satisfying all strict edge-deterrence
    constraints if and only if every directed cycle \(C\) satisfies
    \begin{equation*}
        \sum_{a\in C}e_{s,a}
        >
        \sum_{(a\to b)\in C}H_{s,a\to b}.
    \end{equation*}

    \item Under penalty caps, the structure is strictly
    edge-enforceable if and only if every directed cycle \(C\) satisfies
    \begin{equation}
        \sum_{a\in C}\overline P_{s,a}
        >
        \sum_{(a\to b)\in C}H_{s,a\to b}.
        \label{eq:cycle-capacity}
    \end{equation}
\end{enumerate}
\end{theorem}

The cycle characterization has two immediate implications.
\begin{corollary}
\label{cor:transfer-only}\label{cor:financing-invariance}
\begin{enumerate}
\item A fixed structure is strictly edge-enforceable with zero expected enforcement if and only if its deviation graph is acyclic.
\item Under uncapped nonnegative transfers and the maintained penalty caps, strict edge-enforceability is independent of $\lambda\in[0,1]$.
\end{enumerate}
\end{corollary}
Indeed, the cycle conditions are vacuous for acyclic graphs; otherwise zero enforcement violates strict positivity because normalized cycle gains are nonnegative. The conditions are independent of $\lambda$ by \eqref{eq:nonnegative-cycle-gains}. If all cycle gains are zero, arbitrarily small positive enforcement suffices; a positive-gain cycle requires strictly positive aggregate enforcement. With capped transfers, even acyclic graphs may require auditing. Financing changes expenditure, not strict enforceability.
The cycle test also shows how certification can change enforcement
feasibility. By the designated-report requirement
\eqref{eq:nonrationing-route}, the report for cell $b$ must
contain $R_{s,b}$. If the literal cell certificate $R_{s,b}$ is
feasible and has finite disclosure cost, using it as the designated
report deletes every incoming deviation edge into $b$. Certification
can therefore break cycles that violate \eqref{eq:cycle-capacity},
although finer documentation may be more costly. More generally,
redesigning the structure can eliminate edges or alter the
gains on those that remain.

\subsection{Conditional enforcement expenditure}
\label{subsec:conditional-enforcement}

The cycle characterization determines whether a structure
can be enforced, but not which enforcement instruments are
least costly. Even when the deviation graph is acyclic and
transfers alone suffice, auditing may reduce public expenditure.
For an FI-EC-PBE $\sigma$ under SED, the ex-ante report-use masses are
\begin{equation}
    m_{s,a}(\sigma)
    :=
    \sum_{j=1}^J w_j\iota_{\sigma j}
    \sum_{q\in Q}\beta_{\sigma j}(q)\bar\pi(s\mid q)
    \mathbf 1\{a^*(q,s)=a\}.
    \label{eq:route-use-weight}
\end{equation}
By Proposition~\ref{prop:fixed-architecture-transparency}, these are precisely the masses of compliant report use. For a fixed nonnegative weight vector
$m_s=(m_{s,a})_{a\in\mathcal A_s^*}$,
the conditional enforcement problem holds these weights fixed:
\begin{equation}
\begin{aligned}
    \min_{\{t_{s,a},e_{s,a}\}}
    \quad&
    \sum_{a\in\mathcal A_s^*}m_{s,a}
    \left[t_{s,a}+
    \frac{\kappa_{s,a}}{\overline P_{s,a}}e_{s,a}\right]
    \\
    \text{subject to}\quad&
    t_{s,a}-t_{s,b}+e_{s,b}
    \geq\Gamma^\lambda_{s,a\to b},
    \qquad (a,b)\in E_s,
    \\
    &t_{s,a}\geq0,
    \qquad
    0\leq e_{s,a}\leq\overline P_{s,a},
    \quad a\in\mathcal A_s^*.
    \label{eq:conditional-lp}
\end{aligned}
\end{equation}

For a strictly edge-enforceable structure, Lemma~\ref{lem:strict-affine} identifies the displayed weak system with the closure of the strict-deterrence feasible set. By Lemma~\ref{lem:penalty-cap} and continuity of expenditure, its minimum equals the strict infimum. Adding public documentation expenditure $\lambda\sum_a m_{s,a}d_s(M_{s,a})$ gives conditional public cost.

The conditional problem admits a simple analytical solution for a structure with exactly one deviation edge
$a\to b$ at a fixed signal $s$. For each $c\in\mathcal A_s^*$, write
$m_c:=m_{s,c}$ and $d_c:=d_{s,c}$, with $m_a,m_b>0$, and let
\(
g:=\Gamma^\lambda_{s,a\to b}
\)
and
\(
g_+:=\max\{g,0\}.
\)

\begin{proposition}
\label{prop:single-edge-mix}
Under uncapped nonnegative transfers,
the infimal conditional \emph{public} cost, including financed
documentation on all reports, is
\begin{equation}
\label{eq:single-edge-optimal-cost}
\mathcal K^\lambda
=\lambda\sum_{c\in\mathcal A_s^*}m_c d_c+
\begin{cases}
 m_a g_+,
 &m_a\leq m_b\frac{\kappa_{s,b}}{\overline P_{s,b}},\\[2mm]
 m_b\frac{\kappa_{s,b}}{\overline P_{s,b}}
 \min\{g_+,\overline P_{s,b}\}
 +m_a(g_+-\overline P_{s,b})_+,
 &m_a>m_b\frac{\kappa_{s,b}}{\overline P_{s,b}}.
\end{cases}
\end{equation}
\end{proposition}

If $m_a<m_b\frac{\kappa_{s,b}}{\overline P_{s,b}}$, transfers alone minimize enforcement
expenditure, with $t_a=g_+$ and no auditing in the closure.
If $m_a>m_b\frac{\kappa_{s,b}}{\overline P_{s,b}}$, a minimizing choice in the closure uses auditing up to
$e_b=\min\{g_+,\overline P_{s,b}\}$, with any remaining
deterrence provided by a transfer
$t_a=(g_+-\overline P_{s,b})_+$.
At equality, any combination satisfying
$t_a+e_b=g_+$ and
$0\leq e_b\leq\min\{g_+,\overline P_{s,b}\}$
minimizes the weak relaxation. The other continuation instruments, including
those on isolated reports, can be zero. When $g<0$, zero transfers and zero enforcement satisfy strict deterrence. When $g=0$, the infimal deterrence expenditure is zero. If auditing the destination report is costly, this infimum is not attained; if auditing is costless, positive expected enforcement achieves strict deterrence at zero expenditure. More generally, the weak formulation computes the infimal expenditure, which need not be attained under strict SED.

The optimal mix depends on the relative costs of
deterrence: a unit provided through transfers costs $m_a$,
whereas a unit provided through auditing costs $m_b\frac{\kappa_{s,b}}{\overline P_{s,b}}$.
Thus, auditing can reduce public expenditure even when
the graph is acyclic and transfers alone suffice.
When auditing is cheaper but penalty capacity is insufficient,
the infimal expenditure is approached by combining capped auditing with positive transfers.
Since report-use frequencies depend on acquisition and
participation, the preferred instrument mix can also change
with the disclosure structure. The financing share can
affect both the deviation gain and public documentation
expenditure.

These capacity restrictions govern a single disclosure structure. Section~\ref{sec:screening} shows how self-selection from several regulatory policies generates additional capacity restrictions linking their reporting incentives.

Certification may increase documentation expenditure while reducing enforcement cost. Section~\ref{sec:endogenous-design} endogenizes the report-use weights through acquisition and participation.

\subsection{SED versus broad action transparency}
\label{subsec:sed-vs-at}

SED is a policy-level sufficient condition for transparency in the
entire mixed-strategy FI-EC-PBE correspondence. By Proposition
\ref{prop:fixed-architecture-transparency},
\begin{equation}
    \mathbb P^{SED}(\underline n)
    \subseteq\mathbb P^{AT}(\underline n)
    \subseteq\mathbb P^{FI}(\underline n).
    \label{eq:policy-class-inclusions}
\end{equation}

Define the infimal-cost belief-independent implementation value by
\begin{equation*}
    C^{SED}_\lambda(\underline n;\overline{\mathbf P})
    :=
    \inf_{\mathcal P\in\mathbb P^{SED}(\underline n)}
    \sup_{\sigma\in\Sigma^{FI}(\mathcal P)}
    RC^\lambda(\mathcal P,\sigma).
\end{equation*}
The cost criterion evaluates expenditure over the maintained FI-EC-PBE correspondence. By \eqref{eq:policy-class-inclusions}, \[  C^{AT}_\lambda(\underline n;\overline{\mathbf P})
    \leq
    C^{SED}_\lambda(\underline n;\overline{\mathbf P}).\]
Whenever the broad problem is feasible, \(C^{AT}_\lambda(\underline
n;\overline{\mathbf P})<\infty\), define the
\emph{belief-independent implementation premium}
\(
    \Pi_\lambda(\underline n;\overline{\mathbf P})
    :=
    C^{SED}_\lambda(\underline n;\overline{\mathbf P})
    -C^{AT}_\lambda(\underline n;\overline{\mathbf P})
    \in[0,+\infty],
\)
where \(\Pi_\lambda=+\infty\) if the broad problem is feasible but the SED class is
empty. If \(C^{AT}_\lambda=+\infty\), the premium is left undefined because even the
broad benchmark is infeasible. Thus SED replaces policy-specific equilibrium verification with a local
incentive certificate, but may pay for technologically feasible deviations
that never become equilibrium relevant. It is a conservative sufficient
condition, not a necessary condition for action transparency even across
all pure and mixed equilibria. A regulator concerned only with minimum
public expenditure under a fully specified equilibrium model weakly prefers
the broader AT feasibility standard. SED is attractive when reporting incentives must be verified independently of predicted acquisition patterns or off-path beliefs. The reduced acquisition analysis still uses FI.

\paragraph{Stability with respect to acquisition primitives.}
For fixed evidence, receiver payoffs, sender continuation payoffs, and
reporting/enforcement technology, SED inequalities do not depend on the
type distribution \(F\) or the sender's acquisition costs
\(c_\theta(q)\). A fixed SED policy therefore retains its
belief-independent reporting and on-path action-transparency guarantee as those acquisition-side primitives vary. Under the maintained finite environment, Proposition~\ref{prop:fixed-architecture-transparency} also guarantees FI-EC-PBE existence. Such changes can nevertheless alter participation, equilibrium expenditure,
and whether a required participation floor is met. In contrast, an AT
policy may rely on a quality remaining unacquired in the specified
environment, which need not survive changes in acquisition incentives.

\paragraph{Strictness and its limits.}
For a fixed policy with a nonempty finite edge set, SED implies a positive minimum
slack in \eqref{eq:sed-policy-ic}. With action cells and feasible response
sets held fixed, this offers local protection against sufficiently small
perturbations of the sender's continuation payoffs. It does not imply
robustness to arbitrary misspecification. Strict deterrence margins may converge to zero along expenditure-infimizing sequences. The SED premium therefore measures the cost of imposing strict deterrence rather than the cost of guaranteeing a prescribed positive margin.
For a fixed financing share, higher penalty caps or an expansion of the feasible evidence technology that preserves existing reporting structures and their costs weakly lower either benchmark's infimal expenditure,
whereas higher audit costs or a higher participation floor weakly
raise it. These monotonicities need not hold for the implementation
premium, which is the difference between the two values.
Public expenditure is incurred when reports are produced, transfers paid or audits conducted, not when these options are made available. Unused reporting routes and enforcement commitments can thus affect incentives without realized expenditure.

\subsection{Intermediate implementation benchmarks}
\label{subsec:intermediate-benchmarks}

\paragraph{Equilibrium reporting compliance.}
Action transparency requires correct receiver actions but does not
preclude truthful wrong-cell reporting. A policy $\mathcal P$ has
\emph{equilibrium reporting compliance} (ERC) if, for every
$\sigma\in\Sigma^{FI}(\mathcal P)$ and every designated report
$M_{s,b}$,
\begin{equation}\label{eq:erc-policy-compliance}
\Pr\nolimits_\sigma(\text{active},s,M_{s,b}\text{ submitted},
                   q\notin R_{s,b})=0.
\end{equation}
Thus every active sender uses the report designated for her
full-information action, almost surely, in every pure or mixed
FI-EC-PBE. ERC does not require compliant reporting to be strictly optimal under every pair of evidence-compatible receiver responses. Let $\mathbb P^{ERC}(\underline n)$ be the ERC policies
in $\mathbb P^{FI}(\underline n)$, and define
\begin{equation}\label{eq:erc-cost}
C_\lambda^{ERC}(\underline n;\overline{\mathbf P})
:=\inf_{\mathcal P\in\mathbb P^{ERC}(\underline n)}
\sup_{\sigma\in\Sigma^{FI}(\mathcal P)}RC^\lambda(\mathcal P,\sigma).
\end{equation}

\paragraph{Restricted strict edge deterrence.}
SED requires strict deterrence for every technologically
feasible quality, including qualities never acquired in
equilibrium. We introduce an intermediate benchmark,
\emph{restricted strict edge deterrence} (RSED), which
imposes the same requirement only on equilibrium-acquired
qualities.

For a policy $\mathcal P$, define the union of equilibrium-acquired qualities
\begin{equation}\label{eq:rsed-acquired-support}
Q^{\rm eq}(\mathcal P)
:=\bigcup_{\sigma\in\Sigma^{FI}(\mathcal P)}
\{q\in Q:\Pr\nolimits_\sigma(\text{active},q)>0\}.
\end{equation}
The union includes all pure and mixed FI-EC-PBEs. Because every signal has
positive probability at every quality, the same set is obtained by requiring
$\Pr_\sigma(\text{active},q,s)>0$ for any given signal $s$.
For each truthful cross-cell edge $a\to b$ and
$q\in R_{s,a}\cap M_{s,b}$, define the quality-specific
robust deviation gain
\begin{equation}\label{eq:rsed-quality-gain}
\begin{split}
\gamma^\lambda_{s,a\to b}(q;\mathbf M_s)
:={}&
\max_{c\in\mathcal A_s(M_{s,b})}v_s(q,c)
-\min_{c\in\mathcal A_s(M_{s,a})}v_s(q,c)\\
&+(1-\lambda)(d_{s,a}-d_{s,b}).
\end{split}
\end{equation}
The SED gain $\Gamma^\lambda_{s,a\to b}$
is the maximum of this expression over all qualities
generating the edge.

A policy $\mathcal P$ is RSED if, for every signal $s$
and truthful cross-cell edge $a\to b$,
\begin{equation}\label{eq:rsed-policy-ic}
t_{s,a}-t_{s,b}+e_{s,b}
>
\gamma^\lambda_{s,a\to b}(q;\mathbf M_s)
\end{equation}
holds for every $q\in Q^{\rm eq}(\mathcal P)\cap R_{s,a}\cap M_{s,b}$.
Thus, an edge generated only by qualities never
acquired in equilibrium imposes no RSED constraint.
For each equilibrium-acquired quality, RSED requires strict deterrence of every truthful cross-cell deviation, including deviations to unused reports, independently of the receiver's evidence-compatible responses.

Let $\mathbb P^{RSED}(\underline n)$ denote the
RSED policies in $\mathbb P^{FI}(\underline n)$,
and define
\begin{equation}\label{eq:rsed-cost}
C_\lambda^{RSED}(\underline n;\overline{\mathbf P})
:=
\inf_{\mathcal P\in\mathbb P^{RSED}(\underline n)}
\sup_{\sigma\in\Sigma^{FI}(\mathcal P)}
RC^\lambda(\mathcal P,\sigma).
\end{equation}
An empty feasible class has infimal cost $+\infty$.
SED implies RSED since acquired qualities are feasible; RSED implies ERC
since strict deterrence precludes wrong-cell reporting by acquired qualities;
ERC implies AT by Bayesian consistency and action-cell stability. Thus
\(
\mathbb P^{SED}\subseteq\mathbb P^{RSED}\subseteq\mathbb P^{ERC}\subseteq\mathbb P^{AT}.
\)
Unlike SED, RSED admissibility depends on endogenous equilibrium acquisition. The reduced SED characterization in Section~\ref{subsec:reduced-regulator-problem} therefore does not apply directly to RSED.
Section~\ref{subsec:finite-unified} characterizes
all four benchmarks jointly.

\paragraph{Decomposing the implementation premium.}
The policy-class inclusions yield
$C_\lambda^{AT}\le C_\lambda^{ERC}\le C_\lambda^{RSED}\le C_\lambda^{SED}$.
Whenever $C_\lambda^{SED}<\infty$, all four costs are finite and
\begin{equation}\label{eq:finite-premium-decomposition}
\begin{aligned}
\Pi_\lambda:=C_\lambda^{SED}-C_\lambda^{AT}
&=\underbrace{C_\lambda^{SED}-C_\lambda^{RSED}}_{\Pi_\lambda^{\rm off}}+\underbrace{C_\lambda^{RSED}-C_\lambda^{ERC}}_{\Pi_\lambda^{\rm robust}}+\underbrace{C_\lambda^{ERC}-C_\lambda^{AT}}_{\Pi_\lambda^{\rm proc}}.
\end{aligned}
\end{equation}
The components measure, respectively, the additional optimized expenditure
for strict deterrence of unacquired qualities \(\Pi_\lambda^{\rm off}\ge0\), belief-independent strict
incentives for equilibrium-acquired qualities \(\Pi_\lambda^{\rm robust}\ge0\), and compliant reporting
rather than merely correct actions \(\Pi_\lambda^{\rm proc}\ge0\). They are differences of \emph{globally optimized} costs: the regulator may reoptimize structures, transfers, and enforcement, changing acquisition, participation, and report-use probabilities.
Supplementary Appendix~\ref{sec:supp-financing} gives a family with $C_\lambda^{AT}=C_\lambda^{ERC}=C_\lambda^{RSED}$ and a strictly positive SED premium for some parameters. Supplementary Appendix~\ref{subsec:erc-gap-example} gives $C_0^{AT}<C_0^{ERC}<C_0^{RSED}=C_0^{SED}$. Hence each component can be positive.

The following benchmark isolates the role of coarse evidence in generating differences between the implementation requirements. Call the evidence technology \emph{action-pure} if, for every signal $s$ and nonempty action cell $R_{s,a}$, every feasible report containing $R_{s,a}$ coincides with that cell. Each admissible designated report then identifies its action cell, so truthful cross-cell deviations are impossible and no SED constraints arise. Hence
\[
\mathbb P^{SED}=\mathbb P^{RSED}=\mathbb P^{ERC}=\mathbb P^{AT}=\mathbb P^{FI}.
\]
Their implementation values coincide, including when all are infinite. The premium components vanish whenever the common value is finite, although expenditure on documentation and participation may still be necessary.

\paragraph{Financing and effective payments.}
For a fixed disclosure structure, define the effective-payment
vector $\tau$ by \eqref{eq:effective-public-payment}.
Sender incentives and public expenditure depend on
$\lambda$ and $t$ only through $\tau$, subject to the
nonnegativity constraint $\tau_{s,a}\geq\lambda d_{s,a}$.
This yields a common financing comparative static for
all four implementation benchmarks.

\begin{proposition}
\label{prop:financing-monotonicity}
Let $0\leq\lambda\leq\lambda'\leq1$, holding fixed
the evidence technology, penalty caps, participation
floor, and other primitives. Suppose nonnegative
transfers have no upper bound. For
$X\in\{AT,ERC,RSED,SED\}$,
\begin{equation}
\label{eq:public-financing-monotonicity}
C^X_\lambda(\underline n;\overline{\mathbf P})
\leq
C^X_{\lambda'}(\underline n;\overline{\mathbf P}).
\end{equation}
If an optimal policy at $\lambda$ exists with
$t_{s,a}\geq(\lambda'-\lambda)d_{s,a}$ for every
designated report, then equality holds for the
corresponding benchmark.
\end{proposition}

The proof adjusts transfers to preserve effective
payments, leaving all FI-EC-PBEs and public
expenditures unchanged. ERC reporting compliance is therefore
preserved. For RSED, this also
preserves the set of equilibrium-acquired qualities and
quality-specific deterrence margins. The reverse
adjustment is feasible under the stated transfer
slack. Thus, if the financing share were freely
chosen, $\lambda=0$ would be weakly optimal for
public expenditure. Nevertheless, the structures yielding the lowest infimal expenditure may change with $\lambda$,
and the premium
$\Pi_\lambda=C_\lambda^{SED}-C_\lambda^{AT}$
need not be monotone. Supplementary Appendix~\ref{sec:supp-financing} shows that the premium can remain constant, fall and subsequently rise, or decrease to zero.

\section{Optimal regulatory design}
\label{sec:endogenous-design}

We now characterize optimal expenditure when acquisition and participation, and hence report-use probabilities, respond endogenously to regulatory instruments. We first exploit the SED reduction and then characterize all four benchmarks jointly.

\subsection{Sender optimization and participation}

Let type $j$ have acquisition cost $c_{\theta_j}(q)$. Under SED and the maintained FI-EC-PBE refinement, a quality \(q\) uses the report assigned to
\(a^*(q,s)\) after signal \(s\). Because compliant use is never penalized and
auditing has no private cost, the payoff from any acquisition choice (including an unused quality) can be separated into
intrinsic payoffs and expected normalized compensation. Define the intrinsic acquisition payoff and the conditional compliant report-use
probabilities by
\begin{align*}
 B_j(q)&:=\sum_s\bar\pi(s\mid q)v_s(q,a^*(q,s))-c_{\theta_j}(q),\\
 m_r(q)&:=\bar\pi(s\mid q)\mathbf1\{a=a^*(q,s)\},\qquad r=(s,a).
\end{align*}
Here $r\in\mathcal C$, and $\mathbf m(q)$
is the row vector of these probabilities, with $\mathbf m(q)\mathbf1=1$.
The aggregate equilibrium report-use weights in \eqref{eq:route-use-weight}
are the corresponding probability-weighted sums of $m_r(q)$ across
participating types and acquired qualities.
Write $\widetilde t$ for the vector of normalized transfers defined in
\eqref{eq:normalized-edge-ic}. The expected normalized compensation and
compliant acquisition payoff are
\begin{align}
 W(q;\mathcal P)&:=\mathbf m(q)\widetilde t
 =\sum_s\bar\pi(s\mid q)\widetilde t_{s,a^*(q,s)},\notag\\
 V_j(q;\mathcal P)&:=B_j(q)+W(q;\mathcal P).
 \label{eq:sender-general-value}
\end{align}
For any policy, define the public expenditure associated with compliant reporting at quality $q$ by
\[
 R_q^\lambda(\mathcal P):=\sum_{r=(s,a)\in\mathcal C}m_r(q)g_{s,a}^\lambda,
\]
where $g_{s,a}^\lambda=\lambda d_{s,a}+t_{s,a}+\alpha_{s,a}\kappa_{s,a}$ is public expenditure per use of $M_{s,a}$. This is the expenditure that would arise if quality $q$ used its designated report following every signal. Under SED, it is equilibrium expenditure conditional on acquisition of $q$ (whenever that quality is acquired). By Lemma~\ref{lem:penalty-cap}, the least-cost implementation of a
given expected enforcement vector uses capped sanctions. Write its public
expenditure as
\begin{equation}\label{eq:finite-main-compliant-cost}
R_q^\lambda(\mathbf M,t,e)
=\sum_{s\in S}\bar\pi(s\mid q)
\left[
\lambda d_s(M_{s,a^*(q,s)})
+t_{s,a^*(q,s)}
+\frac{\kappa_{s,a^*(q,s)}}
{\overline P_{s,a^*(q,s)}}
e_{s,a^*(q,s)}
\right].
\end{equation}

Define the maximal active payoff, the set of participating types,
and the complete optimal-quality set for each participating type by \( V_j^{\mathcal P}:=\max_{q\in Q}V_j(q;\mathcal P),\;\)\(I(\mathcal P):=\{j:V_j^{\mathcal P}>0\},\;\) and \(Q_j^*(\mathcal P):=\arg\max_{q\in Q}V_j(q;\mathcal P)\) for all \(j\in I(\mathcal P).\)

Finiteness ensures that every maximum is attained. Disclosure structure
and transfers affect acquisition through the sender's privately financed
share $(1-\lambda)d_s(M)$ and transfers. Audit expenditure matters to the
regulator but not directly to a compliant sender. The participation set
is the same across all FI-EC-PBEs under SED, even when acquisition is not
unique. Hence robust participation reduces to
\(
 n(\mathcal P):=\sum_{j\in I(\mathcal P)}w_j\geq\underline n.
\)

\subsection{Reduced SED regulator problem}
\label{subsec:reduced-regulator-problem}

This subsection reduces the belief-independent implementation
problem $C^{SED}_\lambda$ to the choice of disclosure
structure and transfers. The reduction goes beyond
setting penalties at their caps: conditional on the
structure and transfers, expected enforcement does not
affect compliant acquisition or participation and can
therefore be optimized out report by report.

For a fixed pair $(\mathbf M,t)$, write $V_j(q;\mathbf M,t)$ for
\eqref{eq:sender-general-value}, which does not depend on enforcement.
Use $I(\mathbf M,t)$ and $Q_j^*(\mathbf M,t)$ for the corresponding
participating types and optimal-quality sets, and
$n(\mathbf M,t)=\sum_{j\in I(\mathbf M,t)}w_j$ for their mass.
Different FI-EC-PBEs can select different qualities in $Q_j^*(\mathbf M,t)$
without changing participation. For every target report \(M_{s,b}\), define its infimal SED enforcement
requirement conditional on \((\mathbf M,t)\) by
\[
e_{s,b}^{SED,\inf}(\mathbf M_s,t_s)
=
\max\left(
\{0\}\cup
\left\{
\Gamma^\lambda_{s,a\to b}(\mathbf M_s)
-t_{s,a}+t_{s,b}:(a,b)\in E_s
\right\}
\right);
\]

This object is the positive part of the largest residual
gain from deviating into report $b$ after accounting
for transfer differences. It is determined entirely by the structure and transfer
differences. Since the same expected
penalty deters every incoming deviation, enforcement
is determined by the most attractive such deviation.

For fixed $(\mathbf M,t)$, an \emph{SED enforcement completion} is a vector $e$ of expected enforcement levels satisfying the penalty caps and all SED inequalities. The following theorem characterizes when such a vector exists and the infimal expenditure over these completions. 

\begin{theorem}
\label{thm:general-sed-reduction}
Fix an admissible disclosure structure $\mathbf M$ and nonnegative transfers $t$.
\begin{enumerate}
\item An SED enforcement completion exists if and only if, for every signal $s$ and report with an incoming edge,
\begin{equation}
\max_{a:(a,b)\in E_s}\{\Gamma^\lambda_{s,a\to b}(\mathbf M_s)-t_{s,a}+t_{s,b}\}<\overline P_{s,b}.
\label{eq:sed-feasibility}
\end{equation}
When this condition holds, the componentwise infimal enforcement vector is $e^{SED,\inf}(\mathbf M,t)$. 
\item If \eqref{eq:sed-feasibility} holds and $n(\mathbf M,t)\geq\underline n$, the infimal worst-equilibrium expenditure over SED completions is
\begin{equation}
\widehat C^{SED}_\lambda(\mathbf M,t)
:=
\sum_{j\in I(\mathbf M,t)}w_j
\max_{q\in Q_j^*(\mathbf M,t)}
R_q^\lambda(\mathbf M,t,e^{SED,\inf}(\mathbf M,t)).
\label{eq:reduced-robust-cost}
\end{equation}
Consequently,
\begin{equation}
C^{SED}_\lambda(\underline n;\overline{\mathbf P})
=
\inf_{\mathbf M,t\geq0}
\widehat C^{SED}_\lambda(\mathbf M,t),
\label{eq:reduced-sed-regulator-problem}
\end{equation}
where the infimum ranges over all disclosure
structures $\mathbf M$ and nonnegative transfer vectors $t$
satisfying \eqref{eq:sed-feasibility} and
$n(\mathbf M,t)\geq\underline n$.
\end{enumerate}
\end{theorem}

By the cycle-capacity theorem, $C_\lambda^{SED}<\infty$ if and only if some admissible structure is strictly edge-enforceable. Necessity follows from SED; for sufficiency, take its strict instruments and raise all transfers by a common constant until every type strictly participates. The shift preserves reporting inequalities, and the reduced FI-EC-PBE problem then guarantees the participation floor.

For a fixed SED policy under FI, there is a pure equilibrium in which each participating type selects the optimal quality that is most costly to the regulator, and mixing cannot increase expenditure. The reduction thus eliminates audits and penalties from the regulator's optimization without requiring a unique sender-optimal quality. Transfers still
affect acquisition incentives and the enforcement
needed to deter deviations, so their choice must
account for endogenous acquisition and participation.

\subsection{Finite LP characterization under SED}
\label{subsec:finite-sed}

The preceding reduction permits a finite LP characterization based solely on acquisition and participation regimes. Under SED, no enumeration of receiver responses or reporting plans is required.

Fix $\mathbf M\in\mathbb M$ and use the common designated index set $\mathcal C$ from Section~\ref{sec:general-environment}.
Write
$d_r=d_s(M_{s,a})$ for its documentation cost,
$\kappa_r=\kappa_{s,a}$ for its audit cost, and
$p_r=\overline P_{s,a}>0$ for the penalty cap.

The regulator chooses a vector of transfers and a vector of
expected enforcement levels,
\[
t=(t_r)_{r\in\mathcal C},\qquad
e=(e_r)_{r\in\mathcal C}.
\]
An expected enforcement level $e_r=\alpha_r P_r$ can be
implemented at lowest audit cost by setting the penalty at
its cap, $P_r=p_r$, and the audit probability to
$\alpha_r=e_r/p_r$. This expected-enforcement representation preserves sender
incentives and the FI-EC-PBE correspondence. We can
therefore restrict attention to the instrument vector
$z=(t,e)$ in
\[
\mathcal Z_{\mathbf M}
:=
\left\{
z=(t,e):
t_r\geq0,\quad 0\leq e_r\leq p_r
\quad\forall r\in\mathcal C
\right\}.
\]
For the fixed structure $\mathbf M$, the policy induced by $z=(t,e)$ is
\[
\mathcal P(z):=\left(\mathbf M,(t_r,e_r/p_r,p_r)_{r\in\mathcal C}\right),
\]
where the instruments in each triple are the transfer, audit probability, and penalty. The dependence on the fixed structure is suppressed.

For the regime LP, abbreviate
the compliant acquisition payoff from \eqref{eq:sender-general-value} by \( V_{jq}(t):=V_j(q;\mathbf M,t).\)
Let $\mathcal Z_{\rm str}^{SED}(\mathbf M)$
denote the feasible instrument vectors $z=(t,e)$,
with $t_r\geq0$ and $0\leq e_r\leq p_r$,
satisfying all SED inequalities strictly and
the participation floor. Each such vector
induces an acquisition--participation regime
\begin{equation}\label{eq:finite-main-induced-regime}
\begin{aligned}
\mathcal R(\mathbf M,t,e)
=(I(t),(Q_j(t))_{j\in I(t)}),
\end{aligned}
\end{equation} where $I(t):=I(\mathbf M,t)$ and $Q_j(t):=Q_j^*(\mathbf M,t)$ for all $j\in I(t)$.

For a candidate acquisition--participation regime $\mathcal R=(I,(Q_j)_{j\in I})$, with each $Q_j$ a nonempty subset of $Q$, define the instruments inducing it exactly by
\begin{equation}\label{eq:finite-main-strict-regime-set}
\mathcal Z_{\rm str}^{SED}(\mathbf M,\mathcal R)
:=
\bigl\{z=(t,e)\in
\mathcal Z_{\rm str}^{SED}(\mathbf M):
\mathcal R(\mathbf M,t,e)=\mathcal R
\bigr\}.
\end{equation}
Let $\mathcal R_{\rm str}(\mathbf M)$ be the finite collection of regimes with nonempty inducing set $\mathcal Z_{\rm str}^{SED}(\mathbf M,\mathcal R)$ and satisfying the participation floor. For each such regime, let $\overline{\mathcal Z}^{SED}(\mathbf M,\mathcal R)$ denote the closure of $\mathcal Z_{\rm str}^{SED}(\mathbf M,\mathcal R)$.
By Lemma~\ref{lem:strict-affine}, strict inducibility permits the strict inequalities to be weakened in this closure. Appendix~\ref{app:finite-sed-lp} gives the explicit constraints.

Define the infimal worst-equilibrium expenditure
of the induced regime by
\begin{equation}\label{eq:finite-main-sed-regime-lp}
V_\lambda^{SED}(\mathbf M,\mathcal R)
:=
\min_{z=(t,e)\in
\overline{\mathcal Z}^{SED}(\mathbf M,\mathcal R)}
\sum_{j\in I}w_j
\max_{q\in Q_j}
R_q^\lambda(\mathbf M,t,e).
\end{equation}
The maximum accounts for the most costly optimal quality of each participating type. The problem has an equivalent finite LP formulation.

\begin{proposition}
\label{prop:finite-sed-lp}
Under the maintained model,
\begin{equation}
\label{eq:finite-sed-architecture-lp}
C_\lambda^{SED}(\underline n;\overline{\mathbf P})
=
\min_{\substack{
\mathbf M\in\mathbb M\\
\mathcal R\in\mathcal R_{\rm str}(\mathbf M)
}}
V_\lambda^{SED}(\mathbf M,\mathcal R).
\end{equation}
\end{proposition}

The outer enumeration is finite, and each regime value is obtained from a finite LP (Appendix~\ref{app:finite-sed-lp}). An empty minimum equals $+\infty$. The following subsection extends the finite characterization to the weaker implementation requirements.

\subsection{A unified LP characterization}
\label{subsec:finite-unified}

The preceding characterization exploits SED. Under weaker implementation requirements, reporting strategies and receiver responses cannot generally be eliminated. We therefore develop a common finite LP characterization for all four benchmarks. Fix $\mathbf M\in\mathbb M$ and use the instrument notation of Section~\ref{subsec:finite-sed}.

\paragraph{Common instrument cells and worst-equilibrium expenditure.}
The regulator's instruments affect sender incentives and
hence the set of equilibria. To separate these effects from
expenditure minimization, we partition
$\mathcal Z_{\mathbf M}$ into regions within which all
relevant incentive comparisons have fixed signs.

A pure \emph{active contingent plan}
$h=(q,(b_s)_{s\in S})$ specifies an experiment
quality $q\in Q$ and, following each signal $s$,
a truthful designated report $M_{s,b_s}$, with
$q\in M_{s,b_s}$. Let $\mathcal H$ denote the
finite set of such plans, and let $\varnothing$
denote inactivity. For $h\in\mathcal H$, write
$q(h)=q$ and $b_s(h)=b_s$.

A candidate receiver action profile $A=(a_r)_{r\in\mathcal C}$ specifies the receiver's actual action following every approved signal--report pair, including unused ones. For $r=(s,b)$, the candidate response $a_r\in\mathcal A$ need not equal the designated action $b$; its compatibility with receiver beliefs is tested below.

For type $j$, the expected payoff from an active plan $h$ under
receiver action profile $A$ is
\begin{equation}\label{eq:atlp-plan-payoff}
\begin{aligned}
V_j(h;z,A):={}&\sum_{s\in S}\bar\pi(s\mid q(h))
U_s^{\mathcal P(z)}\bigl(q(h),M_{s,b_s(h)},a_{s,b_s(h)}\bigr)\\
&-c_{\theta_j}(q(h)).
\end{aligned}
\end{equation}
Set $V_j(\varnothing;z,A):=0$. These payoffs are affine in $z$.

Two families of comparisons suffice. First, for each sender type $j$,
candidate receiver action profile $A$, and pair of plans
$h,h'\in\mathcal H\cup\{\varnothing\}$, compare
$V_j(h;z,A)-V_j(h';z,A)$. The sign determines which plan is
preferred, or whether the sender is indifferent.

The second family determines the FI survivor sets. For any signal $s$, quality $q$ and two distinct truthful approved reports $C,M$, consider the affine differences
\[
 U_s^{\mathcal P(z)}(q,C,c)-U_s^{\mathcal P(z)}(q,M,a),
 \qquad c\in\mathcal A_s(C),\quad a\in\mathcal A_s(M).
\]
Report $M$ is uniformly strictly dominated for $q$ by $C$ precisely when all these differences are positive. Quality $q\in M$ survives the FI test at $M$ if no truthful alternative satisfies this condition. Fixing the signs of these comparisons therefore fixes the survivor sets and the admissible belief supports at unused reports.

The continuation comparisons also determine deterrence. For each
signal $s$ and truthful cross-action deviation edge
$(a,b)\in E_s$, define the SED margin
\begin{equation}\label{eq:finite-common-margin}
\Delta^\lambda_{s,a\to b}(\mathbf M,z)
:=
t_{s,a}-t_{s,b}+e_{s,b}
-\Gamma^\lambda_{s,a\to b}(\mathbf M_s).
\end{equation}
SED requires this margin to be strictly positive for every
edge. For each quality $q\in R_{s,a}\cap M_{s,b}$
generating that edge, define the quality-specific margin
\begin{equation}\label{eq:finite-rsed-margin}
\Delta^\lambda_{s,a\to b}(q;\mathbf M,z)
:=
t_{s,a}-t_{s,b}+e_{s,b}
-\gamma^\lambda_{s,a\to b}(q;\mathbf M_s).
\end{equation}
RSED requires strict positivity of the latter margins only
for qualities acquired with positive probability in at least
one FI-EC-PBE. The quality-specific margin equals the minimum of
$U_s^{\mathcal P}(q,M_{s,a},c)-U_s^{\mathcal P}(q,M_{s,b},c')$
over $c\in\mathcal A_s(M_{s,a})$ and $c'\in\mathcal A_s(M_{s,b})$;
the full SED margin is the minimum of these margins over the qualities generating the edge. Their signs are therefore already fixed by the continuation comparisons, so no additional partitioning comparisons are needed.

Collect the two families of comparisons. For each
comparison, distinguish whether its value is positive,
negative, or zero. A \emph{sign cell} is the set of feasible
instrument vectors generating one particular pattern of
signs. Let $\mathbb K(\mathbf M)$ denote the resulting
finite collection of nonempty sign cells, each described by finitely many affine equalities and strict or weak inequalities. Cells in which one or more payoff differences equal zero (equality cells) are retained because indifference between optimal plans can support mixed equilibria.

By construction, throughout any cell
$\mathcal K\in\mathbb K(\mathbf M)$, the sender's optimal
contingent-plan sets, the FI survivor sets, and the signs
of all SED and RSED margins remain unchanged.

\medskip
\noindent\textit{Equilibrium distributions within a cell.}
Fix a sign cell $\mathcal K$ and a candidate receiver action profile $A$. Define the maximal active payoff $V_j^*(z;A):=\max_{h\in\mathcal H}V_j(h;z,A)$. For any $z\in\mathcal K$, the set of sender best-response plans, incorporating the inactivity convention, is
\[
 H_j^*(A,\mathcal K)=
 \begin{cases}
 \{\varnothing\},&V_j^*(z;A)\leq0,\\
 \displaystyle\arg\max_{h\in\mathcal H}V_j(h;z,A),&V_j^*(z;A)>0.
 \end{cases}
\]
This set does not depend on the choice of $z$ within the cell because the signs of all plan-payoff comparisons are fixed. A strategy vector $x=(x_{jh})_{j,h}$ records the probabilities with which each type $j$ chooses the plans in $\mathcal H\cup\{\varnothing\}$. The weights are nonnegative, sum to one for each type, and are zero outside $H_j^*(A,\mathcal K)$. For $r=(s,b)$ define the joint and marginal report-use probabilities by
\[
 m_{r,q}(x)=\bar\pi(s\mid q)\sum_{j=1}^J w_j
 \sum_{\substack{h\in\mathcal H:q(h)=q,\ b_s(h)=b}}x_{jh},
 \qquad m_r(x)=\sum_{q\in Q}m_{r,q}(x).
\]

Let $T\subseteq\mathcal C$ be a candidate set of on-path signal--report pairs. The path-status constraints are $m_r(x)>0$ for $r\in T$ and $m_r(x)=0$ for $r\notin T$. At a used pair $r=(s,b)\in T$, the Bayesian probability of quality $q$ is $m_{r,q}(x)/m_r(x)$. Multiplying the receiver's payoff comparisons by the positive denominator $m_r(x)$ gives linear constraints in $x$, independent of $z$. At an unused pair $r\notin T$, the action $a_r$ must be optimal under some belief supported on the FI survivor set (or the literal report when that set is empty).

Let $X_{A,T}(\mathcal K)$ be the set of strategy vectors satisfying sender optimality, the path-status constraints, and Bayesian receiver optimality on $T$. If any specified action at an unused report cannot be justified by an FI-compatible belief, set $X_{A,T}(\mathcal K)=\varnothing$. The explicit linear constraints, including the receiver priority rule, are given in Appendix~\ref{app:finite-unified-lp}. The resulting equilibrium strategy sets are independent of the particular $z\in\mathcal K$ because sender best responses and FI survivor sets remain fixed there.

Each nonempty $X_{A,T}(\mathcal K)$ is bounded and defined by finitely many affine equalities and strict or weak inequalities. Its closure is a polytope, that is, a bounded set described by finitely many affine equalities and weak inequalities.
Let $\operatorname{Vert}(P)$ denote the set of
vertices of a polytope $P$. Define
\[
\mathbb V(\mathbf M,\mathcal K)
:=
\bigcup_{\substack{
A,\;T\subseteq\mathcal C:\\
X_{A,T}(\mathcal K)\neq\varnothing
}}
\operatorname{Vert}
\bigl(\overline{X_{A,T}(\mathcal K)}\bigr).
\]

\medskip
\noindent\textit{Minimizing worst-equilibrium expenditure.}
Under the capped-sanction representation, the previously defined expenditure per use of report $r$ becomes
\(
 g_r^\lambda(z)=\lambda d_r+t_r+\frac{\kappa_r}{p_r}e_r,
\)
which is affine in $z$.
Therefore, expected expenditure under equilibrium strategy
distribution $x$ is
\(
G_\lambda(z,x)
:=
\sum_{r\in\mathcal C}
m_r(x)g_r^\lambda(z).
\)

The regulator minimizes worst-equilibrium expenditure rather than selecting a favourable equilibrium.
For fixed $z$, expenditure is linear in $x$, so its
supremum over the equilibrium-strategy sets equals the
maximum over the vertices of their closures:
\[
\sup_{\sigma\in\Sigma^{FI}(\mathcal P(z))}
RC^\lambda(\mathcal P(z),\sigma)
=
\max_{x\in\mathbb V(\mathbf M,\mathcal K)}
G_\lambda(z,x),
\qquad z\in\mathcal K.
\]

For a cell with a nonempty equilibrium vertex collection, the regulator's
infimal worst-equilibrium expenditure within the cell is therefore
\begin{equation}\label{eq:finite-common-cell-lp}
V_\lambda(\mathbf M,\mathcal K)
:=
\min_{z\in\overline{\mathcal K}}
\max_{x\in\mathbb V(\mathbf M,\mathcal K)}
G_\lambda(z,x).
\end{equation}
The inner maximum gives the expenditure supremum across equilibria in the cell, while the outer minimization selects the policy instruments. The objective is the maximum of finitely many affine functions of $z$, so its epigraph formulation is an LP; see Appendix~\ref{app:finite-unified-lp}.

The vertices are taken from closures of the equilibrium strategy sets for instruments inside the cell; they need not themselves represent equilibria. By Lemma~\ref{lem:strict-affine} and continuity, optimization over the instrument-cell closure recovers the within-cell infimum using these same vertices. A boundary instrument vector may turn strict incentive comparisons into equalities, changing the equilibrium correspondence or violating the participation or implementation requirements. Thus the closed LP computes an infimum approached from within the original cell, not necessarily the expenditure of an admissible boundary policy.

\paragraph{Independent admissibility tests.}
Let $\mathcal I^{FI}$ be the collection of pairs
$(\mathbf M,\mathcal K)$ for which at least one
FI-EC-PBE exists and every such equilibrium satisfies the
participation floor. Let $Q^{\rm eq}(\mathbf M,\mathcal K)$
be the union of qualities acquired with positive probability in at least one equilibrium for the cell, as in \eqref{eq:rsed-acquired-support}. A quality $q$ belongs to this set if some $X_{A,T}(\mathcal K)$ contains an $x$ satisfying
\(
 \sum_{r\in\mathcal C}m_{r,q}(x)>0.
\)
Membership is checked by asking whether the linear constraints for each candidate equilibrium strategy set have a solution satisfying this additional positive-mass inequality. Lemma~\ref{lem:strict-affine} turns each such feasibility check into an ordinary LP. There are finitely many candidate profiles and on-path sets, all independent of $z$ within the cell. Define the unconditional
probability of wrong-cell reporting under $x$ by
\(
 \operatorname{NC}_{\mathbf M}(x):=\sum_{r=(s,b)\in\mathcal C}
                  \sum_{q\notin R_{s,b}}m_{r,q}(x).
\)
It is nonnegative and linear in $x$. Independently define
\begin{align*}
 \mathcal I^{AT}&:=\{(\mathbf M,\mathcal K)\in\mathcal I^{FI}:
       \text{every FI-EC-PBE is action-transparent}\},\\
 \mathcal I^{ERC}&:=\bigl\{(\mathbf M,\mathcal K)\in\mathcal I^{FI}:
       \operatorname{NC}_{\mathbf M}(x)=0
       \text{ for every }x\in\mathbb V(\mathbf M,\mathcal K)\bigr\},\\
 \mathcal I^{RSED}&:=\bigl\{(\mathbf M,\mathcal K)\in\mathcal I^{FI}:
       \Delta^\lambda_{s,a\to b}(q;\mathbf M,z)>0
       \text{ for all }z\in\mathcal K,\\
 &\hspace{23mm}s\in S,\ (a,b)\in E_s,\
       q\in Q^{\rm eq}(\mathbf M,\mathcal K)
          \cap R_{s,a}\cap M_{s,b}\bigr\},\\
 \mathcal I^{SED}&:=\{(\mathbf M,\mathcal K)\in\mathcal I^{FI}:
       \Delta^\lambda_{s,a\to b}(\mathbf M,z)>0
       \text{ for all }s\in S,\ (a,b)\in E_s,
       \text{ and }z\in\mathcal K\}.
\end{align*}
Each of the four implementation conditions is either satisfied throughout a sign cell or violated throughout it. AT can be checked by testing whether any equilibrium strategy set admits positive mass $m_{r,q}(x)$ with $a_r\neq a^*(q,s)$ for $r=(s,b)$. ERC can be checked by testing for positive wrong-cell report mass. Equivalently, the continuous nonnegative linear function $\operatorname{NC}_{\mathbf M}$ is zero at every equilibrium if and only if it is zero at every closure vertex. For RSED and SED the relevant margins have fixed signs, and RSED uses the acquired-quality set just determined. The index sets are defined independently; nevertheless,
\begin{equation}\label{eq:finite-common-nesting}
 \mathcal I^{SED}\subseteq\mathcal I^{RSED}
 \subseteq\mathcal I^{ERC}\subseteq\mathcal I^{AT}.
\end{equation}
SED's strict inequalities apply to all feasible qualities, while RSED
requires them only for equilibrium-acquired qualities. Under RSED,
each such quality strictly prefers its compliant report to every
truthful wrong-cell report under all compatible receiver responses;
therefore RSED implies ERC. Under ERC, each on-path report is used only
by qualities in its designated action cell. Bayesian consistency and
Lemma~\ref{lem:action-cell-stability} then imply AT. 

\begin{theorem}
\label{thm:finite-unified-lp}
Under the maintained model, all four implementation infima are obtained from the same finite
family of cell-specific linear programs:
\begin{equation}\label{eq:finite-unified-values}
\begin{aligned}
 C_\lambda^{X}(\underline n;\overline{\mathbf P})
  &=\min_{(\mathbf M,\mathcal K)\in\mathcal I^{X}}
    V_\lambda(\mathbf M,\mathcal K), \quad X\in \{AT, ERC, RSED, SED\}
 \end{aligned}
\end{equation}
All four index families are finite and determined by the cell-wise feasibility tests and signs of deterrence margins described above; empty minima equal $+\infty$. A cell LP computes an
infimum over its admissible policies, even when its closed optimizer
is not itself admissible.
\end{theorem}

The benchmarks differ only in their admissible cells, not in the accounting of public expenditure. The characterization is exact, but the number of disclosure structures, sign cells and candidate equilibrium supports may be large; no computational complexity bound is established.

\section{Screening through regulatory policies}
\label{sec:screening}

The preceding analysis imposes a common policy on all sender types. An authority may instead offer alternative certification and enforcement policies from which senders select. This permits differentiation according to privately known acquisition costs, but policy selection must itself be incentive compatible. We ask whether individually enforceable structures can be combined in a menu and whether the resulting differentiation reduces expenditure. We restrict attention to SED policies, for which compliant reporting and policy-conditional FI reduce the sender's problem to the choice of a policy--quality pair. The regulator must still satisfy reporting and selection incentives jointly.

\subsection{Policy menus and self-selection}
\label{subsec:screening-model}

The regulator commits to a nonempty finite menu $\mathfrak P=(\mathcal P^1,\ldots,\mathcal P^N)$ of SED policies, each with its own disclosure structure $\mathbf M^k$ and instruments $(t^k,\alpha^k,P^k)$, with expected enforcement $e^k=\alpha^k P^k$ componentwise. After observing her type, the sender either remains inactive or selects a policy $k$ and subsequently chooses quality $q$. The chosen policy is observable to the receiver and binding for the remainder of the game. The subsequent timing and primitives are unchanged. Selecting a policy entails no additional fee, and offering a policy entails no fixed administrative cost. A policy selection is not a commitment to acquire a particular quality.

Extend Definition~\ref{def:fi-ec-pbe-sequel} to decision histories $(k,s,M)$: experiment consistency requires a quality belief supported on $M$ and conditional state beliefs $\mu(\cdot\mid q,s)$; Bayes' rule applies on path. At every unused history, including a history in an unselected policy, the quality belief is supported on $S_s^{\mathcal P^k}(M)$ whenever that set is nonempty. This policy-conditional version of FI applies within the selected policy, including a policy unused in equilibrium. No separate forward-induction restriction is imposed on beliefs at the policy-selection stage. Since type is independent of the state and selection precedes testing, experiment consistency follows from Bayes' rule on path.

Let $\widetilde t^k_{s,a}=t^k_{s,a}-(1-\lambda)d^k_{s,a}$ as in
\eqref{eq:normalized-edge-ic}, where $d^k_{s,a}=d_s(M^k_{s,a})$.
Using the decomposition in \eqref{eq:sender-general-value}, write
\begin{equation}\label{eq:menu-utility}
 W^k(q):=W(q;\mathcal P^k),\qquad
 V_j(k,q):=V_j(q;\mathcal P^k)=B_j(q)+W^k(q).
\end{equation}
Write $I(\mathfrak P)=\{j:\max_{k,q}V_j(k,q)>0\}$ for the participating types.
As in the common-policy problem, for each $j\in I(\mathfrak P)$ let
$Q_j^*(\mathfrak P)=\arg\max_{(k,q)\in\{1,\ldots,N\}\times Q}V_j(k,q)$
denote the complete set of optimal active choices, now policy--quality pairs
rather than qualities alone. The conditional public expenditure
$R_q^\lambda(\mathcal P^k)$ uses the actual audit probabilities of policy $k$;
for expenditure minimization we may use the capped-sanction representation
\eqref{eq:finite-main-compliant-cost} without loss.

Introducing policy selection could, in principle, reintroduce dependence on receiver beliefs, particularly following deviations to policies that are unused in equilibrium. The following lemma establishes that SED, together with policy-conditional FI-EC-PBE, preserves the earlier reduction: the equilibrium problem reduces to optimal policy--quality choices, and these choices can be selected independently across types. This yields an exact, type-separable expression for worst-equilibrium expenditure.

\begin{lemma}\label{lem:menu-reduction}
Under policy-conditional FI-EC-PBE, every menu of SED policies has a pure equilibrium; every maintained equilibrium features compliant reporting and action transparency. The active types are exactly $I(\mathfrak P)$, and every distribution over $Q_j^*(\mathfrak P)$ for each active type can be supported in equilibrium. Thus its worst-equilibrium expenditure is
\begin{equation}\label{eq:menu-worst-cost}
 \sum_{j\in I(\mathfrak P)}w_j\max_{(k,q)\in Q_j^*(\mathfrak P)}R_q^\lambda(\mathcal P^k).
\end{equation}
\end{lemma}

The lemma extends the common-policy reduction from optimal qualities to optimal policy--quality pairs. For fixed disclosure structures and transfers, expected enforcement levels do not enter the reduced sender payoffs provided every policy satisfies SED. Enforcement can therefore be optimized separately within each policy, as in Theorem~\ref{thm:general-sed-reduction}(1), without changing participation or the sets of optimal policy--quality pairs. Define $C_\lambda^{SED,\mathrm{menu}}(\underline n;\overline{\mathbf P})$ as the infimum of \eqref{eq:menu-worst-cost} over such menus satisfying $\sum_{j\in I(\mathfrak P)}w_j\geq\underline n$. The common-policy value $C_\lambda^{SED}$ is recovered by restricting $N=1$. 

Moreover, $C_\lambda^{SED,\mathrm{menu}}<\infty$ if and only if $C_\lambda^{SED}<\infty$. To see this, retain any entry of a feasible SED menu as a common policy and add a sufficiently large constant to every transfer at every signal. This preserves reporting incentive differences and raises every active acquisition payoff by that constant, inducing full participation. Conversely, a common SED policy is a singleton menu. Menus can therefore reduce expenditure or support particular sorting patterns, but cannot make SED implementation feasible if no common SED policy is feasible.

\subsection{Joint reporting and screening feasibility}
\label{subsec:joint-capacity}

Even if each structure can be enforced individually, the associated policies may not support the intended sorting of types. Fix $N$ admissible disclosure structures and an intended policy--quality pair $(k_j,q_j)$ for each type $j$. Reporting constraints govern the sender's choice of report after acquisition and the public signal; selection constraints govern the earlier choice of policy and quality. In policy $k$, the normalized reporting constraint for an edge $a\to b$ is
\[
 \widetilde t^k_{s,a}-\widetilde t^k_{s,b}+e^k_{s,b}>H^k_{s,a\to b},
\]
where $H^k_{s,a\to b}=H_{s,a\to b}(\mathbf M_s^k)$. The transfer difference and expected enforcement level must together exceed the normalized response gain. For selection, the intended pair must be at least as attractive as any alternative $(k,q)$. Using \eqref{eq:menu-utility}, this requires
\[
 V_j(k_j,q_j)\geq V_j(k,q)
 \quad\Longleftrightarrow\quad
 W^{k_j}(q_j)-W^k(q)\geq B_j(q)-B_j(q_j).
\]
When $q=q_j$, intrinsic payoffs cancel, so the comparison depends only on the expected normalized compensation offered by the two policies for the same quality.

Let $\widetilde t=(\widetilde t^k_{s,a})_{k,s,a}$ denote the stacked vector
of normalized transfers. Index a within-signal reporting edge by $(r,r')$, with $r=(s,a)$ and $r'=(s,b)$, and its occurrence in policy $k$ by $\ell=(k,r,r')$. Define
$D_\ell\widetilde t=\widetilde t^k_{s,a}-\widetilde t^k_{s,b}$, and write
$H_\ell=H^k_{s,a\to b}:=H_{s,a\to b}(\mathbf M_s^k)$ and
$p_\ell=\overline P_{s,b}$. Let $\mathbf m^k(q)$ denote the compliant
report-use row vector conditional on policy $k$ and quality $q$, embedded
in the menu-wide report space, with components
\[
 [\mathbf m^k(q)]_{k',s,a}=\mathbf1\{k'=k\}\bar\pi(s\mid q)
 \mathbf1\{a=a^*(q,s)\}.
\]
Thus $\mathbf m^k(q)\widetilde t=W^k(q)$ and
$\mathbf m^k(q)\mathbf1=1$. For each policy--quality comparison set
\[
 \Delta\mathbf m_{jkq}=\mathbf m^{k_j}(q_j)-\mathbf m^k(q),\qquad
 \Delta B_{jkq}=B_j(q)-B_j(q_j).
\]
In this notation, the two families of constraints become \( D_\ell\widetilde t+e^k_{s,b}>H_\ell\) (reporting) and \(\Delta\mathbf m_{jkq}\widetilde t\geq\Delta B_{jkq}\) (selection).
The first compares two report-contingent transfers within a policy and incorporates enforcement. The second compares the expected normalized compensation across policy--quality pairs; expected enforcement levels do not enter these payoffs under SED.
Call nonnegative weights $(\xi,\zeta)$ on these two families of constraints
\emph{balanced} if
\begin{equation}\label{eq:menu-balance}
 \sum_\ell\xi_\ell D_\ell+\sum_{j,k,q}\zeta_{jkq}\Delta\mathbf m_{jkq}=0.
\end{equation}
Unlike a reporting constraint, a policy--quality comparison may involve expected transfers across several signals and policies rather than the difference between two individual transfers. The balance condition ensures that the weighted sum of the two families cancels every transfer component.

Balanced combinations generalize the transfer cancellation along ordinary directed cycles in Section~\ref{subsec:cycle-inequalities}. After transfers cancel, the weighted enforcement terms must cover the weighted reporting and selection gains, strictly if a strict constraint receives positive weight. A balanced restriction with negative total gain can be satisfied without enforcement; positive total gain requires positive enforcement if the restriction is feasible at all. Zero total gain also requires positive enforcement if a positively weighted constraint is strict and reporting constraints carry positive weight; with only selection constraints, enforcement cannot resolve a violated balanced restriction. Mixed combinations can thus require enforcement even when every within-policy deviation graph is acyclic. Auditing can support screening by preserving transfer differences that would otherwise be incompatible with compliant reporting.

\begin{theorem}\label{thm:joint-capacity}
Fix a tuple $(\mathbf M^1,\ldots,\mathbf M^N)$ of admissible disclosure structures and, for each type $j$, an intended policy--quality pair $(k_j,q_j)\in\{1,\ldots,N\}\times Q$. With uncapped nonnegative transfers, there exist SED instruments making each intended pair $(k_j,q_j)$ optimal among type $j$'s active alternatives if and only if every balanced nonnegative combination satisfies
\begin{equation}\label{eq:menu-capacity}
 \sum_\ell\xi_\ell p_\ell\ \geq\
 \sum_\ell\xi_\ell H_\ell+\sum_{j,k,q}\zeta_{jkq}\Delta B_{jkq},
\end{equation}
with strict inequality whenever $\sum_\ell\xi_\ell>0$. Whenever such instruments exist, they can also be chosen to induce full participation.
\end{theorem}

The characterization extends directly to strict
selection incentives: imposing strict inequalities
on specified selection constraints requires strict
inequality in the capacity condition whenever
a reporting constraint or one of these strict
selection constraints receives positive weight.

Necessity follows by adding the weighted reporting and selection constraints and using the caps. For sufficiency, the proof sets expected enforcement levels at their caps and applies a finite-dimensional theorem of alternatives (Appendix~\ref{app:screening-proofs}). A common increase in all normalized transfers preserves reporting and active-choice comparisons while raising every type's active payoff. With uncapped transfers, nonnegative gross transfers and full participation therefore impose no additional feasibility restrictions. Prescribed partial participation may instead introduce further restrictions.

With $\zeta=0$, balanced weights are circulations on the separate signal-specific deviation graphs, so \eqref{eq:menu-capacity} reduces to the cycle-capacity conditions of Theorem~\ref{thm:cycle-characterization}. With $\xi=0$, it gives the usual transfer-cancelling selection restrictions. Mixed combinations are new: self-selection can connect the reporting incentives of different policies. The discussion at the end of Section~\ref{sec:screening} illustrates a literal cross-policy cycle, even though neither individual structure contains a cycle.

The theorem characterizes feasibility, not least-cost instruments or necessarily unique sorting. Under weak selection inequalities, other maximizing pairs may also be chosen in equilibrium. Strict preference over every distinct alternative ensures unique selection; with ties, expenditure is evaluated over all optimal pairs as in \eqref{eq:menu-worst-cost}.
Under the theorem's hypotheses, joint reporting and selection feasibility is independent of $\lambda$: all normalized gains and intrinsic payoff differences in \eqref{eq:menu-capacity} are financing-independent.

\subsection{The scope for beneficial screening}
\label{subsec:screening-scope}

The value of screening depends on how sender types differ in their relative costs of acquiring alternative qualities and on which dimensions of the regulatory policy may vary across menu entries. Differences in relative acquisition costs can support sorting, but do not by themselves ensure that screening reduces expenditure. We use financial differentiation to mean variation in transfers and enforcement instruments across policies sharing a common disclosure structure. Allowing disclosure differentiation additionally permits the structures themselves to vary. To distinguish these possibilities, for each
$\mathbf M\in\mathbb M$ let $\mathfrak P^{SED}(\mathbf M)$ denote the
collection of nonempty finite menus of SED policies satisfying
$\mathbf M^k=\mathbf M$ for every entry $k$. Define
\[
\begin{aligned}
 C_\lambda^{SED,\mathrm{fixed}}(\underline n;\overline{\mathbf P})
 :=\min_{\mathbf M\in\mathbb M}
 \inf_{\substack{\mathfrak P\in\mathfrak P^{SED}(\mathbf M)\\
 \sum_{j\in I(\mathfrak P)}w_j\geq\underline n}}
 \sum_{j\in I(\mathfrak P)}w_j
 \max_{(k,q)\in Q_j^*(\mathfrak P)}R_q^\lambda(\mathcal P^k).
\end{aligned}
\]
For each structure, the inner infimum optimizes the menu's transfers
and enforcement instruments subject to the participation floor and SED;
the outer minimum selects the structure with the lowest such value.
Disclosure is thus fixed across menu entries, rather than exogenously
imposed. An empty feasible set has value $+\infty$. Suppressing common arguments,
\(
 C_\lambda^{SED,\mathrm{menu}}\leq C_\lambda^{SED,\mathrm{fixed}}\leq C_\lambda^{SED}.
\)
Together with the equivalence established in Section~\ref{subsec:screening-model}, this gives
\[
C_\lambda^{SED,\mathrm{menu}}<\infty
\iff C_\lambda^{SED,\mathrm{fixed}}<\infty
\iff C_\lambda^{SED}<\infty.
\]
For finite values the \emph{value of regulatory screening} therefore decomposes as
\begin{equation}\label{eq:screening-value-decomp}
\begin{aligned}
 C_\lambda^{SED}-C_\lambda^{SED,\mathrm{menu}}
 ={}&\underbrace{C_\lambda^{SED}-C_\lambda^{SED,\mathrm{fixed}}}_{\text{financial differentiation}}+\underbrace{C_\lambda^{SED,\mathrm{fixed}}-C_\lambda^{SED,\mathrm{menu}}}_{\text{allowing disclosure differentiation}}.
\end{aligned}
\end{equation}
The second term permits joint reoptimization of structures and instruments when the common-structure restriction is relaxed. This comparison expands the policy space while holding the SED guarantee fixed; it is distinct from the implementation premium in Section~\ref{subsec:intermediate-benchmarks}.

\begin{proposition}\label{prop:menu-neutrality}
\begin{enumerate}
\item If $c_\theta(q)=c(q)+f(\theta)$, then $C_\lambda^{SED,\mathrm{menu}}=C_\lambda^{SED}$.
\item Suppose $\bar\pi(s\mid q)$ is independent of $q$ for every $s\in S$, and there exists $s_0\in S$ such that $a^*(q,s)$ is independent of $q$ for every $s\neq s_0$. Then $C_\lambda^{SED,\mathrm{fixed}}=C_\lambda^{SED}$.
\end{enumerate}
\end{proposition}

The first part follows because all types rank active policy--quality pairs identically: keeping a single policy containing a maximizing pair preserves participation and can only remove costly optimal choices. Private cost heterogeneity that does not change relative acquisition costs is therefore insufficient for beneficial screening.

The second part considers a different restriction. At every signal other than $s_0$ there is a single action cell, so with quality-independent signal probabilities its contribution to expected normalized compensation is independent of the acquired quality. Each policy can therefore be represented by a vector of effective net compensations, one for each action cell at $s_0$. For a fixed structure, their componentwise maximum preserves all types' optimized utilities and quality choices. The resulting single policy remains SED: for each destination cell, inherit enforcement from a policy attaining that cell's maximum compensation. Every source cell's compensation is at least as high as in that policy, preserving strict deterrence. Expenditure cannot increase. Appendix~\ref{app:screening-proofs} establishes the construction including nonnegative transfers. These conditions hold in the construction in Supplementary Appendix~\ref{subsec:screening-example}, so its screening gains come from differentiated disclosure structures, not merely differentiated financial instruments.

Both menu cost functions are weakly increasing in $\lambda$: the transfer adjustment in Proposition~\ref{prop:financing-monotonicity}, applied to every offered policy, preserves all within- and cross-policy comparisons and public outlays when moving to a smaller financing share. Their differences need not be monotone in general.

\Needspace{9\baselineskip}
\subsection{Optimal regulatory menus}
\label{subsec:finite-menus}

The menu reduction permits a regime-based LP
characterization analogous to that of the common-policy
SED problem. The additional difficulty is that the
number of policies in a menu is not a priori bounded.
The following characterization resolves this difficulty
by showing that at most $J$ policies suffice.

Consider a tuple
$\boldsymbol{\mathcal M}
=(\mathbf M^1,\ldots,\mathbf M^J)\in\mathbb M^J$
of disclosure structures, allowing repetition.
As in the common-policy problem, an
acquisition--participation regime is
$\mathcal R=(I,(Q_j)_{j\in I})$, where $I$
specifies the participating types and each $Q_j$
is now a nonempty subset of $\{1,\ldots,J\}\times Q$,
specifying the exact optimal-choice set
$Q_j^*(\mathfrak P)$ to be induced.
Let $\mathcal Z_{\rm str}^{SED}(\boldsymbol{\mathcal M},\mathcal R)$
denote the set of feasible instrument vectors $z=(t,e)$
such that every policy satisfies SED and the resulting
menu $\mathfrak P$ satisfies $I(\mathfrak P)=I$ and
$Q_j^*(\mathfrak P)=Q_j$ for every $j\in I$.
Let $\mathcal R_{\rm str}(\boldsymbol{\mathcal M})$ collect the regimes with nonempty inducing set and $\sum_{j\in I}w_j\geq\underline n$. For each such regime, denote the closure of its
inducing set by
$\overline{\mathcal Z}^{SED}(\boldsymbol{\mathcal M},
\mathcal R)$ and define the regime value, as in the
common-policy problem, by
\begin{equation}\label{eq:menu-regime-value}
V_\lambda^{SED}(\boldsymbol{\mathcal M},\mathcal R)
:=
\min_{z\in\overline{\mathcal Z}^{SED}
(\boldsymbol{\mathcal M},\mathcal R)}
\sum_{j\in I}w_j
\max_{(k,q)\in Q_j}R_q^\lambda(\mathcal P^k).
\end{equation}
The instrument vector $z=(t,e)$ stacks the transfers
and expected enforcement levels of all policies,
and $\mathcal P^k$ denotes the capped-sanction
implementation of entry $k$ induced by $z$.
Since each expenditure term is affine in $z$
and each $Q_j$ is finite, the regime problem admits
an equivalent linear programming formulation,
given in the appendix.

\begin{proposition}
\label{prop:finite-menu-lp}
The infimal SED menu expenditure is unchanged when
menus are restricted to at most $J$ policies.
Moreover,
\begin{equation}\label{eq:finite-menu-lp}
C_\lambda^{SED,\mathrm{menu}}
=\min_{\substack{
\boldsymbol{\mathcal M}\in\mathbb M^J\\
\mathcal R\in\mathcal R_{\rm str}
(\boldsymbol{\mathcal M})}}
V_\lambda^{SED}(\boldsymbol{\mathcal M},\mathcal R).
\end{equation}
\end{proposition}

The regime characterization extends
Proposition~\ref{prop:finite-sed-lp} from qualities
to policy--quality pairs. Retaining one policy
containing an optimal pair for each participating
type preserves participation and can only shrink
the sets of optimal alternatives, weakly reducing
worst-equilibrium expenditure. Menus with fewer
than $J$ entries can be represented by replicating
existing policies. If no admissible structure--regime
pair exists, the value is $+\infty$. As before,
optimization over the closure computes infimal
expenditure without necessarily yielding an
admissible optimizer.

The same LP characterization applies to menus sharing a common
disclosure structure. Define the diagonal subset
\(
 \mathbb M_{\rm diag}^J:=
 \{(\mathbf M,\ldots,\mathbf M):\mathbf M\in\mathbb M\}.
\)
Since retaining or replicating menu entries preserves the common-structure
restriction, the menu-size reduction also applies to this class. Hence
\[
 C_\lambda^{SED,\mathrm{fixed}}
 =\min_{\substack{\boldsymbol{\mathcal M}\in\mathbb M_{\rm diag}^J\\
 \mathcal R\in\mathcal R_{\rm str}(\boldsymbol{\mathcal M})}}
 V_\lambda^{SED}(\boldsymbol{\mathcal M},\mathcal R).
\]
The value of financial differentiation can thus be computed using the
same regime LPs, restricting the outer enumeration to tuples with
identical disclosure structures.

\paragraph{Value and limits of disclosure-based screening.}
The conditions under which financial differentiation has no value do not preclude gains from differentiating disclosure structures. Supplementary Appendix~\ref{subsec:screening-example} constructs an environment satisfying
\(
 C_\lambda^{SED,\mathrm{menu}}<C_\lambda^{SED,\mathrm{fixed}}=C_\lambda^{SED}.
\)
Under intermediate caps, differentiated structures can avoid costly certification
in equilibrium. Under larger caps they can reduce auditing expenditure even
when fully coarse common regulation is enforceable. In this construction,
with $\lambda=1$ and $p>g$,
\[
 C_1^{SED,\mathrm{fixed}}=C_1^{SED}=\frac{\kappa g}{2p},
 \qquad C_1^{SED,\mathrm{menu}}=(1-\rho)\frac{\kappa g}{2p}.
\]
Here $p$ is the penalty cap, $g$ the deviation gain specified below,
$\kappa$ the audit cost and $\rho$ the high-cost type's population share.
Disclosure differentiation saves a proportion $\rho$: an unused certificate
eliminates a deviation edge in the high-cost type's policy, whose enforcement
expenditure can approach zero.

In the construction of Supplementary Appendix~\ref{subsec:screening-example}, the reporting constraints for policies $A$ and $B$ are $T_a^A-T_b^A+e_b^A>g$ and $T_b^B-T_a^B+e_a^B>0$, where $T_a^k,T_b^k$ are the effective net compensations and $g=0.1$. Selection constraints $T_a^B\geq T_a^A$ and $T_b^A\geq T_b^B$ close a cross-policy cycle, implying $e_b^A+e_a^B>g$. With common cap $p$, separation requires $p>g/2$. Tight caps can eliminate the screening gain, which in this family is weakly increasing in public financing.

\section{Conclusion}
\label{sec:conclusion}

Certification changes which reporting deviations are feasible, not merely the information conveyed by reports. The cycle-capacity characterization makes this design margin explicit under bounded enforcement. The differences between optimized implementation values distinguish procedural compliance, strict deterrence for acquired qualities, and coverage of unacquired qualities; they concern public expenditure rather than welfare, and do not price a prescribed positive deterrence margin.
With private acquisition costs, policy selection links otherwise separate reporting constraints. Differentiated structures can save expenditure even when financial differentiation alone cannot, including by retaining certificates that deter deviations but remain unused in equilibrium. Screening can support different sorting patterns and reduce expenditure but cannot restore global SED feasibility under uncapped transfers.

The analysis maintains finite quality and sender-type spaces, permitting exact LP characterizations of common policies and policy menus while allowing continuous regulatory instruments. Several underlying reporting and enforcement results, including action-cell stability and the within-policy cycle-capacity characterization, can extend to general quality spaces under appropriate regularity conditions, using robust supremum gains for the cycle-capacity result. Extending endogenous-design results to such spaces requires additional attainment and selection arguments; extending the LP and menu-size characterizations requires new arguments, including an approximation or convergence analysis. The menu analysis is restricted to SED policies with observable selection and no fixed policy costs. Extensions to weaker equilibrium-based requirements and fixed policy costs remain open, as do more efficient methods of avoiding exhaustive sign-cell and regime enumeration. Under AT, in particular, policy selection can alter receiver beliefs and the equilibrium correspondence.

\appendix

\section{Proofs and additional derivations}
\label{app:proofs}

\subsection{General proofs}
\label{app:all-proofs}

Several of the expenditure characterizations below
involve finite systems of strict and weak affine
inequalities. The following lemma provides a linear
programming test for their feasibility and establishes
when strict inequalities can be replaced by weak ones
for the purpose of computing infimal expenditure.

\begin{lemma}\label{lem:strict-affine}
Consider a finite system
\(
X=\{x:Ax=b,\ Bx\geq c,\ Dx>f\}.
\)
Then $X$ is nonempty if and only if there exist
$x$ and $\varepsilon>0$ satisfying
\(
Ax=b,\;\)\(Bx\geq c,\) and
\(Dx\geq f+\varepsilon\mathbf{1},
\)
where $\mathbf{1}$ is a vector of ones of the
appropriate dimension. Moreover, if $X$ is nonempty,
then
\(
\overline X
=\{x:Ax=b,\ Bx\geq c,\ Dx\geq f\}.
\)
\end{lemma}
\begin{proof}
If $X$ is nonempty, any $x\in X$ satisfies all finitely
many strict inequalities with a common positive slack
$\varepsilon>0$, which can be chosen no greater than one.
Conversely, any solution with $\varepsilon>0$ satisfies
the original strict inequalities. If there are no strict
inequalities, the slack condition is vacuous.
Thus maximizing $\varepsilon$ subject to
\(
Ax=b,\; Bx\geq c,\;
Dx\geq f+\varepsilon\mathbf{1},\;
0\leq\varepsilon\leq1
\)
provides a linear programming test for nonemptiness of $X$:
the system is nonempty if and only if this LP is feasible
and has a strictly positive optimal value. Whenever feasible, the LP attains its optimum because its feasible set is a polyhedron and its objective is bounded above by one.
For the closure claim, fix $x^0\in X$ and any point $x^*$
satisfying the weak relaxation. For every $\eta\in(0,1]$,
\(
x^\eta=(1-\eta)x^*+\eta x^0
\)
belongs to $X$ and converges to $x^*$ as $\eta\downarrow0$.
Hence the weak relaxation is contained in $\overline X$.
The reverse inclusion follows because the weak relaxation
is closed and contains $X$.
\end{proof}

\begin{proof}[Proof of Lemma \ref{lem:action-cell-stability}]
Expected receiver utility under $\mu_{\nu,s}$ is the
$\nu$-weighted average of expected utilities under
$\mu(\cdot\mid q,s)$. Since $a$ is optimal for every
$q\in\operatorname{supp}(\nu)$, it remains optimal
under $\mu_{\nu,s}$. Moreover, its strict payoff
advantage over any action with higher tie-breaking
priority is preserved by averaging. Hence the fixed
tie-breaking rule selects $a$ under $\mu_{\nu,s}$.
\end{proof}

\begin{proof}[Proof of Lemma \ref{lem:edge-deterrence}]
For part 1, fix \(q\in R_{s,a}\) and a truthfully available report
\(M_{s,b}\), \(b\neq a\). Before transfers and enforcement, the maximal
robust deviation gain of \(M_{s,b}\) over \(M_{s,a}\) is bounded by
\(\Gamma^\lambda_{s,a\to b}\). The designated report adds \(t_{s,a}\); the wrong
report adds \(t_{s,b}\) and faces expected enforcement level \(e_{s,b}\). Condition
\eqref{eq:sed-policy-ic} therefore makes the designated report strictly better
under every experiment-consistent response to both reports.
For part 2, if \(q\in M_{s,a}\setminus R_{s,a}\), then \(q\) belongs to some
other nonempty action cell \(R_{s,b}\). Its own designated report
\(M_{s,b}\) is truthfully available and, by part 1, uniformly strictly
dominates \(M_{s,a}\). Hence \(q\) does not survive on \(M_{s,a}\). If
instead \(q\in R_{s,a}\), then \(M_{s,a}\) is truthfully available and
every truthfully available report assigned to another cell is uniformly
strictly dominated by \(M_{s,a}\). Thus no alternative truthful
policy-admissible report uniformly strictly dominates \(M_{s,a}\), so \(q\)
survives. Report coverage \eqref{eq:nonrationing-route} gives
\(S_s^{\mathcal P}(M_{s,a})=R_{s,a}\).
\end{proof}

\begin{proof}[Proof of Proposition \ref{prop:fixed-architecture-transparency}]
For part 1, Lemma \ref{lem:edge-deterrence}(1) implies that for any
\(q\in R_{s,a}\), every truthfully available report assigned to another cell is
uniformly strictly dominated by \(M_{s,a}\). Thus no quality uses a wrong-cell
report on path. Conditional on an on-path report \(M_{s,a}\), Bayes' rule
therefore assigns probability only to qualities in \(R_{s,a}\), and Lemma
\ref{lem:action-cell-stability} gives receiver action \(a\). This proves
action transparency without using the FI restriction and also implies zero
on-path probability of a message-role violation.
For part 2, Lemma \ref{lem:edge-deterrence}(2) gives
\(S_s^{\mathcal P}(M_{s,a})=R_{s,a}\). If \(M_{s,a}\) is unused, the FI
restriction therefore requires the receiver's quality belief to be supported
on \(R_{s,a}\); Lemma \ref{lem:action-cell-stability} gives action
\(a\). The same action is already obtained on path by part 1.

For part 3, prescribe receiver action $a$ after every designated report
$M_{s,a}$. Since each $R_{s,a}$ is nonempty and
$R_{s,a}\subseteq M_{s,a}$, the belief concentrated on any
$q\in R_{s,a}$ is experiment-consistent and makes $a$ a best response
by Lemma \ref{lem:action-cell-stability}. For any unused report,
Lemma \ref{lem:edge-deterrence}(2) identifies its FI survivor set as
$R_{s,a}$, so this belief also satisfies forward induction.
Given these receiver actions and compliant reporting, the payoff of type $j$ from acquiring $q$ is
\[
\sum_{s\in S}\bar\pi(s\mid q)
\left[v_s(q,a^*(q,s))+t_{s,a^*(q,s)}-(1-\lambda)d_{s,a^*(q,s)}\right]-c_{\theta_j}(q).
\]
Finiteness of $Q$ provides a maximizing quality for each type; selecting
one for each of the finitely many types defines a pure quality strategy. A type enters
exactly when her maximum payoff is strictly positive. Following each
signal, prescribe the report indexed by $a^*(q,s)$. Lemma
\ref{lem:edge-deterrence}(1) ensures that no truthful wrong-cell report
deviation is profitable, whatever the receiver's response to it.
It remains to verify the prescribed receiver actions on path. Since
all participating qualities using $M_{s,a}$ belong to $R_{s,a}$,
the Bayes-consistent posterior over qualities at any on-path pair
$(s,M_{s,a})$ is supported on that cell. Lemma
\ref{lem:action-cell-stability} makes action $a$ a best response.
At unused pairs use the FI-consistent beliefs specified above.
The sender's entry, quality, and report choices are sequentially
optimal, and all receiver beliefs are experiment-consistent.
This constructs a pure FI-EC-PBE.
\end{proof}

\begin{proof}[Proof of Lemma \ref{lem:penalty-cap}]
Any pair \((\alpha,P)\) delivering expected enforcement \(e>0\) satisfies
\(\alpha=e/P\). Audit expenditure is therefore \(\kappa e/P\), which is
weakly decreasing in \(P\). The cap is optimal.
\end{proof}

\begin{proof}[Proof of Theorem \ref{thm:cycle-characterization}]
For fixed $e$, write $w_{ab}=e_{s,b}-H_{s,a\to b}$. The normalized system
is $\widetilde t_{s,b}-\widetilde t_{s,a}<w_{ab}$. Summing around a cycle proves necessity.
For sufficiency, finiteness of the graph and positivity of every cycle slack
give $\delta>0$ such that
\(
 \sum_{(a\to b)\in C}(w_{ab}-\delta)\geq0
\)
on every simple directed cycle. If the graph is acyclic any $\delta>0$
will do. The weak difference system
$\widetilde t_{s,b}-\widetilde t_{s,a}\leq w_{ab}-\delta$ has no negative directed cycle.
Adjoin a root with zero-weight edges to all nodes and take shortest-path
distances from that root for edge weights $w_{ab}-\delta$. These finite
distances are a potential solution and satisfy the original strict system.
    A common upward shift ensures $\widetilde t_{s,a}\geq-(1-\lambda)d_{s,a}$ on every node,
or equivalently $t_{s,a}\geq0$. This proves part 1.
For part 2, necessity follows from $e_{s,a}\leq\overline P_{s,a}$.
Conversely, if every cycle satisfies \eqref{eq:cycle-capacity}, set
$e_{s,a}=\overline P_{s,a}$ and apply part 1. The expected enforcement levels are
implemented by auditing with probability one and using the capped penalties.
\end{proof}

\begin{proof}[Proof of Proposition \ref{prop:single-edge-mix}]
With one edge $a\to b$, paying above the mandatory minimum on report $b$
only tightens the incentive inequality, and enforcement on $a$ cannot help.
Set $t_b=e_a=0$, and set all transfers and enforcement
levels on isolated reports to zero. Write
$p:=\overline P_{s,b}$ and $\chi:=\chi_{s,b}$. For each $e_b\in[0,p]$, the
least transfer on $a$ in the closure is $t_a=(g-e_b)_+$.
The conditional public cost is therefore
\(
 \lambda\sum_{c\in\mathcal A_s^*}m_c d_c
 +\min_{0\leq e_b\leq p}
 \{m_a(g-e_b)_++m_b\chi e_b\}.
\)
If $g\leq0$, the minimum continuation outlay is zero. Otherwise,
a minimizer can be chosen with $e_b\leq\min\{g,p\}$. On this interval
the marginal cost of enforcement relative to the residual transfer is
$m_b\chi-m_a$, which proves \eqref{eq:single-edge-optimal-cost}.
An arbitrarily small transfer increase, or expected-enforcement increase
when feasible, restores strict deterrence at the same infimal cost.
\end{proof}

\begin{proof}[Proof of Proposition
\ref{prop:financing-monotonicity}]
Fix $\lambda\leq\lambda'$ and a policy $\mathcal P'$
feasible at $\lambda'$. Keep its structure, audits,
and penalties unchanged and set
\(
t_{s,a}:=t'_{s,a}
+(\lambda'-\lambda)d_{s,a}\geq0.
\)
For each message and receiver response,
\(
t_{s,a}-(1-\lambda)d_{s,a}
=t'_{s,a}-(1-\lambda')d_{s,a},
\)
and
\(
\lambda d_{s,a}+t_{s,a}
=\lambda'd_{s,a}+t'_{s,a}.
\)

Consequently, all sender payoffs,
uniform-dominance comparisons, FI survivor sets,
equilibrium strategies and beliefs, and participation
masses coincide across the two policies; so do
their public expenditures in every equilibrium.
In particular, AT feasibility is preserved because
the same receiver actions arise in every FI-EC-PBE.
ERC feasibility is preserved because the joint distribution of
acquired qualities and submitted reports is unchanged.
SED feasibility is preserved because all strict
edge-deterrence inequalities are unchanged.

For RSED,
the set of equilibrium-acquired qualities is unchanged,
and, for every quality $q$ generating an edge
$a\to b$, \(t_{s,a}-t_{s,b}+e_{s,b}
-\gamma^\lambda_{s,a\to b}(q;\mathbf M_s) = t'_{s,a}-t'_{s,b}+e'_{s,b}
-\gamma^{\lambda'}_{s,a\to b}(q;\mathbf M_s).\)
Hence RSED admissibility is also preserved.
Thus every feasible cost at $\lambda'$ is
reproducible at $\lambda$. Taking infima yields
\eqref{eq:public-financing-monotonicity} for
all four benchmarks, including the
empty-class convention.

If an optimal policy at $\lambda$ has the
stipulated transfer slack, subtract
$(\lambda'-\lambda)d_{s,a}$ from each transfer
to construct a feasible policy at $\lambda'$
with exactly the same payoffs and expenditure.
The preceding arguments preserve all four
implementation requirements in reverse.
This gives the reverse inequality; hence equality.
\end{proof}

\begin{proof}[Proof of Theorem~\ref{thm:general-sed-reduction}]
For part 1, each edge into $b$ requires $e_{s,b}>\Gamma^\lambda_{s,a\to b}(\mathbf M_s)-t_{s,a}+t_{s,b}$. Taking the maximum over incoming edges gives \eqref{eq:sed-feasibility} and the infimal nonnegative enforcement vector $e^{SED,\inf}$. If the maximum is negative, zero enforcement suffices; if it is zero, strictness requires arbitrarily small positive enforcement. Reports with no incoming edges require none. Under \eqref{eq:sed-feasibility}, the infimal vector is approached by feasible strict completions with penalties at their caps (Lemma~\ref{lem:penalty-cap}).

For part 2, under every such completion, SED and FI fix receiver actions. The construction in Proposition~\ref{prop:fixed-architecture-transparency} supports any selection of optimal qualities and any mixture over them, with Bayes-consistent on-path and FI-consistent off-path beliefs.
Participation is exactly $I(\mathbf M,t)$ and the active types' optimal
sets are $Q_j^*(\mathbf M,t)$, independently of enforcement.

For fixed capped instruments, the worst expenditure is therefore the sum
of type-weighted maxima of the compliant report-use cost over these sets:
no mixture can exceed the maximum and a pure selection attains it for each
of the finitely many types. Every feasible enforcement vector is
componentwise at least $e^{SED,\inf}$, and audit costs are nonnegative.
Thus \eqref{eq:reduced-robust-cost} is a lower bound. Along the strictly
feasible approximating sequence, the excess expenditure per active sender
is bounded by
$\sum_s\max_a\{\chi_{s,a}|e_{s,a}-e_{s,a}^{SED,\inf}|\}$,
which tends to zero uniformly over quality choices. This proves that the
bound is the infimal worst-equilibrium expenditure for the fixed pair.
Conversely, every admissible SED policy supplies a pair satisfying these
conditions, and every such pair admits an SED completion and a pure
FI-EC-PBE meeting the floor. Taking the infimum across pairs gives
\eqref{eq:reduced-sed-regulator-problem}.
\end{proof}

\subsection{Simplified SED characterization and regime LPs}
\label{app:finite-sed-lp}

This subsection proves Proposition~\ref{prop:finite-sed-lp} using
finite-regime linear programs. We give the explicit linear constraints for the finite regimes defined in the main text.

\subsubsection{Primitives and exact response regimes}

Fix $\lambda$ and $\mathbf M$. Use the report indices, compliant report-use probabilities and instrument notation from Section~\ref{sec:endogenous-design}. Write $E(\mathbf M)$ for the within-signal deviation edges and $\ell=(r,r')$ for an edge from $r=(s,a)$ to $r'=(s,b)$. Let $\Gamma_\ell^\lambda(\mathbf M)$ be its robust deviation gain and $\chi_r=\kappa_r/p_r$.
For fixed $\mathbf M$, define the transfer-independent sender payoff
\(
 \widehat B_j(q;\mathbf M,\lambda):=B_j(q)-(1-\lambda)\sum_r m_r(q)d_r.
\)
Abbreviate $\widehat B_j(q;\mathbf M,\lambda)$ by $\widehat B_j(q)$. The compliant acquisition payoff is $V_{jq}(t)=\widehat B_j(q)+\sum_r m_r(q)t_r$, and expenditure is $R_q^\lambda(\mathbf M,t,e)=\sum_r m_r(q)(\lambda d_r+t_r+\chi_r e_r)$, both affine in the instruments. Fix a candidate regime $\mathcal R=(I,(Q_j)_{j\in I})$ satisfying the participation floor as in the main text. Fix a reference quality $q_j^0\in Q_j$ for each participating type. Put
\(
 \Delta m_{jq,r}:=m_r(q_j^0)-m_r(q)\) and 
\( \Delta\widehat B_{jq}:=\widehat B_j(q)-\widehat B_j(q_j^0).
\)
The exact-regime conditions are
\begin{align}
 \sum_r\Delta m_{jq,r}t_r-\Delta\widehat B_{jq}&=0 &&(j\in I,\ q\in Q_j\setminus\{q_j^0\}),\label{eq:finlp-tie}\\
 \sum_r\Delta m_{jq,r}t_r-\Delta\widehat B_{jq}&>0 &&(j\in I,\ q\notin Q_j),\label{eq:finlp-outsider}\\
 V_{j,q_j^0}(t)&>0 &&(j\in I),\label{eq:finlp-active}\\
 V_{jq}(t)&\leq0 &&(j\notin I,\ q\in Q).\label{eq:finlp-inactive}
\end{align}
Thus an inactive type whose maximal payoff equals zero remains inactive, as in the baseline model. The reporting and instrument constraints are
\begin{equation}\label{eq:finlp-strictsed}
\begin{aligned}
 t_r-t_{r'}+e_{r'}&>\Gamma_\ell^\lambda(\mathbf M) &&(\ell=(r,r')\in E(\mathbf M)),\\
 t_r&\geq0,\quad 0\leq e_r\leq p_r &&(r\in\mathcal C).
\end{aligned}
\end{equation}
The finite collection $\mathcal R_{\rm str}(\mathbf M)$ defined in the main text consists exactly of the regimes meeting the participation floor for which \eqref{eq:finlp-tie}--\eqref{eq:finlp-strictsed} are feasible. Lemma~\ref{lem:strict-affine} gives both the common-slack feasibility test and the closure formula used below.

\subsubsection{Regime LP and proof of Proposition~\ref{prop:finite-sed-lp}}
For each $\mathbf M$ and $\mathcal R=(I,(Q_j))\in\mathcal R_{\rm str}(\mathbf M)$,
the direct problem \eqref{eq:finite-main-sed-regime-lp} is equivalent
to the following finite epigraph LP:
\begin{equation}\label{eq:finlp-primal}
\begin{aligned}
\min_{t,e,(Z_j)_{j\in I}}\quad&\sum_{j\in I}w_jZ_j\\
\text{subject to}\quad
 &Z_j\geq R_q^\lambda(\mathbf M,t,e)
 &&(j\in I,\ q\in Q_j),\\
 &\sum_r\Delta m_{jq,r}t_r-\Delta\widehat B_{jq}=0
 &&(j\in I,\ q\in Q_j\setminus\{q_j^0\}),\\
 &\sum_r\Delta m_{jq,r}t_r-\Delta\widehat B_{jq}\geq0
 &&(j\in I,\ q\notin Q_j),\\
 &\widehat B_j(q_j^0)+\sum_r m_r(q_j^0)t_r\geq0
 &&(j\in I),\\
 &\widehat B_j(q)+\sum_r m_r(q)t_r\leq0
 &&(j\notin I,\ q\in Q),\\
 &t_r-t_{r'}+e_{r'}\geq\Gamma_\ell^\lambda(\mathbf M)
 &&(\ell=(r,r')\in E(\mathbf M)),\\
 &t_r\geq0,\quad 0\leq e_r\leq p_r&& (r\in\mathcal C).
\end{aligned}
\end{equation}
The auxiliary variables $Z_j$ are unrestricted and impose an upper bound
on expenditure for every $q\in Q_j$. For fixed $(t,e)$, minimizing
$\sum_{j\in I}w_jZ_j$ sets
$Z_j=\max_{q\in Q_j}R_q^\lambda(\mathbf M,t,e)$, since $w_j>0$.
Thus the LP has optimal value $V_\lambda^{SED}(\mathbf M,\mathcal R)$
and does not select a favorable equilibrium acquisition tie-breaker.

\begin{proof}[Proof of Proposition~\ref{prop:finite-sed-lp}]
For each strictly inducible regime the epigraph LP is feasible and its nonnegative objective has a finite attained minimum. By Lemma~\ref{lem:strict-affine}, any minimizing instrument vector is a limit of instruments inducing that exact regime. By continuity of the finite maxima, their worst-equilibrium expenditures converge to the LP value; the reduced SED problem and capped-sanction implementation justify this expenditure calculation. Conversely, any admissible SED policy has an induced regime in $\mathcal R_{\rm str}(\mathbf M)$, and its capped-sanction representation supplies a feasible instrument vector whose worst-equilibrium expenditure is no greater than that of the original policy. Hence the regime LP value is a lower bound on that policy's expenditure. Minimizing over the finite structure and regime collections proves \eqref{eq:finite-sed-architecture-lp}.
\end{proof}

The enumeration can be combinatorially large. Mixed-integer formulations may be useful, but any big-$M$ bounds on uncapped transfers require justification.

\subsection{Common sign cells: construction and proof}
\label{app:finite-unified-lp}

We prove Theorem~\ref{thm:finite-unified-lp} under the maintained finite model. The fixed state-independent priority ordering selects a single receiver action from every Bayesian best-response set.

\begin{proof}[Proof of Theorem~\ref{thm:finite-unified-lp}]
\par\medskip\noindent\textit{1. Expected-enforcement normalization and pure plans.}\

Fix $\mathbf M$ and use the instrument domain of Section~\ref{subsec:finite-sed} and the active plans and receiver profiles of Section~\ref{subsec:finite-unified}. Lemma~\ref{lem:penalty-cap} justifies the capped-sanction representation without changing equilibria or raising expenditure.
The plan payoffs in \eqref{eq:atlp-plan-payoff} are affine in $z$. Since $\bar\pi(s\mid q)>0$ at every $(q,s)$, an optimal active plan prescribes an optimal report following every signal at its chosen quality. A participating type's behavioral acquisition and reporting probabilities $\beta_j(q)$ and $\varrho_{j,s}(b\mid q)$ induce the plan weights
\[
x_{jh}=\beta_j(q)\prod_{s\in S}\varrho_{j,s}(b_s\mid q),\qquad h=(q,(b_s)_{s\in S}).
\]
Conversely, a distribution over optimal active plans induces acquisition probabilities and conditional reporting probabilities by marginalization. Choices at unused qualities can be completed with optimal reports. Inactive types put unit mass on $\varnothing$. These representations agree in realized acquisition and reporting probabilities, payoffs and public expenditure; they need not be one-to-one as strategy objects.

\par\medskip\noindent\textit{2. Finite sign cells and FI survivor sets.}\

The plan comparisons in the main text are affine by \eqref{eq:atlp-plan-payoff}. The continuation comparisons
\begin{equation}\label{eq:atlp-fi-comparison}
 U_s^{\mathcal P(z)}(q,C,a')-U_s^{\mathcal P(z)}(q,M,a)
\end{equation}
are affine as well. The attainable-response sets $\mathcal A_s(M)$ depend only on the evidence and receiver primitives; their membership is determined by linear belief-feasibility tests with the priority rule, as below. On each sign cell, the plan comparisons fix the best-response sets including inactivity, and the continuation comparisons fix the FI survivor sets. The minimum identities following \eqref{eq:finite-rsed-margin} also fix the signs of every deterrence margin. Retaining equality cells is essential because indifference can change the equilibrium correspondence.

\par\medskip\noindent\textit{3. Equilibrium strategy polytopes.}\

Fix $\mathcal K$, $A$, and $T\subseteq\mathcal C$. Impose the sender simplex and support conditions from the main text. The joint and marginal masses are
\begin{equation}\label{eq:atlp-mass}
 m_{r,q}(x)=\bar\pi(s\mid q)\sum_{j=1}^J w_j
 \sum_{\substack{h\in H_j^*(A,\mathcal K)\cap\mathcal H:q(h)=q,\ b_s(h)=b}}x_{jh},
 \qquad m_r(x)=\sum_qm_{r,q}(x).
\end{equation}
Set $m_r(x)>0$ for $r\in T$ and $m_r(x)=0$ for $r\notin T$. For each on-path $r=(s,b)\in T$, let
\[
 \bar u_R(a\mid q,s)=\sum_{\omega}u_R(a,\omega)\mu(\omega\mid q,s).
\]
The receiver action $a_r$ is Bayesian optimal under the prescribed priority rule if and only if, for every $a'\ne a_r$,
\begin{equation}\label{eq:atlp-onpath-br}
 \sum_qm_{r,q}(x)
 [\bar u_R(a_r\mid q,s)-\bar u_R(a'\mid q,s)]
 \begin{cases}>0,&\text{if }a'\text{ has higher priority than }a_r,\\
 \ge0,&\text{otherwise.}\end{cases}
\end{equation}
These conditions are linear in $x$ because the Bayes denominator $m_r(x)$ is positive.

For each off-path $r=(s,b)\notin T$, let $\mathcal S_r^{FI}$ be the FI survivor set of $M_{s,b}$ on $\mathcal K$ if that set is nonempty, and otherwise the literal report $M_{s,b}$. The chosen receiver action $a_r$ must be induced by some belief $\nu_r\in\Delta(\mathcal S_r^{FI})$, that is,
\begin{equation}\label{eq:atlp-offpath-br}
 \sum_{q\in \mathcal S_r^{FI}}\nu_r(q)
 [\bar u_R(a_r\mid q,s)-\bar u_R(a'\mid q,s)]
 \begin{cases}>0,&\text{if }a'\text{ has higher priority than }a_r,\\
 \ge0,&\text{otherwise,}\end{cases}
 \quad a'\ne a_r.
\end{equation}
The off-path belief tests have no $z$ or $x$ coefficients; they can be checked independently and, if they fail, $(A,T)$ is discarded. If they pass, let $X_{A,T}(\mathcal K)$ be the set of $x$ satisfying the sender simplex, path-status, and on-path conditions above. This is a bounded set defined by affine strict and weak inequalities, independent of $z$. Every such $x$ can be completed with Bayesian on-path beliefs and FI-consistent off-path beliefs to form an FI-EC-PBE. Conversely, the outcome distribution of every FI-EC-PBE under any $z\in\mathcal K$ is represented in one of these sets. Sequential rationality after unused qualities is obtained by choosing an optimal truthful report at each such information set, as noted in paragraph 1.

By Lemma~\ref{lem:strict-affine}, the belief and equilibrium-strategy tests are finite LP feasibility tests and the closure of each nonempty bounded strategy set is a polytope.

\par\medskip\noindent\textit{4. Cell-wise implementation admissibility.}\

The participation mass for an equilibrium with action profile $A$ is the constant
\(
 n(A,\mathcal K)=\sum_{j:H_j^*(A,\mathcal K)\ne\{\varnothing\}}w_j,
\)
independent of $x$ and $z\in\mathcal K$, by the maintained inactivity tie-break. For a given $A,T$, nontransparency occurs exactly when there are $r=(s,b)\in T$, $q\in Q$ with $a_r\ne a^*(q,s)$, and $x\in X_{A,T}(\mathcal K)$ such that
\begin{equation}\label{eq:atlp-bad-mass}
 m_{r,q}(x)>0.
\end{equation}
This is another strict linear feasibility test. Existence of a maintained equilibrium is equivalent to at least one $X_{A,T}(\mathcal K)$ being nonempty. Thus the conditions (a) equilibrium existence, (b) participation at or above the floor in every equilibrium, and (c) action transparency in every equilibrium are constant on the cell and decidable by finite LP tests. The first two define $\mathcal I^{FI}$; all three define $\mathcal I^{AT}$.
For ERC, replace (c) with the requirement that no equilibrium
assign positive mass to a pair $r=(s,b)$ and quality
$q\notin R_{s,b}$. Equivalently, the nonnegative linear function
$\operatorname{NC}_{\mathbf M}(x)$ in the main text must vanish on every
$X_{A,T}(\mathcal K)$. By continuity and convexity, it is enough
to test its value at the vertices of each nonempty closure
$\overline{X}_{A,T}(\mathcal K)$. This yields exactly
$\mathcal I^{ERC}$, again independently of $z\in\mathcal K$.

To determine the RSED constraints, for each quality
$q\in Q$ test whether there exist a receiver profile $A$, a report
set $T$, and $x\in X_{A,T}(\mathcal K)$ such that \(\sum_{r\in\mathcal C}m_{r,q}(x)>0.\)
The left side is linear in $x$; positivity is checked using the same
strict-feasibility LP test as for \eqref{eq:atlp-bad-mass}. Taking the
union of the qualities passing this test across \emph{all} feasible
$A,T$ gives $Q^{\rm eq}(\mathbf M,\mathcal K)$, independent of
$z\in\mathcal K$. By construction all quality-specific RSED margins
have fixed signs throughout $\mathcal K$. Hence the condition that
every margin associated with $q\in Q^{\rm eq}(\mathbf M,\mathcal K)$
is strictly positive is constant within the cell and is decidable
by finitely many linear tests. Those cells in $\mathcal I^{FI}$
passing this condition constitute $\mathcal I^{RSED}$.
Independently, cells in $\mathcal I^{FI}$ with positive signs for
every full SED margin constitute $\mathcal I^{SED}$. Both additional
index sets are finite.

These tests independently characterize each policy class. Their exactness and the policy-class inclusions in Section~\ref{subsec:intermediate-benchmarks} imply \eqref{eq:finite-common-nesting}. Testing all feasible equilibrium supports is essential, in particular for RSED.

\par\medskip\noindent\textit{5. Worst-equilibrium expenditure and the cell LP.}\

Using $G_\lambda(z,x)$ and $\mathbb V(\mathbf M,\mathcal K)$ from the main text, linearity in $x$, compactness of the nonempty strategy-set closures and density of each set in its closure give
\begin{equation}\label{eq:atlp-piecewise-affine}
 \sup_{\sigma\in\Sigma^{FI}(\mathcal P(z))}RC^\lambda(\mathcal P(z),\sigma)
 =\max_{x\in\mathbb V(\mathbf M,\mathcal K)}G_\lambda(z,x),\qquad z\in\mathcal K.
\end{equation}

The right side is the maximum of finitely many affine
functions of $z$ and is therefore continuous on
$\overline{\mathcal K}$.

\paragraph{Epigraph formulation.}
Let \(\mathcal E_{\mathbf M,\mathcal K}=\{(z,Z):z\in\overline{\mathcal K};\;Z\geq G_\lambda(z,x)
\;\forall x\in\mathbb V(\mathbf M,\mathcal K)\}\). The minimax problem \eqref{eq:finite-common-cell-lp}
is equivalent to \(\min_{(z,Z)\in \mathcal E_{\mathbf M,\mathcal K}}\;  Z\).
Indeed, for any fixed $z$, the smallest feasible $Z$
equals
$\max_{x\in\mathbb V(\mathbf M,\mathcal K)}G_\lambda(z,x)$.
Since $\overline{\mathcal K}$ is polyhedral and
$G_\lambda(z,x)$ is affine in $z$ for each fixed $x$,
this is a finite linear program.

For any cell in $\mathcal I^{FI}$, the epigraph LP has a nonempty closed polyhedral feasible set and objective bounded below by zero, hence attains its finite optimum. Lemma~\ref{lem:strict-affine} and continuity of the finite maximum imply that the same value is the infimum over the original cell. All admissibility conditions are constant on that cell. Conversely, capped-sanction normalization places every admissible policy in the corresponding index family without increasing expenditure. Minimizing over each finite index family establishes \eqref{eq:finite-unified-values}, with an empty family assigned value $+\infty$.
\end{proof}

\subsection{Screening through regulatory policies: proofs}
\label{app:screening-proofs}

\begin{proof}[Proof of Lemma~\ref{lem:menu-reduction}]
Fix a selected policy $k$. Lemma~\ref{lem:edge-deterrence} applies to the continuation game under that policy: every truthful wrong-cell report is uniformly strictly dominated by the compliant report, and the FI survivor set of each designated report is exactly its action cell. At an on-path history $(k,s,M^k_{s,a})$, Bayes' rule therefore puts all quality mass in $R_{s,a}$. At an unused history the extended FI condition has the same implication, even when $k$ itself is unused. Action-cell stability (Lemma~\ref{lem:action-cell-stability}) implies that the receiver chooses $a$ at both kinds of history. Hence, at every acquisition choice following any policy, optimal continuation reporting gives the payoff $V_j(k,q)$ in \eqref{eq:menu-utility}.

Sequential rationality and the inactivity tie convention imply that precisely the types in $I(\mathfrak P)$ participate and that their joint policy--quality distributions are supported on $Q_j^*(\mathfrak P)$. Conversely, prescribe any such distributions, with optimal conditional acquisition also at unused policy selections for each type, compliant reporting at all histories and designated receiver actions. Use Bayesian beliefs at used decision histories and any belief supported on the corresponding action cell elsewhere. The preceding dominance and action-cell arguments ensure sequential rationality and FI-EC at every decision history, while the prescribed distributions maximize initial utility. This constructs an equilibrium, and deterministic maximizing selections give a pure equilibrium. Choosing the most costly maximizing pair for every active type yields \eqref{eq:menu-worst-cost}; no other equilibrium can cost more. Capped sanctions minimize the audit probability for any fixed expected enforcement level without changing payoffs or the refinement. Applying this normalization to every menu entry preserves its equilibrium choices and weakly reduces its worst-equilibrium expenditure. Thus the capped-sanction formula may be used without loss in the subsequent optimal-menu problem.
\end{proof}

\begin{proof}[Proof of Theorem~\ref{thm:joint-capacity}]
Multiplying the reporting and selection inequalities by $(\xi,\zeta)\geq0$ and summing eliminates the transfers by \eqref{eq:menu-balance}. Replacing each expected enforcement by its upper bound gives \eqref{eq:menu-capacity}, strictly if a positively weighted inequality is strict.

For sufficiency, set the expected enforcement on each destination report at its cap (including when several edges share a destination). With $D$ and $\Delta m$ denoting the matrices of stacked rows $D_\ell$ and $\Delta\mathbf m_{jkq}$, and $H,p,\Delta B$ the corresponding stacked vectors, the remaining system is $D\widetilde t>H-p$, $\Delta m\,\widetilde t\geq\Delta B$. If any selection comparisons are required to be strict, include them in the strict family. For each strict row impose a common positive margin $\eta$, leaving the weak rows unchanged. Let $T$ be the cone of balanced nonnegative weights, and let $s(\xi,\zeta)$ be the total weight on strict rows. By Farkas' lemma the resulting weak linear system is feasible precisely if
\[
 \xi^\top(H-p)+\zeta^\top\Delta B+\eta s(\xi,\zeta)\leq0
 \qquad \forall(\xi,\zeta)\in T.
\]
The cone $T$ is polyhedral and pointed, hence has a finite generating set. Each generator with positive $s$ has strictly negative constant term by the assumed capacity condition; generators with zero $s$ have nonpositive constant term. A sufficiently small common $\eta>0$ satisfies all generator inequalities and hence all inequalities on $T$ (if no generator has positive $s$, any positive margin works). If the strict family is empty, the weak system follows directly from Farkas' lemma. Thus there is a normalized transfer vector satisfying the original strict and weak comparisons.

All rows of $D$ sum to zero, as do all rows of $\Delta m$ since $\mathbf m^k(q)\mathbf 1=1$. A common increase of all components of $\widetilde t$ therefore preserves the comparisons and raises every active payoff by the same amount. With finite structures, qualities and types, a sufficiently large increase simultaneously ensures $t^k_{s,a}=\widetilde t^k_{s,a}+(1-\lambda)d^k_{s,a}\geq0$ and strictly positive intended utility for every type. Lemma~\ref{lem:menu-reduction} then supports the desired choices with full participation. No uniqueness of choices is needed for weak comparisons. Prescribed ties, if desired, can be represented by a pair of opposite weak inequalities; undesired ties are excluded by strict comparisons. Financing invariance follows since $D,\Delta m,H,p,\Delta B$ are independent of $\lambda$.
\end{proof}

\begin{proof}[Proof of Proposition~\ref{prop:menu-neutrality}]
For part 1, $V_j(k,q)=\widehat V(k,q)-f(\theta_j)$ for a function $\widehat V$ independent of type. Retaining a policy that contains a global maximizer of $\widehat V$ leaves every type's maximum active payoff unchanged. Its set of optimizing pairs can only shrink, so \eqref{eq:menu-worst-cost} cannot increase; participation is unchanged. The opposite value inequality follows by singleton inclusion.

For part 2, write $\gamma_s=\bar\pi(s\mid q)>0$ and let $s_0$ be the signal at which the correct action may depend on quality, with $\gamma=\gamma_{s_0}$. If no signal has this property, any signal may be chosen as $s_0$. Denote the common action at each other signal by $a_s$. Fix a menu with the same disclosure structure $\mathbf M$ in every policy. For the cost comparison, normalize all penalties to their caps without loss, and define \( b_k=\sum_{s\ne s_0}\gamma_s\widetilde t^k_{s,a_s},\;\)\( T_a^k=\widetilde t^k_{s_0,a}+b_k/\gamma,\;\) and \(T_a^{\mathrm{max}}=\max_k T_a^k.\)

Then $\max_k W^k(q)=\gamma T_{a^*(q,s_0)}^{\mathrm{max}}$. At the signals $s\ne s_0$, choose zero transfers and enforcement in the new common policy. These signals have only one action cell and no deviation edges. Their expected normalized compensation is $b_{\min}=-(1-\lambda)\sum_{s\ne s_0}\gamma_s d_{s,a_s}$. At $s_0$, choose normalized transfers $\widetilde t^*_{s_0,a}=T_a^{\mathrm{max}}-b_{\min}/\gamma$. Since $b_k\geq b_{\min}$ and each old transfer is nonnegative, $\widetilde t^*_{s_0,a}\geq-(1-\lambda)d_{s_0,a}$, so the new gross transfers are nonnegative. These choices reproduce $\max_k W^k(q)$ for every quality and thus preserve all maximum utilities, participation and sets of optimal qualities.

For each cell $b$ at $s_0$, choose a maximizing original policy $k(b)$ with $T_b^{k(b)}=T_b^{\mathrm{max}}$ and inherit $e^*_{s_0,b}=e^{k(b)}_{s_0,b}$. Every edge $a\to b$ under the common structure satisfies
\[
 T_a^{\mathrm{max}}-T_b^{\mathrm{max}}+e^*_{s_0,b}\geq T_a^{k(b)}-T_b^{k(b)}+e^{k(b)}_{s_0,b}>H_{s_0,a\to b}.
\]
The new policy is SED and respects caps. Public expenditure at a quality equals expected total documentation cost plus expected normalized compensation plus audit expenditure, since $\lambda d+t=d+\widetilde t$. For any quality $q$ in cell $a$ at $s_0$, the first two terms are identical to those under policy $k(a)$, and the last is weakly lower: enforcement at $s_0$ is inherited and all other auditing is eliminated. Whenever $q$ is optimal under the new common policy for an active type $j$, the pair $(k(a),q)$ was optimal for that type under the menu. The common-policy worst expenditure is thus no greater than \eqref{eq:menu-worst-cost}. Taking infima proves part 2. The financial-monotonicity claim in the text follows by applying the same transfer adjustment as in Proposition~\ref{prop:financing-monotonicity} to every policy, leaving the normalized transfer vector fixed.
\end{proof}

\begin{proof}[Proof of Proposition~\ref{prop:finite-menu-lp}]
Given any finite menu, for each active type retain one policy containing one of its optimal pairs. All active types preserve their maximum utility and no previously inactive type becomes active. The set of optimal pairs of each active type is weakly reduced, so the worst cost cannot increase. Retain an arbitrary singleton if there are no active types. This gives at most $J$ entries. Replicating an entry to fill $J$ labels leaves incentives and expenditures unchanged.

Fix a tuple of structures and an exact regime $(I,(Q_j)_{j\in I})$. For each $j\in I$, choose a reference pair $(k_j^0,q_j^0)\in Q_j$. With $(k,q)$ ranging over the finite set of all pairs, the inducing constraints, in addition to transfer bounds, enforcement caps and strict SED for each policy, are
\begin{equation*}
\begin{aligned}
 V_j(k_j^0,q_j^0)-V_j(k,q)&=0 && (j\in I,\ (k,q)\in Q_j),\\
 V_j(k_j^0,q_j^0)-V_j(k,q)&>0 && (j\in I,\ (k,q)\notin Q_j),\\
 V_j(k_j^0,q_j^0)&>0 && (j\in I),\\
 V_j(k,q)&\leq0 && (j\notin I,\ \text{all }(k,q)).
\end{aligned}
\end{equation*}
Only regimes meeting the participation floor are considered. All comparisons are affine by \eqref{eq:menu-utility}. Lemma~\ref{lem:strict-affine} gives the inducibility test and closure of each nonempty inducing set. The regime problem \eqref{eq:menu-regime-value} is equivalent to
\[
\begin{aligned}
 \min_{z,(Z_j)_{j\in I}}\quad&\sum_{j\in I}w_j Z_j\\
 \text{subject to}\quad&z\in\overline{\mathcal Z}^{SED}(\boldsymbol{\mathcal M},\mathcal R),\\
 & Z_j\geq R_q^\lambda(\mathcal P^k),\qquad j\in I,\ (k,q)\in Q_j.
\end{aligned}
\]
This LP is feasible for every strictly inducible regime and bounded below by
zero, hence attains a finite minimum. Density of exactly inducing instruments
and continuity of the finite maxima identify this value with the infimal actual
expenditure for the regime. Conversely, every admissible menu, after capped-sanction normalization, supplies an instrument vector in its regime's inducing set and has expenditure at least the regime value. There are finitely many structure tuples and regimes. Minimizing their values establishes \eqref{eq:finite-menu-lp}.
\end{proof}


\clearpage
\setcounter{section}{0}
\renewcommand{\thesection}{S.\arabic{section}}
\renewcommand{\theHsection}{supplement.\arabic{section}}
\phantomsection
\pdfbookmark[0]{Supplementary Appendix}{supplementary-appendix}
\begin{center}
  {\Large\bfseries Supplementary Appendix\par}
\end{center}

This supplement uses the finite quality and sender-type environment maintained throughout the main paper. It contains the constructions supporting the remarks on implementation premiums, public financing and regulatory screening in the main paper. The notation, equilibrium refinement and public-expenditure objective are those of the main paper. Each section includes the complete construction and its global verification.

\section{Implementation premiums and public financing}
\label{sec:supp-financing}

Proposition~\ref{prop:finite-sed-lp} of the main paper provides an acquisition--participation regime LP characterization
of optimal SED expenditure. We now solve a particular
family analytically, without explicitly constructing
the associated linear programs. The example also
solves the broader action-transparency problem,
allowing us to characterize the implementation
premium and its dependence on public financing.

\begin{example}
\label{ex:global-sed-mix}
Let $\Omega=\{H,L\}$ with prior $1/2$, $S=\{+,-\}$, and
$Q=\{0,1,2\}$. Symmetric binary tests have precisions
$\varphi(0)=0.6$, $\varphi(1)=0.8$, and $\varphi(2)=0.9$:
\(
 \pi(+\mid H,q)=\varphi(q)\) and \(\pi(+\mid L,q)=1-\varphi(q).
\)
Each public signal has probability $1/2$. The receiver has two actions,
$\mathcal A=\{a,b\}$, yielding payoffs $0$ and $\mu(H)-0.75$,
respectively; ties are resolved in favour of $a$. Hence \( R_{+,a}=\{0\},\;\)\( R_{+,b}=\{1,2\},\;\) and \(R_{-,a}=Q.\)
Sender benefits rise with quality: $u(0)=0$, $u(1)=3$, and
$u(2)=6$. Payoffs satisfy $v_s(q,a)=u(q)$,
$v_+(q,b)=u(q)+0.1$, and $v_-(q,b)=u(q)$; the last
payoff is immaterial because $b$ is never an experiment-consistent response
after $-$. There are two cost types: the low-cost type $\theta=0$ has
probability $1-\rho$ and the high-cost type $\theta=1$ has probability
$\rho$, where $0<\rho<1$. Their quality-dependent acquisition costs are
\[
\begin{array}{c|ccc}
 & q=0 & q=1 & q=2\\ \hline
c_0(q) & 0 & 4.1 & 5.05\\
c_1(q) & 0 & 4.1 & 7.05
\end{array}
\]
Thus both benefits and costs increase with quality, while the
pre-transfer net payoffs $u(q)-c_\theta(q)$ are
$(0,-1.1,0.95)$ for type $0$ and $(0,-1.1,-1.05)$ for type $1$.
The participation floor is $\underline n=1$, and indifference entails
inactivity.

After $-$ the only message is $Q$, with zero disclosure and audit resource
cost. Its nonnegative transfer $t_-$ is optimized with the other instruments.
After $+$ the feasible evidence menu is
\(
 \mathcal M_+=\big\{\{0\},\{0,1\},\{1,2\},Q\big\}.
\)
The $a$-report is $\{0\}$, $\{0,1\}$, or $Q$; the $b$-report is $\{1,2\}$
or $Q$, and designated messages must be distinct. Literal cell certificates
$\{0\}$ and $\{1,2\}$ cost $0.1$ per use; the other reports cost zero. There
are exactly five structures. All $+$ reports have penalty cap $0.04$ and
per-audit cost $0.004$, so $\chi=0.1$. The single $-$ report has an arbitrary
positive cap and no enforcement role.
\end{example}

\paragraph{The parameter region and report-use weights.}
Maintain the open interval
\(
 \frac1{11}<\rho<\frac{10}{11}.
\)
It ensures $m_a>0.1m_b$, $m_b>0.1m_a$, and
\(\min\{0.9\rho,0.95(1-\rho)\}>0.08\), the inequalities used in the
instrument comparisons and the mixed-acquisition exclusion. Below we exhibit SED-feasible both-certified policies with expenditure approaching a value no greater than $0.05$ for every financing share. Hence no policy improving on the candidate
SED or broad values can have an equilibrium with an alternative pure
or mixed acquisition pattern. The relevant acquisition pattern is
therefore type $0$ choosing $q=2$ and type $1$ choosing $q=0$.

Action transparency then forces quality $0$ onto the $a$-report and
quality $2$ onto the $b$-report. If $M_b=Q$, the distinct $a$-report
excludes quality $2$; if $M_b=\{1,2\}$, the $b$-report excludes quality $0$.
Each signal has probability $1/2$, giving the equilibrium report weights
\(
 m_a=\frac{\rho}{2}\) and \(m_b=\frac{1-\rho}{2}.\)
The common transfer after $-$ changes neither sorting nor positive-signal
reporting incentives; it is zero in the infimal constructions.

\paragraph{SED: comparing every structure.}
Define
\begin{equation}
\begin{aligned}
 f(\rho)&:=0.002+0.028\rho,\\
 K_A(\rho)&:=0.16m_a+0.004m_b=f(\rho)+0.1m_a,\\
 K_F^\lambda(\rho)&:=0.1m_a+0.1\lambda m_b,\\
 K_B^\lambda(\rho)&:=
 \begin{cases}
 0.06m_b+0.004m_a,&0\leq\lambda\leq0.6,\\
 0.1\lambda m_b+0.01(1-\lambda)m_a,&0.6\leq\lambda\leq1.
 \end{cases}
\end{aligned}
\label{eq:parametric-architecture-costs}
\end{equation}
The cost functions suppress arguments fixed in this example; Section~S.3 varies the positive-signal cap. The five admissible pairs of reports and their infimal SED costs are:
\begin{center}
\begin{tabular}{lcc}
\hline
$(M_a,M_b)$ & Deviation edges & SED public cost\\
\hline
$(\{0,1\},Q)$ & $a\to b$, $b\to a$ & infeasible\\
$(\{0\},Q)$ & $a\to b$ & $K_A(\rho)$\\
$(\{0,1\},\{1,2\})$ & $b\to a$ & $K_B^\lambda(\rho)$\\
$(Q,\{1,2\})$ & $b\to a$ & $K_B^\lambda(\rho)$\\
$(\{0\},\{1,2\})$ & none & $K_F^\lambda(\rho)$\\
\hline
\end{tabular}
\end{center}
The two $b$-certified pairs have the same infimal cost, since
both possible $a$-reports have zero documentation cost and the
same robust deviation gain.

The coarse pair violates the strict cycle-capacity condition (Theorem~\ref{thm:cycle-characterization} of the main paper). Certification of either report deletes one edge, and certification of both deletes all edges. When only $a$ is certified, the infimal instruments use $e_b=0.04$ and $t_a=0.16-0.1\lambda$, so transfers and capped auditing are jointly used; when only $b$ is certified, the closed enforcement level is $\min\{0.04,0.1(1-\lambda)\}$. The fully certified option requires no enforcement; a participation payment may still be needed. The full derivations and strict cost-approaching instruments are in Section~\ref{app:global-example-proof}. The global SED infimum is
\[
 C^{SED}_\lambda(1;\overline{\mathbf P})=\min\{K_A(\rho),K_B^\lambda(\rho),K_F^\lambda(\rho)\}.
\]

\paragraph{Broader equilibrium-robust action transparency.}
The global verification establishes that the two cost-approaching policies (one with $b$ certified and one fully coarse) yield
\[
 C^{AT}_\lambda(1;\overline{\mathbf P})=\min\{0.1\lambda m_b,f(\rho)\}.
\]
The two cost-approaching AT constructions given in Section~\ref{app:global-example-proof} also satisfy RSED. Under
the $b$-certified structure, the equilibrium-acquired qualities $0$ and
$2$ cannot truthfully use one another's reports, so their restricted
edge inequalities are vacuous. Under the both-coarse structure, the
only cross-cell edge generated by an acquired quality is $a\to b$ at
$q=0$, and $t_a-t_b+e_b=0.1+\varepsilon$ for $\varepsilon>0$ exceeds its quality-specific
robust gain $\gamma^\lambda_{+,a\to b}(0;\mathbf M_+)=0.1$; quality $2$ cannot truthfully use $M_a$.
Quality $1$, which generates the remaining problematic edges, is
never acquired in any equilibrium. Hence the RSED infimum matches the
AT infimum throughout the maintained parameter range:
\begin{equation}\label{eq:example-rsed-equals-at}
 C^{RSED}_\lambda(1;\overline{\mathbf P})
 =C^{ERC}_\lambda(1;\overline{\mathbf P})
 =C^{AT}_\lambda(1;\overline{\mathbf P})
 =\min\{0.1\lambda m_b,f(\rho)\}.
\end{equation}
The constructions approach the relevant lower bounds. At the
both-coarse boundary ($t_a=0.06$, $t_b=t_-=e_a=0$, $e_b=0.04$), a
nontransparent \emph{partially pooling} FI-EC-PBE exists throughout
$0<\rho<1$. Both types retain their respective acquisitions.
Following $+$, quality $2$ always submits $Q$, while quality $0$
submits $Q$ with probability $\varrho$ and $M_a=\{0,1\}$ otherwise,
where
\[
 0<\varrho<\min\left\{1,\frac{1-\rho}{\rho}\right\}.
\]
Both positive-signal reports are then on path. Bayes' rule yields
\[
 \Pr(H\mid +,Q)
 =\frac{0.6\rho\varrho+0.9(1-\rho)}
        {\rho\varrho+1-\rho}>0.75,
 \qquad
 \Pr(H\mid +,M_a)=0.6.
\]
The receiver therefore chooses $b$ after $Q$ and $a$ after $M_a$.
Quality $0$ is indifferent between these reports because
$t_a=0.1-e_b=0.06$; quality $2$ cannot use $M_a$. The acquisitions
remain strictly optimal (type $1$ obtains $0.03$ at quality $0$,
whereas type $0$ obtains $1$ at quality $2$). All reports are on path,
so their beliefs are Bayesian and the FI restriction is satisfied.
The equilibrium is not action-transparent because quality $0$ induces
$b$ with positive probability. This construction also applies for
$\rho\geq1/2$, where full pooling on $Q$ would not sustain action
$b$. At the $b$-certified boundary, the type choosing quality $0$
is indifferent to inactivity. Thus the constructions reach their
infima only as limits of feasible policies, including under the
mixed-strategy AT benchmark.

\paragraph{Financing, structure switching, and the implementation premium.}
Because $K_A(\rho)=f(\rho)+0.1m_a$ and
$K_F^\lambda(\rho)=0.1\lambda m_b+0.1m_a$, the exact premium is
\begin{equation*}
 \Pi_\lambda(1;\overline{\mathbf P})
 =\min\Big\{0.1m_a,\ K_B^\lambda(\rho)
       -\min\{0.1\lambda m_b,f(\rho)\}\Big\}.
\end{equation*}
The expression follows by subtracting
$C^{RSED}_\lambda=C^{AT}_\lambda=\min\{0.1\lambda m_b,f\}$
from the minimum of $K_A$, $K_B^\lambda$, and $K_F^\lambda$.
On the maintained parameter interval the premium is nonnegative but
need not be strictly positive: for example, $\rho=0.8$ and
$\lambda=1$ give $K_B^1=C_1^{AT}=0.1m_b$.
In this family $\Pi_\lambda^{\rm proc}=\Pi_\lambda^{\rm robust}=0$; the entire premium equals
$\Pi_\lambda^{\rm off}=C^{SED}_\lambda-C^{RSED}_\lambda$:
the extra expenditure is attributable to SED's deterrence of deviations
by qualities not acquired in equilibrium.

At $\rho=0.2$, the $b$-certified SED option never improves upon
$\min\{K_A,K_F^\lambda\}$, so
\( C^{SED}_\lambda=0.01+\min\{0.04\lambda,0.0076\},\;\)
\(C^{AT}_\lambda=\min\{0.04\lambda,0.0076\},\;\) and
\(\Pi_\lambda=0.01.\)

For both benchmarks, the structure yielding the lowest infimal expenditure changes at $\lambda=0.19$: below the threshold, SED uses two certificates and broad transparency only certifies $b$; above it, SED certifies only $a$ and broad transparency uses two coarse reports. At the threshold the respective structure-specific infima coincide. The premium is constant despite both switches.

At $\rho=0.35$, $m_a=0.175$, $m_b=0.325$, and $f=0.0118$. The costs
are $K_A=0.0293$, $K_F^\lambda=0.0175+0.0325\lambda$, and
\[
 K_B^\lambda=
 \begin{cases}
 0.0202,&\lambda\leq0.6,\\
 0.00175+0.03075\lambda,&\lambda\geq0.6.
 \end{cases}
\]
It follows that
\(
 \Pi_0=0.0175,\;\) \(\Pi_{0.5}=0.0084,\;\) and
\( \Pi_1=0.0175.
\)
Thus the premium first decreases and subsequently increases even though
both benchmark expenditure functions are weakly increasing. The mechanism
is that the two benchmarks switch among disclosure structures yielding the lowest infimal
expenditure at different financing shares. No corresponding general
monotonicity claim is available for the premium.

The financing comparison also illustrates instrument complementarity. For the $a$-certified SED policy, the
limit instruments $e_b=0.04$ and $t_a=0.16-0.1\lambda$ are both positive
throughout $[0,1]$. Partial certification, transfers, and capped auditing
can therefore jointly approach the infimal expenditure for financing shares at which this
structure yields the SED value. The premium in this family measures the additional optimized expenditure for strict deterrence at unacquired qualities, even though AT already guarantees correct receiver actions
in every maintained FI-EC-PBE at potentially lower public expenditure.

\subsection{Global verification}
\label{app:global-example-proof}

We verify the global infima reported in Example
\ref{ex:global-sed-mix}. All five admissible pairs of positive-signal
reports are enumerated in the table above. At the negative
signal the only report is $Q$, so its transfer $t_-$ affects both
qualities identically and is zero in each least-cost construction.

\paragraph{Excluding the intermediate quality.}
All three binary experiments have ex-ante signal distribution
$(1/2,1/2)$, independent of quality. For any fixed receiver strategy an optimal reporting mixture is supported on payoff-maximizing reports, so it suffices to compare acquisition payoffs for each such report of quality $1$. If $q=1$ uses an $a$-report after
$+$, then $0$ can truthfully send the same report. The receiver
response and reporting instruments can be held fixed under this
deviation. The sender forgoes $u(1)-u(0)=3$ in intrinsic benefits but
saves $c_\theta(1)-c_\theta(0)=4.1$ in acquisition costs, for a
strict net gain of $1.1$. Any $a$-role penalty for quality $1$
also disappears at quality $0$.
If $q=1$ uses a $b$-report, quality $2$ can send that report without
a $b$-role penalty. Its intrinsic benefit gain is $u(2)-u(1)=3$,
whereas the incremental acquisition cost is $0.95$ for type $0$
and $2.95$ for type $1$. The net gain is therefore at least $0.05$;
reporting and signal probabilities are unchanged. Thus no type can
optimally acquire $q=1$, regardless of the receiver's
experiment-consistent continuation responses.

\paragraph{Excluding other acquisition patterns, including mixtures.}
Fix any full-participation action-transparent FI-EC-PBE, allowing
mixed acquisition and reporting, and let $d_a,d_b\in\{0,0.1\}$ be
the documentation costs of the positive-signal designated reports.
The following incentive comparisons apply whenever the specified
quality has positive acquisition probability for a type.

If type $0$ acquires quality $0$, she must report through $a$ after
$+$: were she to use $b$, she could acquire quality $2$ instead,
keep the same report and receiver response, and increase intrinsic
benefit net of acquisition cost by $6-5.05=0.95$, while removing
any wrong-cell penalty. Alternatively, acquiring quality $2$ and
using its truthful $b$-report yields intrinsic net benefit at least
$0.95$, even under the least favorable evidence-compatible receiver
response, and incurs no $b$-role penalty. The selected quality-$0$
$a$-report yields intrinsic net benefit zero. Since the relevant
transfer and documentation costs occur after $+$ with probability
$1/2$, optimality of quality $0$ requires
\[
 t_a-t_b\geq1.9+(1-\lambda)(d_a-d_b)\geq1.8.
\tag{A}\label{eq:ex41-type0-wrong-acquisition}
\]
This inequality holds even if type $0$ assigns only a positive,
rather than unit, probability to quality $0$.

Similarly, if type $1$ acquires quality $2$, she must use the
$b$-report after $+$: otherwise changing to quality $0$ while
retaining the $a$-report and receiver response strictly increases
intrinsic net payoff and removes any wrong-cell penalty. With the
on-path $b$ action, her payoff net of acquisition cost before
transfers is $6+0.05-7.05=-1$. Deviating to quality $0$ and its
truthful $a$-report yields at least zero before transfers, even
under the least favorable compatible receiver response. Hence
\[
 t_b-t_a\geq2+(1-\lambda)(d_b-d_a)\geq1.9.
\tag{B}\label{eq:ex41-type1-wrong-acquisition}
\]
This too holds whenever quality $2$ has positive acquisition
probability for type $1$. Neither comparison invokes SED.

The inequalities (A) and (B) cannot hold simultaneously. If type
$0$ assigns positive probability to quality $0$, then type $1$
cannot acquire quality $2$ with positive probability. Since quality
$1$ is strictly dominated and the participation floor requires
both types to participate, type $1$ must acquire quality $0$ with probability one. Inequality (A) also makes its designated $a$-report strictly preferable to any truthful $b$-report: the transfer advantage is at least $1.8$, whereas the maximum combined response and private documentation advantage of the alternative is at most $0.2$, and any wrong-cell penalty only reduces that advantage. Nonnegative
transfers and (A) therefore imply
\[
 RC^\lambda\geq\frac{\rho}{2}t_a
 \geq0.9\rho>0.08
 \qquad\left(\rho>\frac1{11}\right).
\]
Conversely, if type $1$ assigns positive probability to quality
$2$, then type $0$ cannot acquire quality $0$. It must acquire
quality $2$ with probability one. By (B), its $b$-report is strictly preferable to any truthful $a$-report, since the transfer advantage is at least $1.9$ and the maximum combined response and private documentation advantage of the alternative is at most $0.2$. Nonnegative transfers and (B) give
\[
 RC^\lambda\geq\frac{1-\rho}{2}t_b
 \geq0.95(1-\rho)>0.08
 \qquad\left(\rho<\frac{10}{11}\right).
\]
These lower bounds do not multiply a transfer by the full mass of
a type that might itself be mixing: in each case the cost is paid
by the \emph{other} type, which must acquire the indicated quality
with probability one. The both-certified SED construction below approaches a cost no greater than $0.05$. Therefore, throughout
$1/11<\rho<10/11$, any policy that improves on that upper bound
must have type $0$ acquiring quality $2$ and type $1$ acquiring
quality $0$ with probability one in \emph{every} FI-EC-PBE.

\paragraph{Reports used under sorting.}
With quality $2$ selected by type $0$ and quality $0$ by type $1$,
positive-signal action transparency requires $b$ for quality $2$
and $a$ for quality $0$. Since the admissible report pairs are
distinct, the only report available to quality $2$ when $M_b=Q$
is $b$, and the only report available to quality $0$ when
$M_b=\{1,2\}$ is $a$. Pooling these qualities on one report
would violate transparency. Thus on-path reporting is necessarily
compliant, yielding the report-use weights defined above.

\paragraph{SED lower bounds and attainability in the infimum.}
For $(M_a,M_b)=(\{0,1\},Q)$ both edges occur. Each normalized
response gain is $0.1$, so their cycle gain is $0.2$, above the total
penalty capacity $0.08$; this structure is SED-infeasible.
For $(\{0\},Q)$ there is only the edge $a\to b$ with normalized response gain $H_{+,a\to b}=0.1$ and signed gain $\Gamma^\lambda_{+,a\to b}=0.2-0.1\lambda$. Because $m_a>0.1m_b$, the least-cost closed
instruments use $e_b=0.04$, $t_a=0.16-0.1\lambda$, and $t_b=0$.
Their public cost is $K_A(\rho)$. Taking $t_a$ slightly above this
level gives strict edge deterrence and full participation, without
changing the acquisition pattern.

For either $(\{0,1\},\{1,2\})$ or $(Q,\{1,2\})$, the sole edge
is $b\to a$, with normalized response gain $H_{+,b\to a}=0$ and signed gain $\Gamma^\lambda_{+,b\to a}=0.1(1-\lambda)$ and public documentation
cost $0.1\lambda m_b$. Since $0.1m_a<m_b$, setting $e_a=0.04$ and
$t_b=0.06-0.1\lambda$ is cheapest when $\lambda\leq0.6$; for
$\lambda\geq0.6$, set $e_a=0.1(1-\lambda)$ and $t_b=0$.
Other report transfers vanish in the closure. These choices yield
$K_B^\lambda(\rho)$. At the boundary, use sufficiently small
increases in $t_b$ and in the participating quality-$0$ sender's
$a$-transfer (and, when necessary, enforcement) to satisfy both
strict edge deterrence and strict participation. The associated
additional cost tends to zero. The two possible $a$-reports have
the same documentation and normalized response gains, and hence
the same infimal cost.

For $(\{0\},\{1,2\})$ there is no cross-cell edge.
Quality $0$ needs $t_a+t_->0.1(1-\lambda)$ for participation;
choosing $t_-=t_b=0$ and $t_a=0.1(1-\lambda)+\varepsilon$
approaches the minimum. Total expenditure tends to
$0.1m_a+0.1\lambda m_b=K_F^\lambda(\rho)$.
Each construction strictly induces type $0$ at quality $2$
and type $1$ at quality $0$. Under SED all equilibria then
have the designated receiver actions and the same report-use
frequencies, by Proposition~\ref{prop:fixed-architecture-transparency} of the main paper.
The five-case enumeration establishes
$C^{SED}_\lambda=\min\{K_A,K_B^\lambda,K_F^\lambda\}$.

\paragraph{Broad lower bound and robust constructions.}
Consider any broadly action-transparent feasible policy at the sorted
pattern. If $M_b=\{1,2\}$, the on-path quality-$2$ users require
public documentation spending of at least $0.1\lambda m_b$; other
outlays are nonnegative. If $M_b=Q$, it is used on path by quality
$2$ and the receiver must choose $b$ there. Since quality $0$
can truthfully deviate from its on-path $a$-report to this same
on-path $b$-report, its no-deviation condition requires
\(
 t_a-t_b+e_b\geq0.1+(1-\lambda)d_a,
\)
where $d_a\in\{0,0.1\}$ and $d_b=0$. Writing
$t_a\geq0.1+(1-\lambda)d_a+t_b-e_b$ and using
$0\leq e_b\leq0.04$, $t_b\geq0$, and $m_a>0.1m_b$ gives
\[
\begin{aligned}
 RC^\lambda
 &\geq \lambda m_a d_a+m_a t_a+m_b(t_b+0.1e_b)\\
 &\geq m_a\bigl(0.06+d_a\bigr)+0.004m_b
 \geq 0.06m_a+0.004m_b=f(\rho).
\end{aligned}
\]
The comparison uses an on-path deviation, not an assumption about
an unused report's receiver action. The two cases exhaust all five
structures and yield
$C^{AT}_\lambda\geq\min\{0.1\lambda m_b,f(\rho)\}$.

To approach $0.1\lambda m_b$, use
$(M_a,M_b)=(\{0,1\},\{1,2\})$,
$t_a=\varepsilon>0$ and $t_b=t_-=0$ with zero auditing.
The acquired qualities $0$ and $2$ cannot truthfully use one
another's reports. Quality $1$ remains strictly suboptimal.
Both types strictly prefer their stated quality choices and participation;
these incentives do not depend on off-path receiver beliefs. Hence every
FI-EC-PBE has the same acquired qualities and the same distinct on-path
reports. Bayes-consistent beliefs following those reports are supported on
the respective action cells, so every such equilibrium is action-transparent. A pure equilibrium is obtained by prescribing these choices and Bayesian beliefs at all used reports (all designated reports are used), and completing reporting at unused qualities by optimal truthful reports.
The cost tends to $0.1\lambda m_b$.

To approach $f(\rho)$, use $(M_a,M_b)=(\{0,1\},Q)$,
$t_a=0.06+\varepsilon$, $t_b=t_-=0$, and $e_b=0.04$.
Quality $0$ strictly prefers $a$ to the truthful on-path
$b$-report even under the most favorable receiver response,
while quality $2$ cannot use $a$. Both types strictly
participate and retain their respective quality choices;
these strict incentives rule out alternative sorting or reporting in
any FI-EC-PBE. Thus the only on-path quality using $a$ is $0$
and the only one using $b$ is $2$. Bayes' rule then yields the
corresponding full-information receiver actions. As in the first construction, the stated pure choices and Bayesian beliefs at all designated reports give an FI-EC-PBE, with optimal reporting at unused qualities. The expenditure tends to
$0.06m_a+0.004m_b=f(\rho)$.
This proves the reverse inequality. The mixed-acquisition exclusion applies in every transparent equilibrium of a potentially improving policy; since the admissible class requires at least one such equilibrium, the lower bound remains valid without a pure-equilibrium existence restriction. Strict margins explain why the reported costs are infima.

\section{Procedural compliance and belief-independent deterrence}
\label{subsec:erc-gap-example}

The preceding family has $C_\lambda^{AT}=C_\lambda^{ERC}
=C_\lambda^{RSED}$ and isolates the off-equilibrium coverage premium.
The following smaller environment shows that the two other cost
components can each be strictly positive.

\begin{example}\label{ex:erc-gaps}
Let $\Omega=\{H,L\}$ have prior $1/2$, $S=\{+,-\}$,
and $Q=\{q_0,q_1\}$. Symmetric binary tests have precisions
$\varphi(q_0)=0.6$ and $\varphi(q_1)=0.9$, so each signal has probability
$1/2$. The receiver chooses $b$ if her posterior on $H$ exceeds
$0.75$, and $a$ otherwise, breaking ties toward $a$. Thus
$R_{+,a}=\{q_0\}$, $R_{+,b}=\{q_1\}$, and $R_{-,a}=Q$.
There is one sender type with $c(q_0)=0$, $c(q_1)=10$,
$v_s(q,a)=1$ for both signals and qualities, and
$v_+(q,b)=1.2$, and $v_-(q,b)=1$ for both qualities. The participation floor is $1$ and $\lambda=0$.

The hard-evidence menus are
$\mathcal M_+=\{\{q_0\},Q\}$ and $\mathcal M_-=\{Q\}$.
Non-rationing uniquely designates
$M_{+,a}=\{q_0\}$, $M_{+,b}=Q$, and $M_{-,a}=Q$.
Documentation costs are $d_{+,a}=1$ and $d_{+,b}=d_{-,a}=0$.
All penalty caps equal $0.1$ and all audit costs equal $1$.
Then the globally optimized costs within this evidence technology are
\begin{equation}\label{eq:erc-gap-costs}
 C_0^{AT}=0,\qquad C_0^{ERC}=0.45,\qquad C_0^{RSED}=C_0^{SED}=0.55.
\end{equation}
\end{example}

For AT, zero transfers and audits permit the acquired quality $q_0$
to use the costless but wrong-cell report $M_{+,b}$ after $+$;
the receiver nevertheless correctly chooses $a$.
ERC instead requires a transfer approaching $0.9$ on $M_{+,a}$,
using the maximal off-path expected enforcement level $e_{+,b}=0.1$.
RSED requires a transfer approaching $1.1$ to deter the wrong-cell
report even when it induces receiver action $b$. Since $+$ occurs
with probability $1/2$, these transfers generate the two strictly
positive cost increments. The verification below establishes all-equilibrium
compliance and the global lower bounds, including the possibility
of acquiring $q_1$.

\subsection{Global verification}
\label{app:erc-gap-verification}

\begin{proof}[Verification of Example~\ref{ex:erc-gaps}]
The designated-report structure is unique: after $+$, the report
containing $q_1$ must be $Q$ and the other must be $\{q_0\}$;
after $-$ there is only $Q$. All costs below are therefore globally
optimized over the admissible transfers and audits, not just over
one selected disclosure structure.

\emph{AT upper bound.} Take all transfers and audits to be zero.
Acquisition of $q_1$ is strictly unprofitable because its intrinsic
continuation payoff is at most $1.2$ and its acquisition cost is $10$.
The participating sender acquires $q_0$ and uses $M_{+,b}=Q$ after
$+$, avoiding the documentation cost on $M_{+,a}$, and uses
$M_{-,a}$ after $-$. On either on-path report, the receiver infers
$q_0$ and chooses the correct action $a$. The unused singleton
report $M_{+,a}$ also supports $a$. This is a pure FI-EC-PBE;
indeed, any FI-EC-PBE acquires $q_0$ and uses the cheaper
$M_{+,b}$, so AT holds in all equilibria. Participation is strict
and public expenditure is zero. Nonnegativity proves $C_0^{AT}=0$.

\emph{ERC upper bound.} For $0<\varepsilon<0.2$, set
$t_{+,a}=0.9+\varepsilon$, all other transfers to zero, and
$e_{+,b}=0.1$ (implemented at the penalty cap), with other
expected enforcement zero. The sender acquires $q_0$, uses
$M_{+,a}$ after $+$ and $M_{-,a}$ after $-$, and the receiver
takes $a$ on path. An off-path belief concentrated on $q_0$ after
$M_{+,b}$ is FI-consistent: for $q_0$, the maximal payoff from
this report, $1.2-0.1=1.1$, exceeds the payoff $0.9+\varepsilon$
from its singleton alternative, so $q_0$ is not uniformly strictly
excluded. The off-path action $a$ makes deviation to $M_{+,b}$
yield $1-0.1=0.9$, strictly below $0.9+\varepsilon$.
Quality $q_1$ is strictly unprofitable given its acquisition cost.
The prescribed pure choices with these on- and off-path beliefs, completed by optimal reporting at unused qualities, constitute an FI-EC-PBE. In any equilibrium, if $q_0$ used $M_{+,b}$ on path, the receiver
would choose $a$, and the sender would strictly prefer the singleton
report. Hence all FI-EC-PBEs are compliant and the participation
floor is met. As the audited report is off path, expenditure is
$(0.9+\varepsilon)/2$, giving $C_0^{ERC}\le0.45$.

\emph{RSED upper bound.} Replace the preceding transfer by
$t_{+,a}=1.1+\varepsilon$, retaining $e_{+,b}=0.1$ and all other
instruments. For the only edge generated by $q_0$,
\[
\gamma^0_{+,a\to b}(q_0;\mathbf M_+)
=(1.2-1)+(1-0)=1.2,
\qquad t_{+,a}-t_{+,b}+e_{+,b}=1.2+\varepsilon.
\]
This is also the only edge in the entire disclosure structure, since $q_1$ cannot use the singleton report and there are no edges after $-$. Hence the same strict inequality gives SED, not merely RSED. The sender acquires $q_0$ and reports
compliantly in every equilibrium. An FI-consistent off-path
receiver response exists (for example $b$, supported on $q_1$),
and participation is strict. Public expenditure approaches
$1.1/2=0.55$ as $\varepsilon\downarrow0$.

\emph{Global lower bounds.} Consider any ERC- or RSED-admissible policy and any of its maintained equilibria. Such an equilibrium exists by FI admissibility and has full participation; no purity is required. Given
acquisition of $q_1$, expected intrinsic continuation utility is at
most $1.1$ (each signal has probability $1/2$), while acquisition
cost is $10$, documentation costs and penalties are nonnegative,
and inactivity yields zero. Consequently, the expected transfer
conditional on $q_1$ must be at least $8.9$, so conditional public
expenditure is at least $8.9$.

Given acquisition of $q_0$, ERC requires use of the singleton
$M_{+,a}$ after $+$, at which the receiver must take $a$.
Deviating to the truthful report $M_{+,b}$ yields at least
$1+t_{+,b}-e_{+,b}\ge0.9$ whatever compatible receiver response
is specified, whereas the compliant report yields $t_{+,a}$.
Therefore sender optimality requires $t_{+,a}\ge0.9$, and
conditional public expenditure is at least $0.9/2=0.45$.
Since equilibrium costs average these lower bounds across acquired
qualities, every ERC-admissible policy has worst-equilibrium
expenditure at least $0.45$.

For RSED, whenever $q_0$ is acquired with positive equilibrium
probability, its strict margin requires
$t_{+,a}-t_{+,b}+e_{+,b}>1.2$. The penalty cap
$e_{+,b}\le0.1$ and nonnegative transfers imply
$t_{+,a}>1.1$, so conditional public expenditure given $q_0$
is at least $0.55$. If only $q_1$ is acquired, expenditure is
at least $8.9$. Mixtures cannot lower either benchmark's bound.
By nesting, $C_0^{SED}\geq C_0^{RSED}$, and the SED construction supplies the matching upper bound. Together with the constructions above, the four exact infima
are those in \eqref{eq:erc-gap-costs}.
\end{proof}

\section{Screening through differentiated disclosure structures}
\label{subsec:screening-example}

Return to Example~\ref{ex:global-sed-mix}, changing only the positive-signal penalty cap from $0.04$ to $p\geq0.04$ and retaining the per-audit resource cost $\kappa=0.004$. Let $g=0.1$ denote both the documentation cost of a literal cell certificate and the sender's additional benefit from inducing $b$ after $+$. Write $\chi=\kappa/p$, $d^{\mathrm{priv}}=g(1-\lambda)$, $e_{\mathrm{cap}}=\min\{p,g\}$, $g_{\mathrm{res}}=g-e_{\mathrm{cap}}$ and $d_{\mathrm{cap}}=\min\{d^{\mathrm{priv}},p\}$. Maintain $1/11<\rho<10/11$. Denote the only-$a$-certified structure by $A$, either only-$b$-certified structure by $B$, the both-certified structure by $F$, and the fully coarse structure by $C$ (no literal $+$-cell certificate). The latter is SED-feasible exactly when $p>g$. In this section the cost functions $K_A,K_B,K_F,K_C,K_S$ suppress their arguments $(\rho,\lambda,p)$.

For each policy $k$, set $T_a^k=\widetilde t^k_{+,a}+t_-^k$ and $T_b^k=\widetilde t^k_{+,b}+t_-^k$. Here the negative-signal report is costless, and the positive-signal normalized transfers are as in the main paper. Quality $1$ remains strictly dominated by quality $2$ under SED; as shown in the verification below, any menu approaching the optimum induces type $1$ (high cost) to acquire $0$ and type $0$ (low cost) to acquire $2$ in every equilibrium.

\paragraph{A cross-policy cycle.} Consider a menu in which the high-cost type selects $B$ and the low-cost type selects $A$. Neither type then uses a costly certificate on path. The two SED constraints and the two same-quality selection constraints are
\begin{equation}\label{eq:screening-example-cycle}
\begin{aligned}
 T_a^A-T_b^A+e_b^A&>g, & T_b^B-T_a^B+e_a^B&>0,\\
 T_a^B-T_a^A&\geq0, & T_b^A-T_b^B&\geq0.
\end{aligned}
\end{equation}
Adding them eliminates all four compensation variables and gives $e_b^A+e_a^B>g$. This is a mixed balanced combination of the constraints in Theorem~\ref{thm:joint-capacity} of the main paper: the two reporting edges are in distinct acyclic structures, but self-selection closes a cycle. The separating arrangement is feasible only if $p>g/2=0.05$; the construction in the verification below shows that this is also sufficient, even with strict selection and acquisition incentives. In contrast, the fully coarse common structure has cycle gain $2g$, requiring $p>g$.

\paragraph{Exact expenditure comparison.} The infimal common-policy costs associated with the four structures generalize the expressions in \eqref{eq:parametric-architecture-costs}. We use the same labels $K_A,K_B,K_F$ here, suppressing their arguments $(\rho,\lambda,p)$; the earlier expressions specialize to $p=0.04$:
\begin{equation}\label{eq:screening-example-costs}
\begin{aligned}
 K_A&=\tfrac12[\rho(g+g_{\mathrm{res}})+\chi(1-\rho)e_{\mathrm{cap}}],\\
 K_B&=\tfrac12[(1-\rho)(g-d_{\mathrm{cap}})+\chi\rho d_{\mathrm{cap}}],\\
 K_F&=\tfrac g2[\rho+\lambda(1-\rho)],\\
 K_C&=\tfrac12\chi g \quad (p>g),
\end{aligned}
\end{equation}
where $K_C=+\infty$ if $p\leq g$. The separating menu just described has infimal expenditure
\begin{equation}\label{eq:screening-example-ks}
 K_S=\tfrac12[\rho(1+\chi)g_{\mathrm{res}}+\chi(1-\rho)e_{\mathrm{cap}}]\quad(p>g/2),
\end{equation}
with $K_S=+\infty$ otherwise. Its cost is independent of public financing because the costly certificates are never used in equilibrium.

\begin{proposition}[Value of screening in Example~\ref{ex:global-sed-mix}]\label{prop:screening-example}
For the extended cap range $p\geq0.04$ and maintained type shares, the infimal common and menu costs are
\begin{equation}\label{eq:screening-example-values}
\begin{aligned}
 C_\lambda^{SED}&=\min\{K_A,K_B,K_F,K_C\},\\
 C_\lambda^{SED,\mathrm{menu}}&=\min\{C_\lambda^{SED},K_S\}.
\end{aligned}
\end{equation}
Menus strictly reduce expenditure if and only if $p>g/2$ and $K_S<K_B$. All gains arise from differentiated disclosure structures. The value of screening is weakly increasing in $\lambda$ for fixed $(\rho,p)$.
\end{proposition}

The global verification below compares arbitrary finite menus and establishes the financing comparative static. Proposition~\ref{prop:menu-neutrality} of the main paper implies that financial differentiation alone yields no saving here.

\paragraph{Intermediate and larger caps.} When $g/2<p\leq g$ and $K_S<K_B$, screening can avoid certification expenditure that cannot be eliminated by any common SED policy. 

When $p>g$, fully coarse common regulation becomes enforceable but screening can still save auditing costs: $K_S=(1-\rho)K_C$. The high-cost type's policy removes one edge by certification that is unused on path; its enforcement can approach zero. The low-cost type's policy retains the other edge, with enforcement approaching $g$. At these caps the condition $K_S<K_B$ becomes
\begin{equation}\label{eq:screening-large-cap-threshold}
 \chi(2\rho-1)+\lambda(1-\rho-\chi\rho)>0.
\end{equation}
In particular, at $\lambda=1$, the common optimum is $K_C$ and the menu optimum is $(1-\rho)K_C$, a proportional reduction of $\rho$. At $\lambda=0$, strict savings arise exactly when $\rho>1/2$.

\Needspace{13\baselineskip}
\begin{center}
\begin{tabular}{ccrrr}
\hline
$p$ & $\lambda$ & Common SED & Menu SED & Saving (\%)\\
\hline
0.04 & 0 & 0.018800 & 0.018800 & 0\\
0.04 & 1 & 0.030000 & 0.030000 & 0\\
0.06 & 0 & 0.012800 & 0.009733 & 24.0\\
0.06 & 0.6 & 0.018533 & 0.009733 & 47.5\\
0.06 & 1 & 0.029200 & 0.009733 & 66.7\\
0.12 & 0 & 0.000667 & 0.000667 & 0\\
0.12 & 1 & 0.001667 & 0.001000 & 40.0\\
\hline
\end{tabular}
\end{center}
\noindent\textit{Illustration:} infimal costs for $\rho=0.4$ (rounded).

Disclosure differentiation can reduce expenditure both when fully coarse common regulation is infeasible and when it is feasible. In the former case, differentiated structures can avoid the equilibrium use of costly certificates; in the latter, they can reduce enforcement expenditure. These channels need not be mutually exclusive. The comparison with fixed-structure menus establishes the value of allowing disclosure differentiation beyond financial differentiation alone. The analysis assumes no fixed cost of offering an additional policy; such costs can limit the fiscal value of differentiation.

\subsection{Global verification}
We now prove Proposition~\ref{prop:screening-example} and the structure-specific expressions \eqref{eq:screening-example-costs}--\eqref{eq:screening-example-ks}. Throughout, $p\geq0.04$, $g=0.1$, $\kappa=0.004$, $\chi=\kappa/p\leq0.1$, $d^{\mathrm{priv}}=g(1-\lambda)$, $e_{\mathrm{cap}}=\min\{p,g\}$, $g_{\mathrm{res}}=g-e_{\mathrm{cap}}$ and $d_{\mathrm{cap}}=\min\{d^{\mathrm{priv}},p\}$. The maintained type shares imply $\rho>\chi(1-\rho)$ and $1-\rho>\chi\rho$.

\emph{Acquisition and participation.} For a given policy with compensations $(T_a^k,T_b^k)$ as in the text, the SED acquisition payoffs are
\[
\begin{array}{c|ccc}
 &q=0&q=1&q=2\\\hline
\theta=0&T_a^k/2&-1.05+T_b^k/2&1+T_b^k/2\\
\theta=1&T_a^k/2&-1.05+T_b^k/2&-1+T_b^k/2
\end{array}
\]
Quality $1$ is strictly dominated by quality $2$ for either type under the same policy. Write $T_a^{\mathrm{max}}=\max_k T_a^k$, $T_b^{\mathrm{max}}=\max_k T_b^k$. Full participation requires strictly positive maximized utility. If the low-cost type optimally acquires $0$, then $T_a^{\mathrm{max}}\geq2+T_b^{\mathrm{max}}\geq1.9$, since $T_b^{\mathrm{max}}\geq-g$. The high-cost type strictly prefers $0$ and must incur public expenditure at least $T_a^{\mathrm{max}}/2$ per sender (documentation and auditing are nonnegative). Hence the worst cost is at least $0.95\rho>0.05$. If the high-cost type optimally acquires $2$, then $T_b^{\mathrm{max}}>2$ and the low-cost type strictly prefers $2$, giving cost greater than $1-\rho>0.05$. The both-certified common structure approaches cost at most $0.05$ (shown below), so neither deviation from sorting can lower the infimum. This excludes even ties yielding alternative acquisition, by Lemma~\ref{lem:menu-reduction} of the main paper. We therefore restrict attention to the sorted choices in the cost comparisons. For any optimal policy of the high-cost type, $T_a^k=T_a^{\mathrm{max}}$; for any optimal policy of the low-cost type, $T_b^k=T_b^{\mathrm{max}}$. Necessarily $T_a^{\mathrm{max}}>0$ and $-2\leq T_a^{\mathrm{max}}-T_b^{\mathrm{max}}\leq2$. We may relax $T_a^{\mathrm{max}}>0$ to $T_a^{\mathrm{max}}\geq0$ when proving lower bounds.

\emph{Common-policy costs.} For each structure the conditional expenditure at $0$ and $2$ is respectively $(T_a+d_a+\chi e_a)/2$ and $(T_b+d_b+\chi e_b)/2$, including the negative-signal transfer in $T_a,T_b$. The normalized SED conditions are
\[
\begin{array}{c|l}
 A & T_a-T_b+e_b>g\\
 B & T_b-T_a+e_a>0\\
 F & \text{none}\\
 C & T_a-T_b+e_b>g,\quad T_b-T_a+e_a>g .
\end{array}
\]
These follow from the compatible action sets in Example~\ref{ex:global-sed-mix}; they are independent of $\lambda$. In particular $C$ is infeasible when $p\leq g$. The following lower-bound argument for menus will give the common-structure bounds $K_A,K_B,K_F$ directly. For $C$, put $\delta_T=T_a-T_b$, so $e_a\geq(g+\delta_T)_+$ and $e_b\geq(g-\delta_T)_+$. With both reports costless, $T_a,T_b\geq0$. Using $(v)_+\geq v$, the sorted cost is at least
\[
 \frac{\chi g}{2}+\frac12\{[\rho+\chi(2\rho-1)]T_a+[1-\rho-\chi(2\rho-1)]T_b\}.
\]
Both coefficients are positive under the maintained type shares, so the lower bound is $K_C$.

For attainability in the infimum, take $t_-=0$ and all unlisted enforcement levels zero. In $A$, set $t_a=d^{\mathrm{priv}}+g_{\mathrm{res}}+\varepsilon$, $t_b=0$, $e_b=e_{\mathrm{cap}}$; in $B$, set $t_a=\varepsilon$, $t_b=d^{\mathrm{priv}}-d_{\mathrm{cap}}+3\varepsilon$, $e_a=d_{\mathrm{cap}}$; in $F$, set $t_a=d^{\mathrm{priv}}+\varepsilon$, $t_b=0$. When $p>g$, in $C$ set $t_a=t_b=\varepsilon$, $e_a=e_b=g+\varepsilon$. For sufficiently small $\varepsilon>0$, these respect caps and nonnegativity, all required reporting margins are strict, and both types strictly participate and acquire their intended qualities. Taking $\varepsilon\downarrow0$ yields exactly the four expressions in \eqref{eq:screening-example-costs}. In particular $K_F\leq0.05$.

\emph{Lower bounds for arbitrary menus.} By the menu reduction, select one optimal policy for each type; the worst cost is at least the cost of these selected pairs. Denote their enforcement by $e_a^H$ and $e_b^L$ on the respective used reports, and put $\delta_T=T_a^{\mathrm{max}}-T_b^{\mathrm{max}}$. A selected policy's nonmaximal compensation is at most the corresponding menu maximum. If the high-cost type uses a costless $a$-report (structure $B$ or $C$), the normalized SED condition gives $e_a^H\geq (\delta_T)_+$ and $\delta_T\leq p$. If the low-cost type uses a costless $b$-report (structure $A$ or $C$), SED gives $e_b^L\geq(g-\delta_T)_+$ and $\delta_T\geq g-p$. In fact the underlying inequalities are strict at the respective cap boundaries. These bounds follow by replacing the unused compensation with the appropriate menu maximum; this weakens the constraint. Four cases exhaust the selected structure combinations.

If only the high-cost type uses a costly certificate, $T_b^{\mathrm{max}}\geq0$, $T_a^{\mathrm{max}}\geq0$, and the cost is bounded below by
\[
 \frac12[\rho(T_a^{\mathrm{max}}+g)+(1-\rho)(T_b^{\mathrm{max}}+\chi(g-\delta_T)_+)].
\]
For fixed $\delta_T$ this is minimized by $T_a^{\mathrm{max}}=(\delta_T)_+$ and $T_b^{\mathrm{max}}=(-\delta_T)_+$. The resulting function decreases on $\delta_T<0$ and increases on $\delta_T\geq0$ (use $\rho>\chi(1-\rho)$). Over $\delta_T\geq g-p$ its minimum occurs at $\delta_T=g_{\mathrm{res}}$, yielding $K_A$.

If only the low-cost type uses a costly certificate, then $T_a^{\mathrm{max}}\geq0$, $T_b^{\mathrm{max}}\geq-d^{\mathrm{priv}}$ and $\delta_T\leq p$. The lower bound is
\[
 \frac12[\rho(T_a^{\mathrm{max}}+\chi(T_a^{\mathrm{max}}-T_b^{\mathrm{max}})_+)+(1-\rho)(T_b^{\mathrm{max}}+g)].
\]
For any feasible $T_a^{\mathrm{max}},T_b^{\mathrm{max}}$, replacing $T_a^{\mathrm{max}}$ by zero preserves the relaxed constraints and weakly reduces this bound. Now $T_b^{\mathrm{max}}\geq-d_{\mathrm{cap}}$ and the function is strictly increasing in $T_b^{\mathrm{max}}$, using $1-\rho>\chi\rho$. Its minimum is at $T_b^{\mathrm{max}}=-d_{\mathrm{cap}}$, yielding $K_B$.

If both types use costly certificates, $T_a^{\mathrm{max}}\geq0$ and $T_b^{\mathrm{max}}\geq-d^{\mathrm{priv}}$ imply the lower bound $[\rho(T_a^{\mathrm{max}}+g)+(1-\rho)(T_b^{\mathrm{max}}+g)]/2\geq K_F$.

If neither type uses a costly certificate, $T_a^{\mathrm{max}},T_b^{\mathrm{max}}\geq0$ and the two enforcement bounds require $g-p<\delta_T<p$, which is impossible when $p\leq g/2$. Otherwise, the cost is bounded below by
\[
 \frac12[\rho(T_a^{\mathrm{max}}+\chi (\delta_T)_+)+(1-\rho)(T_b^{\mathrm{max}}+\chi(g-\delta_T)_+)].
\]
For fixed $\delta_T$, take $T_a^{\mathrm{max}}=(\delta_T)_+$, $T_b^{\mathrm{max}}=(-\delta_T)_+$. The resulting function decreases for $\delta_T<0$ and increases for $\delta_T\geq0$: on $0<\delta_T<g$ its slope is $[\rho(1+\chi)-(1-\rho)\chi]/2>0$, and on $\delta_T>g$ it is $\rho(1+\chi)/2>0$. Minimizing over the closed interval $[g-p,p]$ gives $\delta_T=g_{\mathrm{res}}$, yielding exactly $K_S$. The earlier common-structure lower bounds for $A,B,F$ are included as special cases. These bounds are valid for any optimal selected pairs and do not rely on favourable policy selection.

\emph{Strict separating construction.} When $p>g/2$, offer $B$ to the high-cost type and $A$ to the low-cost type, with $t_-=0$ in both and the following positive-signal instruments:
\[
\begin{array}{c|cccc}
 &t_a&t_b&e_a&e_b\\\hline
 B&g_{\mathrm{res}}+4\varepsilon&d^{\mathrm{priv}}&g_{\mathrm{res}}+5\varepsilon&0\\
 A&d^{\mathrm{priv}}+g_{\mathrm{res}}+3\varepsilon&\varepsilon&0&e_{\mathrm{cap}}
\end{array}
\]
Because $g_{\mathrm{res}}<p$, all caps hold for sufficiently small $\varepsilon>0$. These choices give $(T_a^B,T_b^B)=(g_{\mathrm{res}}+4\varepsilon,0)$ and $(T_a^A,T_b^A)=(g_{\mathrm{res}}+3\varepsilon,\varepsilon)$. The SED margins are respectively $\varepsilon$ in $B$ and $2\varepsilon$ in $A$; $T_a^B>T_a^A$ and $T_b^A>T_b^B$ ensure strict policy selection conditional on the intended qualities. The acquisition-payoff table implies strict sorting and participation for small $\varepsilon$. Hence the worst cost converges to $K_S$. This construction also establishes sufficiency of the cross-policy cap threshold. The four exhaustive lower bounds, together with the common-policy and separating constructions, prove \eqref{eq:screening-example-values}.

\emph{Strict improvements and financing.} When $p>g/2$, $K_A-K_S=\rho(g-\chi g_{\mathrm{res}})/2>0$. Also $g_{\mathrm{res}}\leq g/2$, $\chi<0.08$, and $\chi e_{\mathrm{cap}}\leq0.004$, so $K_S\leq0.002+0.025\rho<0.05\rho\leq K_F$ (since $\rho>1/11$). When $p>g$, $g_{\mathrm{res}}=0$ and $K_S=(1-\rho)K_C<K_C$. Hence separation improves strictly on all common policies precisely when $K_S<K_B$. For $p>g$, $d_{\mathrm{cap}}=d^{\mathrm{priv}}$ and the comparison reduces to \eqref{eq:screening-large-cap-threshold}. At $\lambda=1$ the maintained type-share bounds imply $K_C<K_A,K_B,K_F$. All the common-policy costs are nondecreasing in $\lambda$ (for $K_B$, use $1-\rho>\chi\rho$), while $K_S$ is constant. \hfill$\square$


\begin{thebibliography}{34}
\newcommand{\enquote}[1]{``#1''}
\expandafter\ifx\csname natexlab\endcsname\relax\def\natexlab#1{#1}\fi

\bibitem[\protect\citeauthoryear{Ball and Kattwinkel}{Ball and
  Kattwinkel}{2025}]{BallKattwinkel2025}
\textsc{Ball, I. and D.~Kattwinkel} (2025): \enquote{Probabilistic Verification
  in Mechanism Design,} \emph{Theoretical Economics}, 20, 1247--1284.

\bibitem[\protect\citeauthoryear{Banks and Sobel}{Banks and
  Sobel}{1987}]{BanksSobel1987}
\textsc{Banks, J.~S. and J.~Sobel} (1987): \enquote{Equilibrium Selection in
  Signaling Games,} \emph{Econometrica}, 55, 647--661.

\bibitem[\protect\citeauthoryear{Ben-Porath, Dekel, and Lipman}{Ben-Porath
  et~al.}{2014}]{BenPorathDekelLipman2014CostlyVerification}
\textsc{Ben-Porath, E., E.~Dekel, and B.~L. Lipman} (2014): \enquote{Optimal
  Allocation with Costly Verification,} \emph{American Economic Review}, 104,
  3779--3813.

\bibitem[\protect\citeauthoryear{Ben-Porath, Dekel, and Lipman}{Ben-Porath
  et~al.}{2019}]{BenPorathDekelLipman2019}
---\hspace{-.1pt}---\hspace{-.1pt}--- (2019): \enquote{Mechanisms With
  Evidence: Commitment and Robustness,} \emph{Econometrica}, 87, 529--566.

\bibitem[\protect\citeauthoryear{Ben-Porath, Dekel, and Lipman}{Ben-Porath
  et~al.}{2026}]{BenPorathDekelLipman2026Published}
---\hspace{-.1pt}---\hspace{-.1pt}--- (2026): \enquote{Mechanism Design for
  Acquisition of/Stochastic Evidence,} \emph{Theoretical Economics}, 21,
  99--131.

\bibitem[\protect\citeauthoryear{Bizzotto, R{\"u}diger, and Vigier}{Bizzotto
  et~al.}{2020}]{BizzottoRudigerVigier2020}
\textsc{Bizzotto, J., J.~R{\"u}diger, and A.~Vigier} (2020): \enquote{Testing,
  Disclosure and Approval,} \emph{Journal of Economic Theory}, 187, 105002.

\bibitem[\protect\citeauthoryear{Border and Sobel}{Border and
  Sobel}{1987}]{BorderSobel1987}
\textsc{Border, K.~C. and J.~Sobel} (1987): \enquote{Samurai Accountant: A
  Theory of Auditing and Plunder,} \emph{The Review of Economic Studies}, 54,
  525--540.

\bibitem[\protect\citeauthoryear{Bull and Watson}{Bull and
  Watson}{2007}]{BullWatson2007HardEvidence}
\textsc{Bull, J. and J.~Watson} (2007): \enquote{Hard Evidence and Mechanism
  Design,} \emph{Games and Economic Behavior}, 58, 75--93.

\bibitem[\protect\citeauthoryear{Celik and Strausz}{Celik and
  Strausz}{2026}]{CelikStrausz2026CertificationPublished}
\textsc{Celik, G. and R.~Strausz} (2026): \enquote{Informative Certification:
  Screening versus Acquisition,} \emph{The Review of Economic Studies},
  published online: 12 August 2026.

\bibitem[\protect\citeauthoryear{Cho and Kreps}{Cho and
  Kreps}{1987}]{ChoKreps1987}
\textsc{Cho, I.-K. and D.~M. Kreps} (1987): \enquote{Signaling Games and Stable
  Equilibria,} \emph{The Quarterly Journal of Economics}, 102, 179--221.

\bibitem[\protect\citeauthoryear{Cho and Sobel}{Cho and
  Sobel}{1990}]{ChoSobel1990}
\textsc{Cho, I.-K. and J.~Sobel} (1990): \enquote{Strategic Stability and
  Uniqueness in Signaling Games,} \emph{Journal of Economic Theory}, 50,
  381--413.

\bibitem[\protect\citeauthoryear{Dai, Fudenberg, and Pei}{Dai
  et~al.}{2026}]{DaiFudenbergPei2026Selective}
\textsc{Dai, Y., D.~Fudenberg, and H.~Pei} (2026): \enquote{Bayesian Persuasion
  with Selective Disclosure,} ArXiv:2601.05914.

\bibitem[\protect\citeauthoryear{DeMarzo, Kremer, and Skrzypacz}{DeMarzo
  et~al.}{2019}]{DeMarzoKremerSkrzypacz2019}
\textsc{DeMarzo, P.~M., I.~Kremer, and A.~Skrzypacz} (2019): \enquote{Test
  Design and Minimum Standards,} \emph{American Economic Review}, 109,
  2173--2207.

\bibitem[\protect\citeauthoryear{Environment Agency}{Environment Agency}{2026}]{EnvironmentAgencyMCERTS2026}
\textsc{Environment Agency} (2026): \enquote{Monitoring Emissions to Air,
  Land and Water (MCERTS),} GOV.UK, updated 27 April 2026.
  \href{https://www.gov.uk/government/collections/monitoring-emissions-to-air-land-and-water-mcerts}{Official MCERTS guidance}.

\bibitem[\protect\citeauthoryear{Green and Laffont}{Green and
  Laffont}{1986}]{GreenLaffont1986}
\textsc{Green, J.~R. and J.-J. Laffont} (1986): \enquote{Partially Verifiable
  Information and Mechanism Design,} \emph{The Review of Economic Studies}, 53,
  447--456.

\bibitem[\protect\citeauthoryear{Hagenbach, Koessler, and
  Perez-Richet}{Hagenbach et~al.}{2014}]{HagenbachKoesslerPerezRichet2014}
\textsc{Hagenbach, J., F.~Koessler, and E.~Perez-Richet} (2014):
  \enquote{Certifiable Pre-Play Communication: Full Disclosure,}
  \emph{Econometrica}, 82, 1093--1131.

\bibitem[\protect\citeauthoryear{Hart, Kremer, and Perry}{Hart
  et~al.}{2017}]{HartKremerPerry2017}
\textsc{Hart, S., I.~Kremer, and M.~Perry} (2017): \enquote{Evidence Games:
  Truth and Commitment,} \emph{American Economic Review}, 107, 690--713.

\bibitem[\protect\citeauthoryear{Henry}{Henry}{2009}]{Henry2009}
\textsc{Henry, E.} (2009): \enquote{Strategic Disclosure of Research Results:
  The Cost of Proving Your Honesty,} \emph{The Economic Journal}, 119,
  1036--1064.

\bibitem[\protect\citeauthoryear{Herresthal}{Herresthal}{2022}]{Herresthal2022HiddenTesting}
\textsc{Herresthal, C.} (2022): \enquote{Hidden Testing and Selective
  Disclosure of Evidence,} \emph{Journal of Economic Theory}, 200, 105402.

\bibitem[\protect\citeauthoryear{Kattwinkel and Knoepfle}{Kattwinkel and
  Knoepfle}{2023}]{KattwinkelKnoepfle2023Transparency}
\textsc{Kattwinkel, D. and J.~Knoepfle} (2023): \enquote{Costless Information
  and Costly Verification: A Case for Transparency,} \emph{Journal of Political
  Economy}, 131, 504--548.

\bibitem[\protect\citeauthoryear{Kr{\"a}hmer and Strausz}{Kr{\"a}hmer and
  Strausz}{2025}]{KrahmerStrausz2025Unidirectional}
\textsc{Kr{\"a}hmer, D. and R.~Strausz} (2025): \enquote{Unidirectional
  Incentive Compatibility,} \emph{Journal of Economic Theory}, 228, 106051.

\bibitem[\protect\citeauthoryear{Li}{Li}{2020}]{Li2020LimitedPunishments}
\textsc{Li, Y.} (2020): \enquote{Mechanism Design with Costly Verification and
  Limited Punishments,} \emph{Journal of Economic Theory}, 186, 105000.

\bibitem[\protect\citeauthoryear{Lipman and Seppi}{Lipman and
  Seppi}{1995}]{LipmanSeppi1995}
\textsc{Lipman, B.~L. and D.~J. Seppi} (1995): \enquote{Robust Inference in
  Communication Games with Partial Provability,} \emph{Journal of Economic
  Theory}, 66, 370--405.

\bibitem[\protect\citeauthoryear{Lou}{Lou}{2023}]{Lou2023}
\textsc{Lou, Y.} (2023): \enquote{Private Experimentation, Data Truncation, and
  Verifiable Disclosure,} Working paper, arXiv:2305.04231.

\bibitem[\protect\citeauthoryear{Mookherjee and Png}{Mookherjee and
  Png}{1989}]{MookherjeePng1989}
\textsc{Mookherjee, D. and I.~P.~L. Png} (1989): \enquote{Optimal Auditing,
  Insurance, and Redistribution,} \emph{The Quarterly Journal of Economics},
  104, 399--415.

\bibitem[\protect\citeauthoryear{Mylovanov and Zapechelnyuk}{Mylovanov and
  Zapechelnyuk}{2017}]{MylovanovZapechelnyuk2017Bounded}
\textsc{Mylovanov, T. and A.~Zapechelnyuk} (2017): \enquote{Optimal Allocation
  with Ex Post Verification and Limited Penalties,} \emph{American Economic
  Review}, 107, 2666--2694.

\bibitem[\protect\citeauthoryear{Pei and Strulovici}{Pei and
  Strulovici}{2025}]{PeiStrulovici2025}
\textsc{Pei, H. and B.~Strulovici} (2025): \enquote{Robust Implementation with
  Costly Information,} \emph{The Review of Economic Studies}, 92, 476--505.

\bibitem[\protect\citeauthoryear{Polinsky and Shavell}{Polinsky and
  Shavell}{1992}]{PolinskyShavell1992}
\textsc{Polinsky, A.~M. and S.~Shavell} (1992): \enquote{Enforcement Costs and
  the Optimal Magnitude and Probability of Fines,} \emph{The Journal of Law and
  Economics}, 35, 133--148.

\bibitem[\protect\citeauthoryear{Rahman}{Rahman}{2024}]{Rahman2024ProfitableDeviations}
\textsc{Rahman, D.~M.} (2024): \enquote{Detecting Profitable Deviations,}
  \emph{Journal of Mathematical Economics}, 111, 102946.

\bibitem[\protect\citeauthoryear{Rochet}{Rochet}{1987}]{Rochet1987Cycle}
\textsc{Rochet, J.-C.} (1987): \enquote{A Necessary and Sufficient Condition
  for Rationalizability in a Quasi-linear Context,} \emph{Journal of
  Mathematical Economics}, 16, 191--200.

\bibitem[\protect\citeauthoryear{Shishkin}{Shishkin}{2026}]{Shishkin2026EvidenceDesign}
\textsc{Shishkin, D.} (2026): \enquote{Evidence Design and Voluntary
  Disclosure,} \emph{Journal of Economic Theory}, 234, 106163.

\bibitem[\protect\citeauthoryear{Townsend}{Townsend}{1979}]{Townsend1979}
\textsc{Townsend, R.~M.} (1979): \enquote{Optimal Contracts and Competitive
  Markets with Costly State Verification,} \emph{Journal of Economic Theory},
  21, 265--293.

\bibitem[\protect\citeauthoryear{U.S. Environmental Protection Agency}{U.S. Environmental Protection Agency}{2026}]{EPADMRQA2026}
\textsc{U.S. Environmental Protection Agency} (2026):
  \enquote{Discharge Monitoring Report--Quality Assurance Study Program,}
  official programme information.
  \href{https://www.epa.gov/compliance/discharge-monitoring-report-quality-assurance-study-program}{Official DMR--QA programme page}.

\bibitem[\protect\citeauthoryear{U.S. Food and Drug Administration}{U.S. Food and Drug Administration}{2025}]{FDAASCA2025}
\textsc{U.S. Food and Drug Administration} (2025):
  \enquote{Accreditation Scheme for Conformity Assessment (ASCA),}
  updated 18 September 2025.
  \href{https://www.fda.gov/medical-devices/division-standards-and-conformity-assessment/accreditation-scheme-conformity-assessment-asca}{Official ASCA programme page}.

\end{thebibliography}
\end{document}